\documentclass[11pt,letterpaper]{article}
\usepackage[margin=1in]{geometry}
\usepackage[T1]{fontenc}
\usepackage{lmodern}
\usepackage{textcomp}
\usepackage{amsmath,amssymb,amsthm,bm}
\usepackage{graphicx}
\usepackage{booktabs,tabularx,multirow,threeparttable}
\usepackage{subfigure}
\usepackage{tikz}
\usetikzlibrary{matrix,positioning,arrows,shapes,chains,fit,scopes,calc}
\usepackage{pgfplots}
\pgfplotsset{compat=1.18}
\usepgfplotslibrary{statistics}
\usepackage[section]{placeins}
\usepackage{cite}
\usepackage[hidelinks]{hyperref}
\hypersetup{
  bookmarksnumbered=true,
  pdftitle={Non-conserved Flow Control for Erasure Coding-based Network Communications},
  pdfauthor={Xuhong Cai, Yi Chen, Shenghao Yang, Xingyan Shi}
}

\newtheorem{theorem}{Theorem}

\newtheorem{lemma}{Lemma}
\theoremstyle{definition}
\newtheorem{assumption}{Condition}

\theoremstyle{remark}
\newtheorem{remark}{Remark}

\newcommand{\diag}{\mathrm{diag}}

\newcommand{\mc}[1]{\mathcal{#1}}

\newcommand{\ourcp}{CNCP}

\tikzset{
  src/.style={circle,draw=red!80,fill=red!10,thick,inner sep=1pt,minimum size=14pt},
  dst/.style={circle,draw=green!80!black,fill=green!10,thick,inner sep=1pt,minimum size=14pt},
  mid/.style={circle,draw=gray!80,fill=gray!10,thick,inner sep=1pt,minimum size=14pt}
}

\title{Non-conserved Flow Control for\\
  Erasure Coding-based Network Communications\thanks{This is the full version of the paper published in \emph{IEEE Transactions on Networking}~\cite{11569957}.}}
\author{%
  \href{https://orcid.org/0009-0009-1249-0290}{Xuhong Cai}\textsuperscript{1},
  \href{https://orcid.org/0000-0001-7360-4671}{Yi Chen}\textsuperscript{1,2},
  \href{https://orcid.org/0000-0003-1987-5643}{Shenghao Yang}\textsuperscript{1},
  and \href{https://orcid.org/0009-0003-4901-3013}{Xingyan Shi}\textsuperscript{1}\\[.45em]
  \small \textsuperscript{1}School of Science and Engineering\\
  \small \textsuperscript{2}Future Network of Intelligence Institute (FNii)\\
  \small The Chinese University of Hong Kong, Shenzhen, Guangdong 518172, P.R. China}
\date{}

\begin{document}
\maketitle

\begin{abstract}
  Erasure coding has emerged as a powerful technique in network communications, offering significant advantages over retransmission-based reliable communication, particularly in networks with a large bandwidth-delay product. By reducing latency associated with feedback and increasing throughput in multipath environments, erasure coding can enhance overall network performance. Although extensive research has focused on integrating erasure coding into network protocols, a comprehensive and systematic exploration of how erasure coding affects the design of congestion control mechanisms is still lacking. In this paper, we demonstrate the benefits of incorporating erasure coding into congestion control design to improve network resource utilization under dynamic network conditions such as fluctuating link bandwidth and user churn. We consider a communication protocol built from the ground up with erasure coding, called the Coding-based Non-conserved Communication Protocol (\ourcp{}), which adopts hop-by-hop congestion control. \ourcp{} distinguishes itself from traditional network protocols by accommodating non-conserved flows: at an intermediate node of a user's flow, the total incoming flow rate can be strictly higher than the total outgoing flow rate.
  Erasure coding can help compensate for the packet loss caused by non-conserved flows. To bound the queuing delay caused by packet buffering at intermediate nodes, we design a two-tier queuing architecture with an explicit packet deletion strategy.
  Our theoretical analysis reveals that non-conserved flows do not undermine fairness and may expedite convergence toward optimal network utilization. Furthermore, we develop a hop-by-hop congestion control mechanism specifically tailored for non-conserved flows in \ourcp{}. Through extensive simulations, we show that combining erasure coding and non-conserved flow control can significantly enhance network communication performance under dynamic network conditions.

\end{abstract}

\noindent\textbf{Keywords.} erasure coding, non-conserved flow, hop-by-hop congestion control.

\section{Introduction}
Erasure coding has been studied in network communications since the 1990s~\cite{rizzo1997effective, byers1998digital}. By enabling reliable data transmission without depending on end-to-end feedback, erasure coding effectively reduces the latency caused by retransmissions, especially in networks with a large bandwidth-delay product. In addition, it supports flexible packet delivery and addresses path heterogeneity in multipath transmissions~\cite{cui2014fmtcp, michel2022flec, gao2025ldmp, chen2026coding}, thereby improving throughput and facilitating load balancing. The growing demand for applications requiring low latency, high throughput, and high reliability---such as video conferencing, the metaverse, and autonomous driving---has recently intensified interest in erasure coding~\cite{michel2019quic, rfc9407}. In large-scale distributed AI training within data center networks, where the number of computation nodes continues to increase~\cite{gangidi2024rdma}, efficient network communication becomes ever more critical. In these contexts, erasure coding can be leveraged to optimize overall network performance \cite{khalilov2025sdr, bonato2025uno}.

Numerous schemes have sought to integrate erasure coding into established transport protocols\allowbreak---including TCP~\cite{li2007smarttunnel,sundararajan2009network,sundararajan2011network,rfc9407}, QUIC~\cite{michel2019quic, michel2022flec}, and MultiPath TCP (MPTCP)~\cite{cui2014fmtcp,ferlin2018mptcp}---to leverage the benefits of erasure coding while facilitating incremental deployment. However, the native congestion control in these traditional protocols was not designed for coded flows. Consequently, although these incremental integrations have achieved notable progress, they may still fall short of fully realizing the potential of erasure coding in network communications. As emphasized in a recent RFC~\cite{rfc9265}, the interplay between congestion control and erasure coding remains an open and active research area, presenting important questions regarding their effective coexistence and optimal integration.

In this paper, we adopt a ground-up approach to design a network communication protocol that natively integrates erasure coding. We consider unicast flows that employ end-to-end erasure coding: the source node encodes packets and the destination node decodes them. Similar to the works on joint routing and congestion control \cite{kar2001optimization,liu2015joint}, we allow intermediate network nodes to adaptively select the outgoing link to forward each received packet. However, our key departure is to relax the flow conservation principle that underlies most existing congestion control mechanisms \cite{yu2026rcc, zhang2024revisiting, liu2025pyrrha}, i.e., the assumption that what enters a node must exit for each flow. Classical transports such as TCP aims to eliminate packet loss due to congestion, yielding a conserved flow for each user. Likewise, hop-by-hop congestion control schemes~\cite{liu2015joint,kar2001optimization, backpressure,warrier2009diffq} are built on the flow conservation assumption. Traditionally, non-conserved flows have been associated with packet loss and increased latency, and therefore have been deliberately avoided. Our design, called the Coding-based Non-conserved Communication Protocol (\ourcp{}), can alleviate these issues with coded flows and achieve better network resource utilization.

In \ourcp{}, a user's aggregate incoming flow rate at an intermediate network node can exceed its aggregate outgoing flow rate. To bound the queuing delay caused by packet buffering at intermediate nodes, we introduce a two-tier queuing architecture with an explicit packet deletion strategy. Each node maintains user queues and link queues. Upon arrival, a packet is first placed in its user queue and then moved to the appropriate link queue. Link queues operate in a first-in-first-out (FIFO) manner, as in existing network devices. User queues operate in a last-in-first-out (LIFO) manner, ensuring that the most recently arrived packets are prioritized for forwarding and reducing delay even when the inflow exceeds the outflow. When a user queue reaches capacity, the oldest packets are discarded. The redundancy provided by erasure coding compensates for these intentional packet drops.

To accommodate multiple users, \ourcp{} also requires fair congestion control for non-conserved flows. To this end, we model the flow-rate allocation problem using the network utility maximization (NUM) framework and derive an iterative, hop-by-hop congestion control algorithm using a primal-dual approach. We show that the non-conserved NUM formulation attains the same optimal value as its conserved counterpart, indicating that non-conservation does not compromise utility-driven objectives, such as resource allocation fairness. Furthermore, we consider the primal-dual-based congestion control as a feedback dynamical system described by a set of ordinary differential equations (ODEs), from which more general congestion control algorithms can be derived. We discuss conditions that guarantee the existence and uniqueness of solutions to the ODE model.

Building on the primal-dual iterative algorithm for solving the non-conserved NUM, we directly derive a hop-by-hop congestion control scheme for \ourcp{}. The scheme is fully distributed: each network node locally determines per-user transmission rates on each outgoing link, requiring only limited neighbor-to-neighbor message passing. We also develop a lightweight variant that reduces communication and computation overhead by approximating network state from local queuing observations. Simulations show that both schemes deliver comparable performance across a wide range of network configurations.

The key contributions of the paper are summarized as follows:
\begin{itemize}
            \item We adopt a ground-up approach to design a network communication protocol called \ourcp{}, and reveals a novel benefit of erasure coding for enhancing communication performance in dynamic networks. The key idea is to relax the flow conservation principle that underlies most congestion control mechanisms. To bound the queuing delay caused by non-conserved flows, we design a two-tier queuing architecture with an explicit packet deletion strategy at intermediate nodes. To ensure fairness among users, we derive a primal-dual-based iterative algorithm within the NUM framework.
            \item We model \ourcp{} congestion control as an ODE-based feedback dynamical system, and establish conditions for the existence, uniqueness, and stability of its equilibrium. Building upon this theoretical foundation, we develop a general hop-by-hop flow control scheme for \ourcp{}. We instantiate this design in two forms: a basic scheme based on the iterative solution of the non-conserved NUM problem, and a refined scheme that incorporates queuing dynamics to further reduce computation and communication overhead.
            \item We implement \ourcp{} and study its sensitivity to key operational parameters, such as file size and rate-update interval. We also investigate window-based scheduling strategies for small-file transmission to understand the associated performance trade-offs. Finally, we conduct extensive evaluations against existing protocols across a wide range of network scenarios. The experimental results show that \ourcp{} consistently reduces file completion time (FCT) and achieves stable throughput under diverse and highly dynamic network conditions, outperforming the benchmark protocols.
\end{itemize}

The remainder of this paper is organized as follows. In \S\ref{sec:commu_model}, we describe the erasure coding-based network communication model. In \S\ref{sec:non-conserved-flow-control}, we illustrate the benefits and underlying mechanism of non-conserved flow control, along with the design of the two-tier queuing system required at intermediate nodes. \S\ref{theoretical_framework} provides the theoretical analysis for non-conserved congestion control algorithms using the NUM model and ODE-based model, followed by the design of hop-by-hop congestion control schemes in \S\ref{design_basics}. \S\ref{imp_opt} describes the implementation of \ourcp{} and analyze how \ourcp{} can be optimized through simulations. \S\ref{evaluation} provides the comparison results with existing protocols. The paper is concluded in \S\ref{sec:remarks}. Appendix~\ref{app:notation} summarizes the notation. Appendices~\ref{app:existence_equilibrium}--\ref{app:existence_utility_function} give the theorem proofs, and Appendices~\ref{app:convergence-verification}--\ref{app:retransmission} provide additional simulations and comparisons.

\section{Erasure Coding-based Network Communication Model}
\label{sec:commu_model}

In this section, we introduce the erasure-coding-based network communication model underlying CNCP.
We consider a communication network, such as the Internet or a data center, that operates on packet switching and is modelled as a directed graph.
Each node represents a communication device, e.g., a router or a computer. Each directed edge represents a reliable communication link. We use the terms ``edge'' and ``link'' interchangeably in this paper.
A unicast user in the network is identified by a source node and a destination node.
The network is shared by multiple users, each with a communication demand from the source node to the destination node. %

\subsection{Erasure Codes}
\label{code_analysis}

A file is the unit of transmission. Suppose that a file to be transmitted is separated into $M$ equal-sized units known as message packets. The source node applies an erasure code to encode the message packets, and transmits the coded packets generated as linear combinations of the original message packets to the destination node. If the erasure code is systematic, the original message packets are included among the coded packets. The linear combination coefficients of a coded packet is referred to as the coefficient vector. The destination node can recover the original file once it has collected $M$ coded packets with linearly independent coefficient vectors.

\ourcp{} can employ a range of erasure codes, including
Reed-Solomon codes \cite{reed1960polynomial}, fountain codes
\cite{luby2002lt,shokrollahi2006raptor}, and burst erasure correction
codes \cite{martinian2004burst,badr2017}. All are available in
systematic form. Depending on specific application requirements, different codes can be
chosen.
Reed-Solomon codes are optimal in the sense
that any subset of the coded packets, equal in size to $M$, guarantees successful decoding. However, the maximum number of
coded packets of a Reed-Solomon code is bounded above by the field
size used by the code. Larger finite fields incur higher
computational costs. Therefore, in practice, Reed-Solomon codes are suitable
for files up to a few hundred packets and for scenarios with relatively low to moderate packet losses.

Fountain codes complement Reed-Solomon codes. A fountain code is rateless: it can generate arbitrarily many coded packets. Successful decoding at the destination node typically requires only a slightly larger number $M'$ of coded packets than the $M$ message packets, with normalized coding overhead $M'/M - 1$. Raptor codes, a subclass of fountain code, achieve encoding and decoding computational costs that are linear in the file size. Systematic Raptor codes have been standardized in IETF RFCs \cite{rfc5053,rfc6330}, where the normalized coding overhead is negligible \cite{shokrollahi2011raptor}. These properties of Raptor codes make them well suited for \ourcp{} in many applications.

In our analysis of CNCP, we ignore the coding overhead and the encoding/decoding computation time. When a systematic code is used, the source node can begin transmitting without waiting for the encoding process to complete. Furthermore, for control in \ourcp{}, it is sufficient to verify decodability: the destination can send a feedback to halt transmission without waiting to fully reconstruct the original file.

\subsection{End-to-End Communication Model}
\label{e2e_commu_model}

\begin{figure}[htbp]
  \centering
  \begin{tikzpicture}[font=\footnotesize]
    \node (file) {files};
    \node[draw,right=3mm of file] (fifo) {QUEUE} edge[<-] (file);
    \node[draw,right=3mm of fifo] (enc) {ENC} edge[<-] (fifo);
    \node[draw,gray,label=below:{source node},fit=(file) (fifo) (enc)] (src) {};

    \node[draw,right=20mm of enc] (dec) {DEC} edge[<-,dashed] (enc);
    \node[right=3mm of dec] (fileout) {files} edge[<-] (dec);
    \node[draw,gray,label=below:{destination node},fit=(fileout) (dec)] (dst) {};

    \draw[->,dashed] (dst.north) -- +(0,5mm) -| (src.north) node[above,midway] {feedback};
  \end{tikzpicture}
  \caption{Erasure coding-based end-to-end communication model, where QUEUE is a queue of files for transmission, ENC is an erasure code encoder, and DEC is an erasure code decoder.}
  \label{fig:cbcm}
\end{figure}
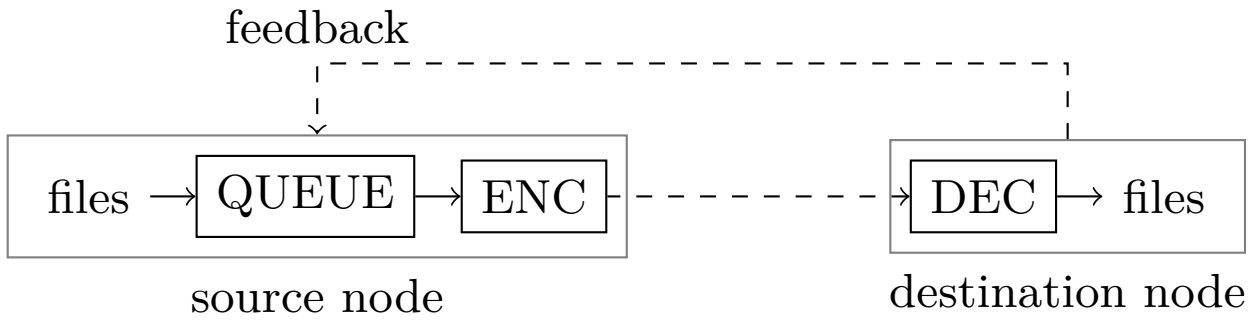

We consider the end-to-end communication model of \ourcp{} illustrated in Fig.~\ref{fig:cbcm}. The source node maintains a queue (QUEUE) of files  awaiting transmission. A scheduler, following a specified policy, selects which file to serve and how many coded packets to generate. The erasure code encoder (ENC) encodes the scheduled file, and the source node sends the coded packets to the destination node over a network that may experience packet loss.
The destination node uses an erasure code decoder (DEC) to recover the original file from the received coded packets. Upon successful decoding, the destination node sends a feedback message to notify the source node. When this message is received, the corresponding file is removed from the queue.

A good scheduling strategy is application-specific, so we do not prescribe a universal one here. We provide two general strategies to assist the evaluation of \ourcp{}:
One simple strategy is First-Come, First-Served (FCFS), which sends coded packets only for the earliest-arriving file in the QUEUE until a decode acknowledgment (ACK) is received. FCFS can result in oversending during ACK propagation—coded packets already in flight become useless once decoding succeeds—thereby lowering useful throughput. As we will analyze in \S\ref{flow_and_rate}, FCFS is asymptotically optimal in throughput as the file size increases.

To achieve better performance for relatively small files, a window-based scheduling strategy can be used to transmit multiple files concurrently, each encoded independently. The files in the window are scheduled based on factors such as their latency constraints and the number of coded packets transmitted. Feedback from the destination node can assist with the scheduling decision by providing information such as the number of coded packets received for each file in the window. We will discuss a throughput-optimal window-based scheme in \S\ref{flow_and_rate}, and give a specific window-based scheduling strategy in \S\ref{window_based_transmission} for comparing with FCFS by simulations.

\subsection{Coded Packets Forwarding}
\label{coded_flow} \label{max-flow}

Erasure coding can also enhance multipath communications. Most of the existing multipath network protocols manage a set of predefined paths, and primarily control the sending rate from the source node for each
individual path~\cite{peng2014multipath,rfc6356,rfc8684}. Since different paths have varying delays and bandwidths, the overall performance is often limited by the slowest path. By
transmitting coded packets across multiple paths, the destination node
only needs to collect $M$ coded packets with linearly independent coefficient vectors to decode
the original file, so progress is driven by the aggregate capacity rather than the slowest path, reducing sensitivity to delay asymmetry and losses~\cite{cui2014fmtcp,ferlin2018mptcp}.

\ourcp{} takes a more flexible approach to transmit coded
packets than traditional multipath
methods. Building on joint routing and congestion
control \cite{liu2015joint,kar2001optimization},
\ourcp{} dispenses with predefined end-to-end paths. A network node with multiple outgoing
links toward the destination node can choose the next hop for each received packet. This per-packet, hop-by-hop selection enables better adaptation to network dynamics.

All the links and nodes traversed by a user's packets form a sub-network, known as the \emph{flow-graph} of the user. Each user's flow-graph can be determined in a distributed manner, using an approach similar to routing practices in the Internet. Routers flood adjacency link-state information so that every router reconstructs a global view of the network topology, as in Open Shortest Path First (OSPF) \cite{rfc2328} and Intermediate System to Intermediate System (IS-IS) \cite{rfc1195}. For \ourcp{}, each node calculates not just a single path but all feasible paths to a given destination node, and records all potential next hops for that destination in a routing table. For this paper, we assume that such routing tables have been generated and are available at every node.

\section{Non-conserved Flow} %
\label{sec:non-conserved-flow-control}

When the flow-graphs of different users overlap, fair allocation of bandwidth on shared links is essential. Traditional congestion control schemes enforce flow conservation. In contrast, CNCP's key design choice is to use non-conserved flow. In this section, we introduce this feature and explain its advantages under dynamic network conditions.

\subsection{Traditional Conserved Congestion Control}
\label{sec:hop_by_hop}

TCP achieves fair sharing of network resources through its congestion control mechanism~\cite{kelly1998rate}. A fundamental principle underlying TCP and protocols like MPTCP is \emph{flow conservation}: for each user at every intermediate node, the total incoming flow rate must equal the total outgoing flow rate. When this balance is violated---specifically, when a user's incoming flow rate exceeds the outgoing capacity at an intermediate node---queues build and congestion occurs at that node. TCP identifies such congestion by detecting increased RTT or packet loss due to buffer overflow, and responds by reducing the sending rate at the source node. This feedback loop continues until queues drain and flow conservation is restored.

In contrast to TCP's end-to-end congestion control, hop-by-hop congestion control can react more quickly to local congestion events and facilitates joint optimization of routing and rate allocation~\cite{liu2015joint,kar2001optimization}. Most hop-by-hop congestion control mechanisms~\cite{warrier2009diffq, backpressure, liu2015joint,kar2001optimization} aim to maintain queue stability at intermediate nodes, thereby also enforcing flow conservation throughout the network.

Traditional congestion control avoids non-conserved flows because they can increase delay and waste bandwidth.
When flows are not conserved, excess packets can accumulate at intermediate nodes, causing queuing delay and packet loss. Retransmission to recover lost packets introduces additional latency.
In contrast, we show that, with erasure coding, non-conserved flows can improve bandwidth utilization while mitigating these drawbacks. In \S\ref{sec:motivation}, we illustrate the advantages of non-conserved flows under dynamic network conditions, with erasure coding eliminating retransmission delay. In \S\ref{section: interoper}, we show how the queuing delay problem can also be resolved. In \S\ref{theoretical_framework}, we develop a theoretical framework for network resource allocation with non-conserved flows, establishing fairness guarantees.

\subsection{Benefits of Non-conserved Flow}
\label{sec:motivation}
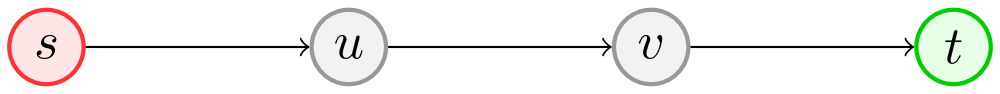
\begin{figure}[htbp]
  \centering
  \begin{tikzpicture}[font=\small]
    \node[src] (a) at (0,0) {$s$};
    \node[mid] (u) at (2,0) {$u$} edge[<-] (a);
    \node[mid] (b) at (4,0) {$v$} edge[<-] (u);
    \node[dst] (d) at (6,0) {$t$} edge[<-] (b);
  \end{tikzpicture}
  \caption{A flow-graph where each link has a bandwidth of $2$ Mbps.}\label{fig:3}
\end{figure}

\begin{figure}[htbp]
    \centering
    \subfigure[conserved flow]{
    \begin{tikzpicture}[font=\footnotesize,y=6mm,x=6.5mm,
    dot/.style={circle,fill,minimum size=2pt,inner sep=0}]

    \node[coordinate,label=below:$0$] (o) at (0,0) {};
    \draw[->] (o) -- +(5,0) node[below] {time};
    \draw[->] (o) -- +(0,2.2) node[right] {rate};

    \node[coordinate,label=below:$1$] (p0) at (1.5,0) {};
    \node[coordinate,label=below:$2$] (p1) at (3.5,0) {};
    \node[coordinate,label=left:$2$] at (0,1.8) {};
    \node[coordinate,label=left:$1$] at (0,0.9) {};

    \draw[line width=0.2mm,red!80] (0,1.8) -- +(1.5,0);
    \draw[line width=0.2mm,red!80] (1.5,1.8) -- +(0.3,-1.6);
    \draw[line width=0.2mm,red!80] (1.8,0.2) .. controls (2,0.3) and (2.3,0.5) .. (2.5,0.9);
    \draw[line width=0.2mm,red!80] (2.5,0.9) -- +(1,0);
    \draw[line width=0.2mm,red!80] (3.5,0.9) .. controls (3.7,1) and (4,1.2) .. (4.2,1.8);
    \draw[line width=0.2mm,red!80] (4.2,1.8) -- +(0.8,0);

    \draw[dotted] (p0) -- +(0,1.8);
    \draw[dotted] (p1) -- +(0,0.9);
    \end{tikzpicture}
    }
    \subfigure[non-conserved flow]{
    \begin{tikzpicture}[font=\footnotesize,y=6mm,x=6.5mm,
    dot/.style={circle,fill,minimum size=2pt,inner sep=0}]

    \node[coordinate,label=below:$0$] (p) at (0,0) {};

    \draw[->] (p) -- +(5,0) node[below] {time};
    \draw[->] (p) -- +(0,2.2) node[right] {rate};

    \node[coordinate,label=below:$1$] (p0) at (1.5,0) {};
    \node[coordinate,label=below:$2$] (p1) at (3.5,0) {};
    \node[coordinate,label=left:$2$] at (0,1.8) {};
    \node[coordinate,label=left:$1$] at (0,0.9) {};

    \draw[line width=0.2mm,red!80,dashed] (0,1.8) -- +(5,0);
    \draw[line width=0.2mm,blue!80] (0, 1.7) -- +(1.5, 0);
    \draw[line width=0.2mm,blue!80] (1.5,1.7) -- +(0,-0.8);
    \draw[line width=0.2mm,blue!80] (1.5,0.9) -- +(2,0);
    \draw[line width=0.2mm,blue!80] (3.5,0.9) -- +(0,0.8);
    \draw[line width=0.2mm,blue!80] (3.5,1.7) -- +(1.5,0);

    \draw[dotted] (p0) -- +(0,0.9);
    \draw[dotted] (p1) -- +(0,0.9);
    \end{tikzpicture}
    }
    \caption{Evolution of user 1's transmission rates under conserved and non-conserved flow control. For non-conserved flow control, the dashed line shows the transmission rate on link $(s,u)$, while the solid line shows the transmission rate on link $(u,v)$ and $(v,t)$.}
    \label{fig:two_scheme_comparison}
\end{figure}
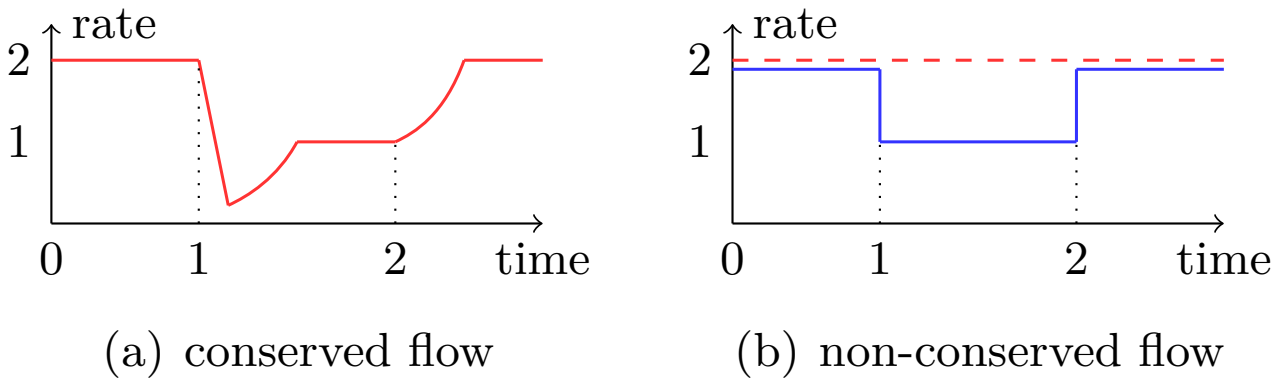

We begin with an example to demonstrate the advantages of non-conserved flows under dynamic network conditions. Consider a two-user network. The flow-graph of user 1 is shown in Fig. \ref{fig:3}, where each link has a bandwidth of $2$ Mbps. User 2 shares only the second link $(u,v)$ with user 1. Initially, only user 1 is present, so each link allocates $2$ Mbps to user~1. At time $1$, user~2 joins and subsequently departs at time~$2$. Fig. \ref{fig:two_scheme_comparison} shows how user 1's transmission rate evolves under conserved flows and non-conserved flow schemes.

When user 2 arrives at time $1$, link $(u,v)$ becomes the bottleneck and congestion appears at node $u$. Under a conserved flow control scheme (e.g., TCP), user 1's source node~$s$ detects congestion from packet loss, backs off to a low rate, and then gradually ramps up to 1 Mbps to share link $(u,v)$ with user~2. Conversely, under a non-conserved flow control setup, node $s$ keeps transmitting at $2$ Mbps, while node $u$ forwards user~1's packets at only $1$ Mbps and discards the excess packets. With a near-optimal erasure code, the destination node $t$ can still recover user 1's file at $1$ Mbps despite these controlled drops.

When user 2 leaves at time $2$, a conserved flow control scheme requires multiple RTTs for user~1 to reclaim the freed bandwidth on link $(u,v)$, because the source node must probe upward from $1$ Mbps. The relevant RTT is end-to-end ($s\leftrightarrow t$) for end-to-end flow control, and single-hop ($s\leftrightarrow u$) for hop-by-hop flow control. By contrast, under non-conserved flow control, node $u$ can immediately increase the forwarding rate for user~1 to $2$ Mbps as soon as user~2 departs, thereby fully utilizing the available bandwidth without delay.

Non-conserved flow allows a network node to receive more packets than it can immediately forward. The advantage comes when additional bandwidth becomes available (e.g., another user leaves or network conditions improve), the node can increase its forwarding rate instantly without waiting for upstream feedback. As a result, bandwidth can be used more efficiently, with faster adaptation to dynamic network changes. Additionally, relaxing the flow conservation requirement simplifies rate control, reducing the per-packet feedback overhead. %

In \ourcp{}, non-conserved flows are supported by allowing each node to allocate its outgoing link bandwidth among multiple users and to discard packets that exceed its buffer capacity. Erasure coding is essential in this context, as it tolerates these controlled packet losses and preserves reliable end-to-end delivery.

\subsection{Intermediate Node Flow Operation}
\label{section: interoper}

Non-conserved flows can cause queues to build at intermediate nodes, leading to queuing delays. In this section, we design an intermediate node flow operation for \ourcp{} to address the delay problem.

\begin{figure}[htbp]
  \centering
  \begin{tikzpicture}[font=\footnotesize,
    queue/.style={rectangle split, rectangle split parts=#1, draw, rectangle split horizontal, inner sep=1pt, minimum height=4mm}
    ]
    \node[draw,align=center,text width=9mm] (demux) at (0,0) {packet sorter};
    \node[label=above:$U_2$,queue=3,rectangle split part fill={gray!50},right=7mm of demux] (qb) {} edge[<-] (demux);
    \node[queue=3,rectangle split part fill={white,white,gray!50},above=6mm of qb] (qa) {} edge[<-]  (demux);
    \node[above=3pt of qa,inner sep=0] (la) {$U_1$};
    \node[label=above:$U_3$,queue=3,rectangle split part fill={white,gray!50},below=6mm of qb] (qc) {} edge[<-]  (demux);

    \node[label=above:$Q_1$,queue=4,rectangle split part fill={white,gray!50},right=12mm of qa,yshift=-3mm] (q1) {} edge[<-] node[above] {$f_{e_1}^1$} (qa) edge[<-] (qb);
    \node[label=above:$Q_2$,queue=4,rectangle split part fill={white,gray!50},right=12mm of qc,yshift=3mm] (q2) {} edge[<-] (qb) edge[<-] node[below] {$f_{e_2}^3$} (qc);
    \draw[->] (qa.east) -- (q2.west);
    \draw[->] (qc.east) -- (q1.west);

    \node[label=below:{node $u$},draw,fit=(demux) (la) (qc) (q1) (q2),inner sep=5pt] {};

    \node[mid, right=10mm of q1] {$v_1$} edge[<-] node[above] {$e_1$} (q1);
    \node[mid, right=10mm of q2] {$v_2$} edge[<-] node[above] {$e_2$} (q2);
    \node[mid, left=8mm of demux,yshift=6mm] {$v_1'$} edge[->] (demux);
    \node[mid, left=8mm of demux,yshift=-6mm] {$v_2'$} edge[->] (demux);
  \end{tikzpicture}
  \caption{Intermediate node queuing and data flow at node $u$ with two incoming links and two outgoing links. $U_i$ is the user queue for user $i$, and $Q_j$ is the link queue for $e_j$. The allocated rate from $U_i$ to $Q_j$ is denoted by $f_{e_j}^i$.}
  \label{fig:intermediate}
\end{figure}
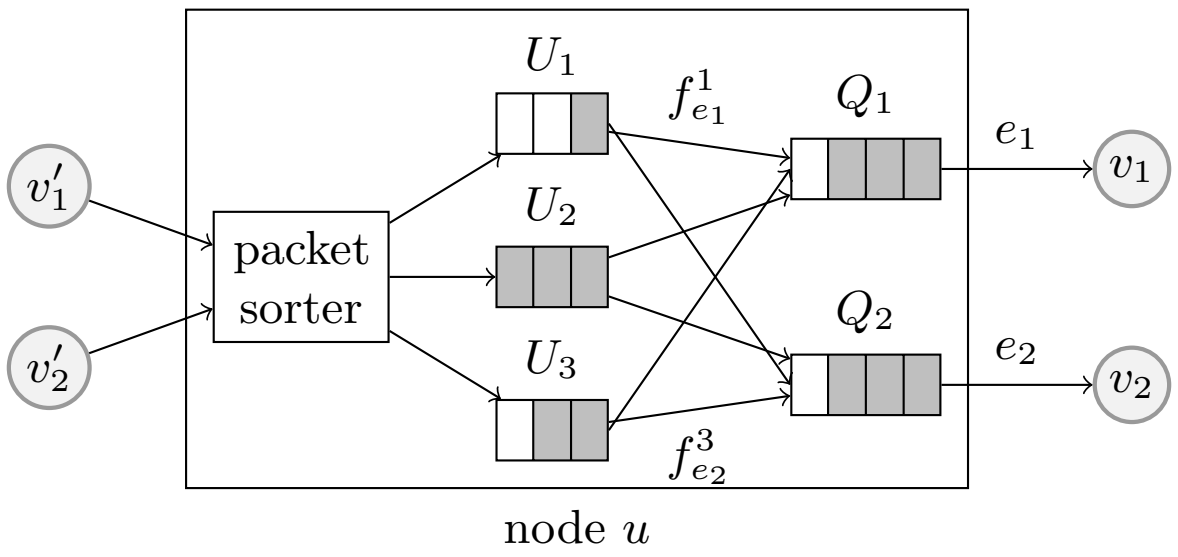

We use a generic node $u$ to illustrate the flow operation, as shown in Fig.~\ref{fig:intermediate}. Packets arriving on incoming links are first sorted by users. Packets belonging to the same user are placed in a queue dedicated to that user, called a \textit{user queue}. Each outgoing link has an associated \textit{link queue}, which is FIFO as in existing network devices. A user queue may forward packets to any link queue permitted by the routing table. To support non-conserved flows, user queues operate according to the Last-In, First-Out (LIFO) principle:
\begin{itemize}
\item Incoming packets are inserted at the head of the queue.
\item If a user queue is full, the packet at the tail of the queue (i.e., the earliest arriving packet) is deleted to make room for new packets.
\item A user queue always sends the packet at the head (i.e., the latest arriving packet).
\end{itemize}

The rate at which packets are forwarded from a user queue to a link queue is determined by a specific algorithm, which will be detailed in \S\ref{design_basics}. In Fig.~\ref{fig:intermediate}, $f_{e_j}^i$ denotes the allocated rate from user $i$'s queue to link $e_j$. To maintain the stability of the link queues, it is essential that the sum of allocated rates to each link queue across all users remains less than the capacity of that link. This condition prevents persistent queue overflows and ensures that link queues do not introduce significant queuing delay.

Let us examine the behavior of a user queue. When its total incoming rate is below its total allocated outgoing rate, the user queue is stable. Since \ourcp{} allows non-conserved flows, the total incoming rate can exceed the total allocated rate, leading to instability and packet deletion within the user queue. With LIFO operation---sending the most recent arrivals and discarding the oldest---packets forwarded to the link queues experience minimal waiting. Therefore, the user queue design maintains low queuing delay at intermediate nodes, even when flows are non-conserved.

In the example of Fig.~\ref{fig:intermediate}, we again see the benefits of non-conserved flows under dynamic network conditions. Suppose that user 3 departs and its allocated rate is reallocated to user~1. If user 1's total incoming rate is higher than its prior rate allocation, the extra rate can be used immediately to transmit more of user 1's packets. However, under a conserved-flow scheme, that extra rate cannot be utilized until the upstream nodes increase their forwarding rates for user~1.

\section{Theoretical Framework for Non-conserved Flows Control}
\label{theoretical_framework}

In the previous section, we introduced non-conserved flows and demonstrated their advantages under dynamic network conditions. A natural concern is fairness: as non-conserved flows may appear to consume extra bandwidth on certain links, they could disadvantage other users. In this section, we formalize the non-conserved flow-rate allocation problem and characterize its fairness properties.
We cast the flow-rate allocation under CNCP as a network utility maximization problem and derive a primal-dual algorithm. We then model the resulting congestion control as an ODE-based feedback dynamical system and establish the existence, uniqueness and stability of its equilibrium.

We use the following notation. Bold uppercase letters (e.g., $\mathbf{A}$) denote matrices and bold lowercase letters (e.g., $\mathbf{v}$) denote vectors. The transpose of $\mathbf{A}$ is $\mathbf{A}^{\top}$. The symbol $\mathbf{0}$ denotes the all-zero vector or matrix, with dimension clear from context. Calligraphic letters (e.g., $\mathcal{E}$) denote sets, and $|\cdot|$ denotes set cardinality. For a vector $\mathbf{v}$, $\diag(\mathbf{v})$ is the diagonal matrix with $\mathbf{v}$ on its main diagonal. For $\mathbf{v},\mathbf{w} \in \mathbb{R}^n, \mathbf{v} \ge \mathbf{w}$ indicates component-wise inequality, i.e., $v_i \ge w_i$ for $i=1,\ldots,n$.

\subsection{Flow and Rate}
\label{flow_and_rate}
We model a communication network as a directed graph with the node set
$\cal V$ and directed edge set $\cal E$. The network is shared by $K\geq 1$ users indexed
by $i=1,2,\ldots, K$. Each user $i$ has a communication demand from a
source node $s_i$ to a destination node $d_i$.  The flow-graph of user
$i$ is denoted as $(\mc V_i,\mc E_i)$, where
${\cal V}_i \subseteq \cal V$ and ${\cal E}_i \subseteq \cal E$. Denote by
$\bar{\cal V}_i={\cal V}_i\backslash \{s_i,d_i\}$ the set of
intermediate nodes user $i$ involves. For any user $i$ and
$u\in{\cal V}_i$, define
$ {\cal I}_i(u)=\{(v,u)\in {\cal E}_i :v\in{\cal V}_i\} $ and
$ {\cal O}_i(u)=\{(u,v)\in {\cal E}_i :v\in{\cal V}_i\} $. These sets
respectively include the incoming and outgoing links that can be used
by user $i$ at node $u$. Clearly,
${\cal I}_i(s_i)={\cal O}_i(d_i)=\emptyset$.

Denote by $c_e$ the link capacity for each edge $e\in \cal E$. Let $f^i_{e}$ denote the rate %
offered to transmit user $i$'s packets on link $e\in{\cal E}_i$.
We also call $(f^i_e)_{e\in \mc E_i}$ the flow of user $i$.
The assignment of $f_e^i$ must adhere to both capacity and non-negativity constraints:
\begin{align}
  \sum_{i:e\in {\cal E}_i} f^i_e &\leq c_e, \quad \forall e \in \cal E, \label{capcity_constraint}\\
   f^i_e &\geq 0, \quad \forall i, \forall e\in {\cal E}_i\label{positive_constraint}.
\end{align}

For any user $i$ and node $u \in {\cal V}_i$, let
\begin{equation}
  f_{u^{\rightarrow}}^i = \sum_{e \in {\cal O}_i(u)} f^i_e, \quad f_{u^{\leftarrow}}^i = \sum_{e \in {\cal I}_i(u)} f^i_e,
\end{equation}
representing the total outgoing rate and incoming rate allocated to user $i$ at node $u$, respectively. For the source node and destination node, we have $f_{s_i^{\leftarrow}}^i=0$ and $f_{d_i^{\rightarrow}}^i=0$.
In the case of conserved flow, it requires $f_{u^{\rightarrow}}^i = f_{u^{\leftarrow}}^i$ for $u \in \bar{\cal V}_i$.
As \ourcp{} allows non-conserved flows, the equality constraints become inequality:
\begin{equation}
   f_{u^{\rightarrow}}^i \leq f_{u^{\leftarrow}}^i, \quad \forall i, \forall u \in \bar{\cal V}_i. \label{flow_constraint}
\end{equation}

Next, let us examine the end-to-end communication rate of user $i$, denoted as $x_i$ for $i=1,\ldots,K$. For traditional non-coded conserved flows, the user communication rate can be the outgoing rate of the
source node~\cite{liu2015joint,kar2001optimization}, i.e., $x_i=f^i_{s_i^{\rightarrow}}$. For
coded flows, however, the source node may transmit redundant packets, and therefore the user communication rate is typically lower than the outgoing rate of the source node. Moreover, under the non-conservation constraint, it is natural to derive the user communication rate based on the receiving rate at the destination node, i.e.,
\begin{equation}\label{equ:xf}
  x_i= f^i_{d_i^{\leftarrow}}.
  \end{equation}
In the following, we will show that end-to-end communication rate \(x_i\) given in \eqref{equ:xf} can be achieved by the FCFS scheduling and the window-based scheduling.

\subsubsection{FCFS Scheduling}
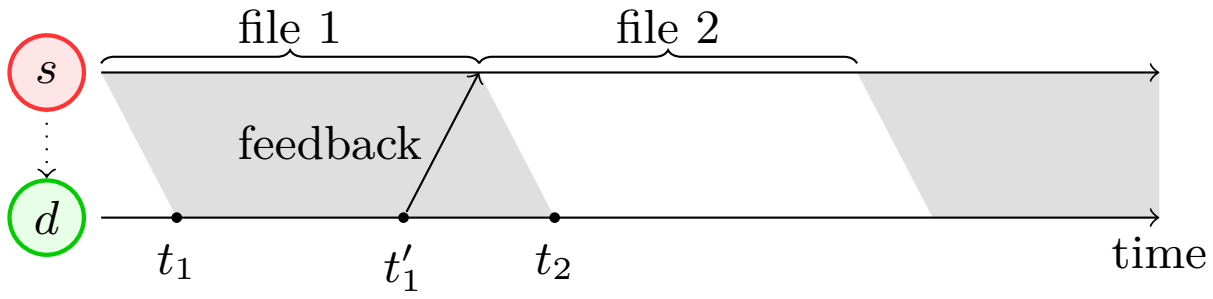
\begin{figure}[htbp]
  \centering
  \begin{tikzpicture}[font=\footnotesize,y=6mm,
    dot/.style={circle,fill,minimum size=2pt,inner sep=0}]

    \node[coordinate] (o) at (0,0) {};
    \node[coordinate] (p) at (0,-1.6) {};

    \node[src,left=1mm of o] (s) {$s$};
    \node[dst,left=1mm of p] (d) {$d$} edge[<-,dotted] (s);

    \fill[lightgray!50] (o) -- ++(2.5,0) -- ($(p)+(3,0)$) -- ++(-2.5,0) -- cycle;
    \fill[lightgray!50] (5,0) -- (7,0) -- ($(p)+(7,0)$) -- ++(-1.5,0) -- cycle;

    \draw[->] (o) -- +(7,0);
    \draw[->] (p) -- +(7,0) node[below] {time};

    \draw[decoration=brace,decorate] ($(o)+(0,0.1)$) -- +(2.5,0) node[above,midway] {file 1};
    \draw[decoration=brace,decorate] ($(o)+(2.5,0.1)$) -- +(2.5,0) node[above,midway] {file 2};

    \node[dot,label=below:$t_1$] (p0) at (0.5,-1.6) {};
    \node[dot,label=below:$t_1'$] (p1) at (2,-1.6) {};
    \node[dot,label=below:$t_2$] (p2) at (3,-1.6) {};
    \draw[->] (p1) -- ($(o)+(2.5,0)$) node[left,midway] {feedback};
  \end{tikzpicture}
  \caption{End-to-end transmission from the source node $s$ to the destination node $d$. $t_1$  and $t_2$ are the time that node $d$ starts to receive the first packet of file $1$ and file $2$, respectively; $t_1'$ is the time that node $d$ receives $M$ coded packets with linearly independent coefficient vectors for decoding and starts to send feedback.}
  \label{fig:delay-rate}
\end{figure}

We use Fig.~\ref{fig:delay-rate} to explain that, under the FCFS scheduling, the end-to-end communication rate $x_i$ is well approximated by $f^i_{d_i^{\leftarrow}}$.
Consider user $i$ continuously transmitting files, each comprising $M$ message packets of $L$ bits. The source node employs an erasure code to encode these message packets and transmits the coded packets. Let $M'$ be the minimum number of received packets at the destination node for successful file decoding. According to the erasure code analysis in \S\ref{code_analysis}, as $M$ approaches infinity, $M'/M$ approaches~1.

The destination node receives $M'$ coded packets from time $t_1$ to $t_1'$ at rate $f^i_{d_i^{\leftarrow}}$, so $t_1'-t_1 = M'L/f^i_{d_i^{\leftarrow}}$. Upon receiving $M'$ coded packets for a file, the destination node verifies the decodability of the file and sends feedback to the source node at time $t_1'$.
On receipt of this feedback, the source node stops transmitting coded packets for the current file and starts transmitting coded packets for a new file. The destination node receives the first packet of the new file at time $t_2$. The time interval between $t_2$ and $t_1'$ represents the round-trip time between the source and destination nodes, which includes queuing delay, processing delay, and propagation delay. According to the design in \S\ref{section: interoper}, we assume that $c = t_2 - t_1'$ is a constant, independent of the file size $M$.

To summarize, it takes $t_2-t_1$ to transmit a file of size $ML$. Therefore the communication rate can be computed as
\begin{equation*}
 x_i= \frac{ML}{t_2-t_1} = \frac{ML}{t_2-t_1'+ t_1'-t_1 } = \frac{ML}{c+ \frac{M'L}{f^i_{d_i^{\leftarrow}}} } \rightarrow f^i_{d_i^{\leftarrow}}
\end{equation*}
as $M$ approaches infinity.

\subsubsection{Window-based Scheduling}

We present a window-based scheduling scheme that approaches the rate \(f^i_{d_i^{\leftarrow}}\). Assume all files have the same size, each comprising $M$ message packets of $L$ bits. The source node uses a systematic fountain code and, for simplicity, we assume any $M$ coded packets suffice to decode a file.

The source node for user \(i\) maintains a sliding window of files that are being transmitted but not yet decoded by the destination. Transmission proceeds in rounds. In the first round for a file, the source node sends its \(M\) systematic (message) packets. After each round, the source node waits for one of the following:
\begin{itemize}
  \item If an ACK indicates the file is decoded, the source node removes it from the window.
  \item If a negative acknowledgment (NACK) reports decoding is incomplete and specifies the number of packets received, the source node sends the necessary additional coded packets for that file in the next round.
  \item If no feedback arrives by a timeout, the source node proactively sends a preset number of new coded packets for the file.
\end{itemize}
Packets from different files may be interleaved in any order, provided that every transmission opportunity is used. To avoid idle slots, the source node admits a new file into the window whenever the current files have exhausted their packets scheduled for the current round.

After each round, the destination node for user~\(i\) checks whether it has enough coded packets to decode the file. It sends an ACK if decodable, otherwise a NACK indicating the number of packets received.
With reliable, bounded-delay feedback, this minimizes redundant transmissions. Consequently, as long as user~\(i\) remain backlogged, the end-to-end communication rate approaches $f^i_{d_i^{\leftarrow}}$. %

\subsection{Network Utility Maximization}
\label{sec:theory}

Network utility maximization (NUM) is a standard approach for
studying fair congestion control algorithms. In this section, we
formulate a NUM problem for non-conserved coded flows, and study a
primal-dual iterative algorithm.

\subsubsection{Network Utility Maximization Problem}
\label{num_problem}
A NUM problem refers to the allocation of network resource with the objective of maximizing the overall utility of all users.
Each user $i$ is associated with a utility function $U_i:\mathbb R^+\rightarrow \mathbb R$, which is assumed to be increasing, strictly concave and twice continuously differentiable in $[0,\infty)$. The utility function accepts the communication rate as input and outputs a value to indicate the quality of service. %
The network resource comprises the link capacities, and the resource allocation is specified by the vector
$\mathbf{f}=(f_e^i)_{e\in {\cal E}_i, i=1,\ldots,K}$.  Mathematically,
the NUM problem is to maximize $\sum_i U_i(x_i)$ subject to the
constraints on $\mathbf{f}$ in \eqref{capcity_constraint},
\eqref{positive_constraint}, and \eqref{flow_constraint}.

\begin{remark}
In the NUM formulation with conserved flows, constraint \eqref{flow_constraint} is substituted with $f_{u^{\rightarrow}}^i = f_{u^{\leftarrow}}^i$. The optimal solutions of the conserved NUM are also valid solutions for the non-conserved NUM. Moreover, any optimal non-conserved solution can be reduced to a conserved solution by removing the surplus, maintaining the same objective function value. Consequently, both the conserved and  non-conserved NUMs yield identical optimal objective function values.
 This means that non-conserved flow control achieves the same design goal as captured by the utility function, e.g., fairness of resource allocation. Notably, the advantage of non-conserved flow control lies in its ability to more effectively track optimality in dynamic network conditions.
\end{remark}

Although $U_i$ is strictly concave, the objective function $\sum_{i}U_i(x_i)$ is not strictly concave in $\mathbf f$ as $f^i_{d_i^{\leftarrow}}=\sum_{e \in {\cal I}_i(d_i)} f^i_e$ is linear. Therefore there may exist more than one maximizer, making the dual of the problem non-differentiable. A small term can be added to the objective function to resolve this issue~\cite{shakkottai2008network}.
To assist the design and analysis, we study the following more general NUM problem:
\begin{align*}
  \max_{\mathbf{f}} \quad & \sum_{i} \Big(U_i(x_i) + \lambda \sum_{e \in {\cal E}_i}U_i(f_e^i)\Big)
                            \tag{NUM-NC}\\
\textrm{s.t.} \quad & \eqref{capcity_constraint}, \eqref{positive_constraint}, \text{and } \eqref{flow_constraint},
\end{align*}
where $\lambda \geq 0$ is a constant, controlling the trade-off between maximizing the effective utility $\sum_{i}U_i(x_i)$ and promoting link-rate allocation  $\sum_{i}\sum_{e \in {\cal E}_i}U_i(f_e^i)$. %
For any $\lambda>0$, the objective is strictly concave, so (NUM-NC) admits a unique global optimum, which is important for stability and consistent distributed operation. A larger $\lambda$ places more weight on link-level utilities, driving higher allocated link rates and better resource utilization, but potentially deviating from the solution that would be optimal under effective utilities alone. A simple heuristic for choosing $\lambda$ is to keep the two objective components on the same order.

Beyond strict concavity, the link-utility term serves two additional purposes in \ourcp{}. Firstly, it incentivizes allocating a nonzero rate on each usable link $e \in {\cal E}_i$. allowing flows to implicitly “probe” and track link availability without an explicit probing mechanism. Second, it encourages allocating as much capacity as permitted by the capacity and non-conservation constraints, thereby promoting non-conserved transmissions and improving efficiency in dynamic networks (as discussed in Section~\ref{sec:motivation}).

\subsubsection{Primal-Dual Iterative Algorithm}
\label{Approximate_Iterative_Algorithm}
Existing algorithms for NUM problems can be broadly categorized into three types: primal-based, dual-based, and primal-dual-based, depending on whether the iterative updates are applied to the primal variables, dual variables, or both simultaneously. Under NUM, the primal variables are the flow rates, while the dual variables are typically interpreted as link prices.
 To our knowledge, primal-based methods \cite{srikant2004mathematics} may not always provide optimal responses to changing network conditions as they do not directly consider link prices or dual variables. On the other hand, dual-based methods \cite{liu2015joint} focus on adjusting link prices to manage congestion and guide flow rates. However, if the adjustment parameter is not well-tuned, these methods can lead to oscillations in both link prices and flow rates. As a result,
for solving (NUM-NC), we opt for the primal-dual method, which can ensure both optimality and stability \cite{low2022analytical}.

For a given $\lambda>0$, the objective function is strictly concave, and hence there exists a unique optimal solution $\mathbf f^*$ to (NUM-NC).
Consider the Lagrangian form of (NUM-NC): %
\begin{align}
&L(\mathbf{f}, \mathbf{p}, \mathbf{q}) = \sum_{i}\Big(U_i(x_i) + \lambda \sum_{e \in {\cal E}_i}U_i(f_e^i)\Big) \label{equ:lagrangian}\\
&- \sum_{e \in \cal E}p_e\Big(\sum_{i:e \in {\cal E}_i} f^i_e - c_e\Big) - \sum_{i}\sum_{u\in \bar{\cal V}_i} q_{u}^i (f_{u^{\rightarrow}}^i - f_{u^{\leftarrow}}^i),\nonumber
\end{align}
where $\mathbf p=(p_{e})_{e \in \cal E}\geq \mathbf 0$ and $\mathbf q=(q_{u}^i)_{u\in \bar{\cal V}_i, i=1,\ldots,K}\geq \mathbf 0$ are the Lagrangian multipliers. We interpret $p_e$ as the price of link $e$ and $q_{u}^i$ as the node price attributed to user $i$ at its intermediate node $u$.
A flow control algorithm can be derived by solving the min-max problem: %
\begin{equation}
    \min_{\mathbf p\geq \mathbf 0, \mathbf q\geq \mathbf 0} \max_{\mathbf f\geq \mathbf 0} L(\mathbf{f}, \mathbf{p}, \mathbf{q}).
\end{equation}

Next, we present an iterative algorithm based on the primal-ascent dual-descent gradient method \cite{feijer2010stability, cherukuri2016asymptotic}. Let $f_e^i(t), p_e(t)$ and $q_u^i(t)$ denote the variables in the $t$-th iteration step. The update procedure of the Lagrangian variables is give by
\begin{align}
p_e(t+1) &= \bigg[p_e(t) + \gamma\Big(\sum_{i:e \in {\cal E}_i} f^i_e(t) - c_e\Big) \bigg]^+
\label{multipath_gradient_one}\\
q_{u}^i(t+1) &= \bigg[q_{u}^i(t) + \gamma\Big( f_{u^{\rightarrow}}^i(t) - f_{u^{\leftarrow}}^i(t)\Big)\bigg]^+
\label{multipath_gradient_two}
\end{align}
where $ \gamma > 0 $ is a step-size and $ [z]^+ = \max\{z, 0\} $. %
It is important to note that, as a consequence of the non-conserved flow constraints described in \eqref{flow_constraint}, the node price $q_u^i$ is always non-negative in our algorithm, which contrasts with the algorithm proposed in \cite{kar2001optimization}.

Let $U_i'$ denote the derivative of $U_i$. The primal variables $f_e^i$ for $e=(u,v)$, are updated according to the formula:
\begin{align}
  \label{case_four}
  f^i_e(t+1)=\Big[f^i_e(t) + \gamma \Big( & \mathbf{1} (v=d_i)U_i'(x_i(t))   + \lambda U_i'\big(f_e^i(t)\big) \nonumber  \\ & -p_e(t)+ q_{v}^i(t) - q_{u}^i(t)\Big)\Big]^+,
\end{align}
where $\mathbf 1$ is the indicator function. %
Moreover, we use the convention that $q_{s_i}^i(t)=q_{d_i}^i(t)=0$ which are not involved in the Lagrangian multipliers.

The allocated rate $f_e^i$ decreases if the link is congested (i.e., $p_e>0$) or if the starting node $u$ of the link is underutilized (i.e., $q_{u}^i>0$). Conversely, $f_e^i$ increases if the ending node $v$ of the link is underutilized (i.e., $q_{v}^i>0$). The term $\lambda U_i'\big(f_e^i(t)\big)$ provides additional force to increase $f_e^i$, since $U_i'\geq 0$ due to $U_i$ being an increasing function. In particular, when the utility function has $\lim_{f_e^i\rightarrow 0}U'(f_e^i)=\infty$, e.g., $U_i=\log$, this term ensures that $f_e^i$ is strictly positive.

\subsection{ODE-based Feedback Dynamical System}
\label{fluid_sec}
The primal-dual algorithm for the non-conserved NUM can be used to derive a congestion control scheme for \ourcp{}, as we will show in \S\ref{design_basics}. This scheme can be modeled as a feedback dynamical system governed by a set of ODEs, following the analytical approach used for TCP \cite{peng2014multipath,low2022analytical}. In this section, we extend this approach for congestion control under \ourcp{}, which enable us to analyze the stability and convergence of a broader class of congestion control designs inspired by the primal-dual algorithm. The proofs of existence, uniqueness, and stability are given in Appendices~\ref{app:existence_equilibrium}, \ref{app:uniqueness_equilibrium}, and~\ref{app:stability_equilibrium}, respectively.

\subsubsection{Non-conserved ODE model}
\label{fluid_model}
The allocation rate $\mathbf f(t)$ interacts with the link price $\mathbf p(t)$ and node price $\mathbf q(t)$ over time, creating a dynamic feedback loop. %
We capture these dynamics with ODEs that describe the evolution of rates and prices over time:
\begin{align}
\dot{\mathbf f}(t)&= \Phi_f \big(\mathbf f(t),\mathbf p(t),\mathbf q(t)\big),\\
\dot{\mathbf p}(t) &= \Phi_p \big(\mathbf f(t),\mathbf p(t),\mathbf q(t)\big),\\
\dot{\mathbf q}(t)  &= \Phi_q \big(\mathbf f(t),\mathbf p(t),\mathbf q(t)\big),
\end{align}
where the dot notation denotes time derivative of the respective variables, determined by the functions $\Phi_f$, $\Phi_p$ and $\Phi_q$. Inspired by the primal-dual algorithm in \eqref{multipath_gradient_one}, \eqref{multipath_gradient_two} and \eqref{case_four}, we model $\Phi_f$, $\Phi_p$ and $\Phi_q$ for \ourcp{} as follows
\begin{align}
\dot{f}_e^i &= \kappa_e^i(\mathbf{f}^i)\left[\phi_e^i(\mathbf{f}^i)+\Delta q_{e}^i-p_e \right]_{f_e^i}^+ \quad \quad e\in {\cal E}_i, \forall i,
\label{fluid_model_one}\\
\dot{p}_e &= \varepsilon_e \left[y_e - c_e\right]_{p_e}^+  \quad \quad e \in {\cal E},
\label{fluid_model_two}\\
\dot{q}_{u}^i &= \gamma_{u}^i \left[f_{u^{\rightarrow}}^i - f_{u^{\leftarrow}}^i\right]_{q_u^i}^+  \quad \quad u\in \bar{\cal V}_i, \forall i,
\label{fluid_model_three}
\end{align}
where time $t$ is omitted for simplicity. Therein, $\mathbf{f}^i = (f_e^i)_{e\in {\cal E}_i}$, $ \Delta q_{e}^i =q_v^i - q_u^i$ for $e=(u,v)$, and $y_e = \sum_{i:e\in {\cal E}_i}f_e^i$. For two scalar inputs $a$ and $b$, the function $[a]_{b}^+$ is defined as
\begin{equation*}
   [a]_{b}^+ =
  \begin{cases}
    a      & \quad \text{if } b>0, \\
    \max\{0, a\}  & \quad \text{if } b \leq 0.
  \end{cases}
\end{equation*}
It is used to ensure that $\mathbf{f}, \mathbf p$ and $\mathbf q$ remain nonnegative.

The ODE (\ref{fluid_model_one}) describes how the rate evolves for each user $i$ on their used links $e$, and (\ref{fluid_model_two}) and (\ref{fluid_model_three}) model how the link prices and node prices are updated. To preserve the decentralized nature of the congestion control while keeping them general, we define $\kappa_e^i$ and $\phi_e^i$ as functions of the per-user flow vector $\mathbf{f}^i$, rather than the global flow vector $\mathbf{f}$. Let $\bm \kappa(\mathbf f) = (\kappa_e^i(\mathbf{f}^i))_{e \in {\cal E}_i,\,i=1,\ldots,K}$ and $\bm \phi(\mathbf f) = (\phi_e^i(\mathbf{f}^i))_{e \in {\cal E}_i,\,i=1,\ldots,K}$. The update rules for link and node prices are controlled by the positive parameters $\varepsilon_e$ and $\gamma_{u}^i$, respectively.

The ODE model can be related to the primal-dual iterative algorithm for solving NUM, i.e., \eqref{multipath_gradient_one}-\eqref{case_four}, in the following form:
\begin{align}
\kappa_e^i(\mathbf{f}^i) &= \gamma,
\label{definition_one}\\
\phi_e^i(\mathbf{f}^i) &= \begin{cases}
       U_i'(f^i_{d_i^{\leftarrow}})+ \lambda U_i'(f_e^i), & \text{if $ e \in {\cal I}_i(d_i) $};\\
         \lambda U_i'(f_e^i), & \text{otherwise};
        \end{cases}
\label{definition_two}\\
\gamma_u^i &= \varepsilon_e = \gamma. \label{definition_three}
\end{align}

By appropriately choosing $\bm \kappa$ and $\bm \phi$, a congestion control scheme can be designed. In the remainder of this subsection, we explain how the choice of $\bm \kappa$ determines dynamic properties of the scheme, such as stability, while the structure of $\bm \phi$ governs equilibrium characteristics, including the existence and uniqueness of operating points. Furthermore, the parameters $\gamma_{u}^i$ and $\varepsilon_e$ also play important roles in shaping the dynamic response of the scheme.

\subsubsection{Dynamics and Stability of Congestion Control Algorithms}
\label{structural_properties}

We investigate a class of functions $\bm \kappa$ and $\bm \phi$ that satisfy the following conditions:
\begin{enumerate}
    \item For each user $i$ and $e \in {\cal E}_i$, and each $\mathbf f^i\geq\mathbf 0$, $ \kappa_e^i(\mathbf{f}^i) > 0 $.
    \item For each user $i$ and $e \in {\cal E}_i$, and each $\mathbf f^i\geq\mathbf 0$, $\phi_e^i(\mathbf{f}^i) \geq 0$. Moreover, $\phi_e^i(\mathbf{f}^i)$ is a continuous function of $\mathbf f^i$, and $\phi_e^i(\mathbf{f}^i) = 0$ only if $ f_{l}^i = \infty $ for some $l \in {\cal E}_i$.
\end{enumerate}
These conditions are natural for typical congestion control algorithms.

A point $(\mathbf{f}, \mathbf{p}, \mathbf{q})$ is called an equilibrium of (\ref{fluid_model_one})–(\ref{fluid_model_three}) if it satisfies, for all $i=1,\ldots,K$, $e\in\mathcal E_i$ and $u\in\mathcal{\bar V}_i$,
\begin{align}
\kappa_e^i(\mathbf{f}^i)\left[\phi_e^i(\mathbf{f}^i)+\Delta q_{e}^i-p_e\right]_{f_e^i}^+& = 0,
\label{fluid_model_one_}\\
\varepsilon_e \left[y_e - c_e\right]_{p_e}^+ &= 0,
\label{fluid_model_three_}\\
\gamma_{u}^i \left[ f_{u^{\rightarrow}}^i - f_{u^{\leftarrow}}^i \right]_{q_u^i}^+ &= 0.
\label{fluid_model_two_}
\end{align}
It can be checked that (\ref{fluid_model_one_}) is equivalent to
\begin{equation}\label{fluid_model_one_equivalent}
        \begin{cases}
        \phi_e^i(\mathbf{f}^i)+\Delta q_{e}^i-p_e = 0, & \text{if }  f^i_e > 0 ;\\
        \max\{0, \phi_e^i(\mathbf{f}^i)+\Delta q_{e}^i-p_e\} =0 , & \text{if } f^i_e \leq 0 .
        \end{cases}
\end{equation}
Since $f_e^i\geq 0$, (\ref{fluid_model_one_equivalent}) implies that
\begin{equation}\label{equivalent_one}
        \begin{cases}
        \phi_e^i(\mathbf{f}^i)+\Delta q_{e}^i-p_e = 0, & \text{if }  f^i_e > 0 ;\\
        \phi_e^i(\mathbf{f}^i)+\Delta q_{e}^i-p_e \leq 0, & \text{if }  f^i_e = 0 .
        \end{cases}
\end{equation}
Similarly, for \eqref{fluid_model_three_}, we have
\begin{equation}\label{equivalent_three}
        \begin{cases}
        y_e = c_e, & \text{if }  p_e > 0;\\
        y_e \leq c_e, & \text{if } p_e = 0.
        \end{cases}
\end{equation}
For \eqref{fluid_model_two_}, we have
\begin{equation}\label{equivalent_two}
        \begin{cases}
       f_{u^{\rightarrow}}^i = f_{u^{\leftarrow}}^i, & \text{if }  q_u^i > 0;\\
        f_{u^{\rightarrow}}^i \leq f_{u^{\leftarrow}}^i, & \text{if } q_u^i = 0.
        \end{cases}
\end{equation}

Since  $\phi_e^i(\mathbf{f}^i) \geq 0$ and $\phi_e^i(\mathbf{f}^i) = 0$ only if $ f_l^i = \infty $ for some $l \in {\cal E}_i$, according to \eqref{equivalent_one},
any finite equilibrium must have $p_e - \Delta q_{e}^i > 0$ for $e \in {\cal E}_i, \forall i$. In the following, we restrict our discussion to finite equilibria.
Define set $\mathcal D=\{(\mathbf p,\mathbf q):\mathbf p\geq\mathbf 0,\mathbf q\geq \mathbf 0,p_e- \Delta q_{e}^i > 0, \forall i, \forall e\in\mathcal E_i\}$, which is a polyhedron. %

\begin{assumption}
\label{assumption_one}
    For each user $i$ and any $(\mathbf p,\mathbf q)\in\mathcal D$, the function $\bm\phi$ ensures the existence of a nonnegative solution $\mathbf{f}^i$ to (\ref{equivalent_one}). We denote such a solution by $\mathbf{f}^i(\mathbf{p}, \mathbf{q})=(f_e^i(\mathbf{p}, \mathbf{q}))_{e\in {\cal E}_i}$ to make explicit its dependence on $\mathbf p$ and $\mathbf q$. For link $e=(u,v)$, holding the remaining variables fixed, $f_e^i(\mathbf{p}, \mathbf{q})$  is separately continuous in $p_e$ and $q_u^i$.
    Further, $f_e^i(\mathbf{p}, \mathbf{q})$ is non-increasing in $p_e$ with $\lim_{p_e \rightarrow \infty}f_e^i(\mathbf{p}, \mathbf{q}) = 0$; it is non-decreasing in $q_v^i$ and non-increasing in $q_u^i$.%
\end{assumption}
This condition highlights the impact of node prices and link prices on allocation rates. Based on this condition, we can establish the following theorem. %

\begin{theorem}[Existence of Equilibrium] \label{existence_equilibrium} Suppose Condition~\ref{assumption_one} holds, then (\ref{fluid_model_one})-(\ref{fluid_model_three}) has at least one equilibrium.
\end{theorem}

Next, we present conditions of $\bm\phi$ under which the equilibrium is unique and stable. We first make some definitions.
For each user $i$, let $ {\bm \phi}^i(\mathbf{f}^i) = (\phi_e^i(\mathbf{f}^i))_ {e \in {\cal E}_i}$. We use two matrices to describe each user's flow-graph. One is link embedding matrix: $\mathbf{H}_i \in \{0, 1\}^{|{\cal E}|\times|{\cal E}_i|}$. %
Its entries are $(\mathbf{H}_i)_{jk} = 1 $ if the global link $j$ in $\mathcal E$ is the $k$-th link in $\mathcal E_i$ and 0 otherwise. In particular, if $\mathcal E_i=\mathcal E$, $\mathbf{H}_i$ is an identity matrix. The other is node-link incidence matrix: $\mathbf{G}_i \in \{0, -1, 1\}^{|\bar{\cal V}_i|\times|{\cal E}_i|}$. For the $k$-th directed link in $\mathcal E_i$, $(\mathbf{G}_i)_{jk} = 1 $ if node $j$ is the transmitting node of $k$, $(\mathbf{G}_i)_{jk} = -1 $ if node $j$ is the receiving node of $k$ and 0 otherwise. Define a block matrix that collects all users' matrices:
\begin{equation*}
\mathbf{M} =
    \begin{bmatrix}
        \mathbf{H}_1^{\top} & \mathbf{G}_1^{\top} & \mathbf{0} & \cdots & \mathbf{0} \\
        \mathbf{H}_2^{\top} & \mathbf{0} & \mathbf{G}_2^{\top} & \cdots & \mathbf{0} \\
        \vdots & \vdots & \vdots & \ddots & \vdots \\
        \mathbf{H}_K^{\top} & \mathbf{0} & \mathbf{0} & \cdots & \mathbf{G}_K^{\top}
    \end{bmatrix}.
    \end{equation*}

\begin{assumption}
\label{assumption_two}
    For each user $i$ and link $e \in {\cal E}_i$, $\phi_e^i(\mathbf{f}^i) = \infty$ if and only if $f_{e}^i = 0$.
\end{assumption}

\begin{assumption}
\label{assumption_three}
    For each user $i$ and each $\mathbf{f}^i\geq \mathbf 0$, the function ${\bm \phi}^i(\mathbf{f}^i)$ is continuously differentiable, and the symmetric part of its Jacobian, namely $\frac{1}{2}(\frac{\partial{\bm \phi}^i(\mathbf{f}^i)}{\partial \mathbf{f}^i}+(\frac{\partial{\bm \phi}^i(\mathbf{f}^i)}{\partial \mathbf{f}^i})^{\top})$ is negative definite.
\end{assumption}

\begin{assumption}
\label{assumption_four}
$\mathbf{M}$ has full column rank.
\end{assumption}

Conditions \ref{assumption_two}-\ref{assumption_three} specify the requirements for ${\bm \phi}^i(\mathbf{f}^i)$. According to \eqref{equivalent_one}, Condition \ref{assumption_two} implies that for finite equilibrium, we have $f_{e}^i > 0$. Because the Jacobian characterizes the dynamics near an equilibrium, Condition \ref{assumption_three} implies local stability: sufficiently small perturbations decay over time, and the state returns to the equilibrium.

 Condition \ref{assumption_four} depends on the network topology and user's flow-graph. Since $ |{\cal E}_i| > |\bar{\cal V}_i|$ for all $i $, matrix $\mathbf{M}$ becomes a tall matrix when the number of users is sufficiently large. In this case, Condition \ref{assumption_four} is likely to hold with high probability.

\begin{theorem}[Uniqueness of equilibrium] \label{uniqueness_equilibrium}
    Suppose Condition \ref{assumption_two}-\ref{assumption_four} hold, then (\ref{fluid_model_one})-(\ref{fluid_model_three}) has at most one finite equilibrium.
\end{theorem}
Theorem \ref{existence_equilibrium} and \ref{uniqueness_equilibrium} indicate that (\ref{fluid_model_one})-(\ref{fluid_model_three}) has a unique finite equilibrium under Condition \ref{assumption_one}-\ref{assumption_four}.

\begin{theorem}[Stability of equilibrium] \label{stability_equilibrium}
In addition to Conditions~\ref{assumption_one}–\ref{assumption_four}, suppose
$\kappa_e^i(\mathbf f^i) \triangleq \kappa_e^i(f_e^i)$ for all $e \in \mathcal E_i$ and all $i$ (i.e., $\kappa_e^i$ depends only on the local component $f_e^i$). Then the unique finite equilibrium is globally asymptotically stable: for any initial condition with $\mathbf f(0)\ge \mathbf 0$, $\mathbf p(0)\ge \mathbf 0$, and $\mathbf q(0)\ge \mathbf 0$, the trajectory $(\mathbf f(t),\mathbf p(t),\mathbf q(t))$ generated by \eqref{fluid_model_one}–\eqref{fluid_model_three} converges to the unique finite equilibrium as $t \to \infty$.
\end{theorem}

\subsection{Connecting the ODE Model and NUM}
Consider the NUM-NC problem and its Lagrangian in \eqref{equ:lagrangian}. Since the problem is convex and Slater’s condition holds, the KKT conditions are necessary and sufficient for global optimality, and are stated as follows:
\begin{itemize}
\item Primal feasibility: $f_e^i \ge 0$ for all $i,e$; $y_e \le c_e$ for all $e$; $f_{u^{\rightarrow}}^i \le f_{u^{\leftarrow}}^i$ for all $i,u$.
\item Dual feasibility: $p_e \ge 0$ for all $e$; $q_u^i \ge 0$ for all $i,u$.
\item Complementary slackness: $p_e\big(y_e - c_e\big)=0$ for all $e$; $q_u^i\big(f_{u^{\rightarrow}}^i - f_{u^{\leftarrow}}^i\big)=0$ for all $i,u$.
\item Stationarity (for each $i$ and $e\in\mathcal E_i$):
\[
\frac{\partial U_i(x_i)}{\partial f_e^i} + \lambda\,U_i'(f_e^i)\;-\;p_e\;+\;\Delta q_e^i \;\in\; \mathcal N_{\mathbb R_+}(f_e^i),
\]
where
$\mathcal N_{\mathbb R_+}(f_e^i)$ is the normal cone to $\mathbb R_+$ at $f_e^i$, i.e.,
$\mathcal N_{\mathbb R_+}(f_e^i)=\{0\}$ if $f_e^i>0$ and $\mathcal N_{\mathbb R_+}(f_e^i)=(-\infty,0]$ if $f_e^i=0$.
\end{itemize}

The distributed primal–dual algorithm \eqref{multipath_gradient_one}-\eqref{case_four} for the NUM-NC can be cast as a ODE-based feedback dynamical system by specifying  $\kappa_e^i, \phi_e^i,\gamma_u^i$ and $\epsilon_e$ as defined in \eqref{definition_one}-\eqref{definition_three}. The ODE model’s equilibrium, if it exists, satisfies the KKT conditions and hence coincides with the NUM optimizer.

\begin{theorem}\label{theorem:converge}
The primal-dual iterative algorithm, described by \eqref{multipath_gradient_one}-\eqref{case_four}, ensures that $\bm\phi$ given in (\ref{definition_two}) satisfies Condition \ref{assumption_one}-\ref{assumption_three}. If Condition \ref{assumption_four} also holds, the algorithm converges to the unique finite equilibrium.
\end{theorem}

Theorem \ref{theorem:converge} then follows directly from Theorem~\ref{stability_equilibrium}.
The proof in Appendix~\ref{sec:connecting} makes explicit the role of the regularization term $\lambda \sum_{e \in {\cal E}_i}U_i(f_e^i)$ in NUM-NC. Without this term, the Jacobian $\frac{\partial{\bm \phi}^i}{\partial\mathbf{f}^i}$ is symmetric but only negative semidefinite, violating Condition \ref{assumption_three}. The regularization term renders the Jacobian strictly negative definite, thereby ensuring uniqueness of the solution.

Next, we ask under what conditions an ODE-based feedback dynamical system admits a NUM interpretation. Appendix~\ref{app:existence_utility_function} gives the proof of the following theorem.

\begin{theorem}[NUM Interpretation of ODE Model] \label{existence_utility_function}
 Consider the ODE model \eqref{fluid_model_one}-\eqref{fluid_model_three}, and suppose it admits an equilibrium. There exists a utility function whose associated NUM-NC and dual have this equilibrium as the optimal primal-dual solution if and only if, for each $i$, ${\bm\phi}^i(\mathbf f^i)$ has a continuous and symmetric Jacobian; equivalently, $$\frac{\partial{\bm \phi}^i}{\partial\mathbf{f}^i}(\mathbf{f}^i) = \bigg[\frac{\partial{\bm \phi}^i}{\partial\mathbf{f}^i}(\mathbf{f}^i)\bigg]^{\top}, \forall \mathbf f^i\geq \mathbf 0.$$
\end{theorem}

\section{CNCP Flow Control Schemes}
\label{design_basics}

In this section, we introduce flow control schemes for \ourcp{}, grounded in the theoretical framework developed in the previous section.

\subsection{Hop-by-Hop Flow Control in \ourcp{}}
\label{sec:hbhcc}
The ODE model in \eqref{fluid_model_one}-\eqref{fluid_model_three} provides a general framework for flow control in \ourcp{}. A concrete scheme follows by specifying the parameters and local state each network node maintains. Each node $u$ keeps $p_e$ for its outgoing links $e$, and if $u \in {\mc V}_i$, the per-user variables $q_u^i$ and $f_e^i$. Node $u$ updates $p_e$ and $q_u^i$ according to
\begin{align}
  p_e(t+1) &= \left[p_e(t) + \varepsilon_e (y_e - c_e)\right]^+, \label{general_ode_link}\\
  q_u^i(t+1) &= \left[q_u^i(t) + \gamma_{u}^i (f_{u^{\rightarrow}}^i - f_{u^{\leftarrow}}^i)\right]^+. \label{general_ode_node}
\end{align}
These update rules are decentralized: all required quantities are locally measurable or aggregable at node $u$.

Node $u$ updates $f_e^i$ according to
\begin{equation}
  f_e^i(t+1) = \left[f_e^i(t) + \kappa_e^i(\mathbf{f}^i)\left(\phi_e^i(\mathbf{f}^i)+\Delta q_{e}^i-p_e\right) \right]^+. \label{general_ode_rate}
\end{equation}
Here $\Delta q_{e}^i$ can be obtained by local message passing from the next hop node $v$ on link $e$. In general, $\kappa_e^i$ and $\phi_e^i$ can depend on the entire per-user flow vector $\mathbf f^i$, which would typically require multi-hop message passing throughout the network. However, they can be chosen to rely only on local neighbor information. In particular, the constructions in \eqref{definition_one} and \eqref{definition_two} depend solely on local information and correspond to a primal-dual algorithm for the NUM problem. Although other designs for $\kappa_e^i$ and $\phi_e^i$ are possible, this particular form suffices to illustrate the benefits of non-conserved flow control.

We present two locally implementable flow control schemes for \ourcp{}: the first strictly adheres to the primal-dual algorithm, while the second integrates the queuing process to further reduce both computation and communication overhead.

\subsection{Basic Scheme}
\label{basic_scheme}
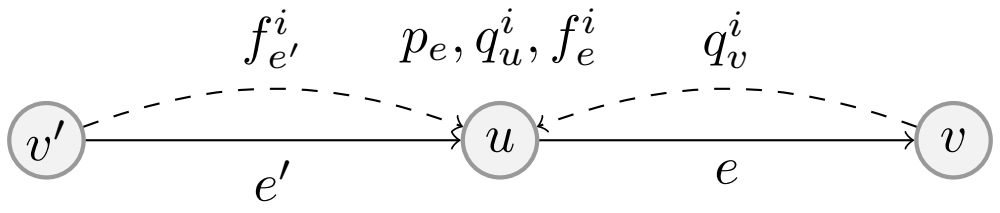
\begin{figure}[htbp]
  \centering
  \begin{tikzpicture}[font=\small]
    \node[mid] (a) at (0,0) {$v'$};
    \node[mid] (u) at (3,0) {$u$} edge[<-] node[below] {$e'$} (a);
    \node[mid] (b) at (6,0) {$v$} edge[<-] node[below] {$e$} (u);
    \node[above=1mm of u] {$p_e, q_u^i, f_e^i$};
    \draw[bend left=20,dashed,->] (a) to node[above,pos=0.5] {$f_{e'}^i$} (u);
    \draw[bend right=20,dashed,->] (b) to node[above,pos=0.5] {$q_{v}^i$} (u);
  \end{tikzpicture}
  \caption{Illustration of the basic hop-by-hop congestion control scheme.}\label{fig:hh1}
\end{figure}

Our basic scheme is a direct implementation of the primal-dual iterative algorithm. Each node $u \in {\mc V}_i$ maintains local values $p_e$ for its outgoing links $e$, $q_u^i$ and $f_e^i$, updated according to \eqref{multipath_gradient_one}, \eqref{multipath_gradient_two},  and \eqref{case_four}. During message passing, node $u$ receives $q_v^i$ from each next-hop node $v\in {\mc V}_i$ and $f_{(v',u)}^i$ from each previous-hop node $v'\in {\mc V}_i$. See Fig.~\ref{fig:hh1} for the directions of message passing between nodes.

Note that $q_{d_i}^i=0$. The destination node feeds back the user's utility: after aggregating the incoming per-user rates on the final hop to obtain $f^i_{d_i^\leftarrow}$, it calculates $U_i'(x_i)$ and feeds this value back to its adjacent upstream nodes. This utility signal drives upstream rate updates to promote fairness across users.

Recall that $f_e^i$ is the allocated rate for user $i$ on link $e$. The actual communication rate of user $i$ on link $e$, denoted by $\hat f_e^i$, may not be the same as $f_e^i$. Therefore, a packet-level scheduling mechanism is needed to make $\hat f_e^i$ track $f_e^i$. In the basic scheme, we pace transmissions from the user queue to the link queue by setting the inter-packet interval $I_e^i = L/f_e^i$, where $L$ is the size of the coded packet. The value of $I_e^i$ is updated whenever $f^i_e$ changes. During each interval, one packet is transferred from the user queue to the link queue. If the user queue is empty, no packets are transferred.

Synchronizing variable updates across nodes is impractical, so each node manages its own update timing. Let $T_e$ denote the period between updates of $f_e^i$ for all users $i$ traversing link $e$. If $T_e$ is too small, frequent message passing incurs high communication overhead. If $T_e$ is too large,  the system may fail to track optimal allocations under dynamics. We evaluate the impact of $T_e$ in \S\ref{eval_interval}, which suggests setting $T_e$ to the one-hop RTT on link $e$. After $f_e^i$ is updated, the value is propagated to the next hop nodes, e.g., node $v$, which update $q_v^i$ and return it in time for the next $f_e^i$ update.

\subsection{Refined Scheme}
\label{refined_scheme}
At each node $u$, the basic scheme incurs computational costs to update $p_e$ using \eqref{multipath_gradient_one}, $q_u^i$ using
\eqref{multipath_gradient_two}, and $f_e^i$ using \eqref{case_four}.
Communication costs include feedback of $q_v^i$ and
feed-forward of $f_{e'}^i$, as illustrated in Fig.~\ref{fig:hh1}.
To reduce these costs, we introduce a refined scheme that utilizes the queuing system. For a node $ u\in{\mc V}_i$ and a link $e=(u,v)\in \mc E_i$, we use the actual rate $\hat f_e^i$ in place of $f_e^i$ when updating $p_e$ and $q_u^i$, i.e.,%
\begin{align}
p_e(t+1) &= \bigg[p_e(t) + \gamma\Big(\sum_{i:e \in {\cal E}_i} \hat f^i_e(t) - c_e\Big) \bigg]^+,
\label{_gradient_one}\\
q_{u}^i(t+1) &= \bigg[q_{u}^i(t) + \gamma\Big( \hat f_{u^{\rightarrow}}^i(t) - \hat f_{u^{\leftarrow}}^i(t)\Big)\bigg]^+,
\label{_gradient_two}
\end{align}
where $\hat f_{u^{\rightarrow}}^i = \sum_{e \in {\cal O}_i(u)} \hat f^i_e$ and $\hat f_{u^{\leftarrow}}^i = \sum_{e \in {\cal I}_i(u)} \hat f^i_e$.

We further observe that the values of $p_e$ and $q_u^i$ obtained from
the above formulas naturally correspond to the link and user queue, respectively. For each link $e$, let
$P_e(t)$ denote the occupied size of the link queue at the $t$-th
update step.  For the user $i$'s queue at node $u$, let
$Q_u^i(t)$ denote the unoccupied (available) queue size at update step $t$. Denote by $T$ the time interval between two update steps.
Then we have
\begin{align}
P_e(t+1) &= \bigg[P_e(t) + T\Big(\sum_{i:e \in {\cal E}_i} \hat f^i_e(t) - c_e\Big) \bigg]^+,
\label{_one}\\
 Q_{u}^i(t+1) &= \bigg[ Q_{u}^i(t) + T\Big( \hat f_{u^{\rightarrow}}^i(t) - \hat f_{u^{\leftarrow}}^i(t)\Big)\bigg]^+.
\label{_two}
\end{align}
Suppose initially $p_e(0) = \frac{\gamma}{T} P_e(0)$ and $q_u^i(0) = \frac{\gamma}{T} Q_u^i(0)$.
By comparing \eqref{_gradient_one} with \eqref{_one} and \eqref{_gradient_two} with \eqref{_two}, we get for $t>0$,
\begin{equation}
  \label{eq:3}
  p_e(t) = \frac{\gamma}{T} P_e(t), \quad q_u^i(t) = \frac{\gamma}{T} Q_u^i(t).
\end{equation}
Therefore, there is no need to estimate $\hat f_e^i$ for the explicit computation of \eqref{_gradient_one} and \eqref{_gradient_two}. Instead, we update $p_e$ and $q_u^i$ directly from locally observed queue metrics: by appropriately mapping $P_e$ and $Q_u^i$ to their corresponding price increments. These measurements reflect link and user queue utilization and are typically accessible through practical network devices. At the destination node $d_i$, the feedback value can be calculated with $\hat f^i_{d_i^{\leftarrow}}$ replacing $ f^i_{d_i^{\leftarrow}}$, and $\hat f^i_{d_i^{\leftarrow}}$ is the measured aggregate receiving rate at the destination.

In summary, under the refined scheme, each node $u\in {\mc V}_i$ updates $f_e^i$ using \eqref{case_four}, and determines $p_e$ and $q_u^i$ using \eqref{eq:3}, leveraging the readily accessible $P_e$ and $Q_u^i$. Hence the computational costs of $p_e$ and $q_u^i$ are reduced. Communication is limited to feedback of $q_v^i$ from next hop nodes, eliminating the need to feed-forward $f_{e'}^i$ as required in the basic scheme. The refined scheme adopts the same packet-level scheduling mechanism as the basic scheme. In \S\ref{sec:comtwo}, we compare the refined and basic schemes via simulations and show that they converge to similar resource allocation results.

\section{Implementation of CNCP}
\label{imp_opt}
We describe how \ourcp{} is implemented in a simulated network environment to enable quantitative evaluation. Based on this simulation, we answer the following questions: What performance differences arise between the basic and refined schemes? (\S\ref{sec:comtwo}). How sensitive is \ourcp{} to parameters such as the congestion control update interval and file size? (\S\ref{eval_interval} and \S\ref{window_based_transmission}). What additional benefits can be realized by employing a window-based scheduling strategy at the source nodes, particularly for small files? (\S\ref{window_based_transmission}). What impact does the LIFO operation of the user queue have on key performance metrics such as FCT? (\S\ref{impact_lifo})

\subsection{Simulation Setup}
\label{sec:exsetup}

We implement \ourcp{} in \textit{ns.py}, a Python-based discrete-event network simulator~\cite{networksimulator}. \textit{ns.py} simulates network communication at the packet level and can model the behavior of network links and devices.
Our implementation follows the design of \ourcp{} described in \S\ref{sec:commu_model}, \S\ref{sec:non-conserved-flow-control} and  \S\ref{design_basics}.

\subsubsection{Network Topology}
\begin{figure}[htbp]
    \centering
    \begin{tikzpicture}[scale=1.2,font=\footnotesize,
      nc/.style={fill=blue!20,font=\footnotesize,inner
        sep=0pt,minimum size=3pt}]

      \node[mid] (j) at (0,0) {$j$};
      \node[mid] (k) at (-0.7,-1.3) {$k$}
      edge [-] node[auto]{8 ms} coordinate (as) (j);
      \node[mid] (i) at (1.2,-0.9) {$i$}
      edge [-] node[auto]{10 ms} coordinate (as) (k)
      edge [-] node[auto, yshift=1mm]{8 ms} coordinate (as) (j);
      \node[mid] (h) at (0,-1.9) {$h$}
      edge [-] node[auto] {4 ms} (k);
      \node[mid] (g) at (2.5,-1.1) {$g$}
      edge [-] node[auto, xshift=2mm] {5 ms} (i);
      \node[mid] (f) at (2.5,-2.1) {$f$}
      edge [-] node[auto] {5 ms} (g)
      edge [-] node[auto, xshift=3mm] {15 ms} (h);
      \node[mid] (e) at (3.5,-1) {$e$}
      edge [-] node[auto, xshift=-3mm] {5 ms} (g);
      \node[mid] (d) at (4,-1.8) {$d$}
      edge [-] node[auto, xshift=-2mm] {10 ms} (f)
      edge [-] node[auto, xshift=1mm, yshift=1mm] {5 ms} (e);
      \node[mid] (c) at (3.2,-0.4) {$c$}
      edge [-] node[auto, yshift=-1mm] {3 ms} (e);
      \node[mid] (a) at (5,-0.5) {$a$}
      edge [-] node[auto, swap, xshift=-2mm] {8 ms} (c);
      \node[mid] (b) at (4.8,-1) {$b$}
      edge [-] node[auto, yshift=-1mm] {2 ms} (a)
      edge [-] node[auto] {4 ms} (d);
    \end{tikzpicture}
    \caption{Abilene network. The link labels denote the propagation delay.}
    \label{fig:Abilene_topology}
\end{figure}
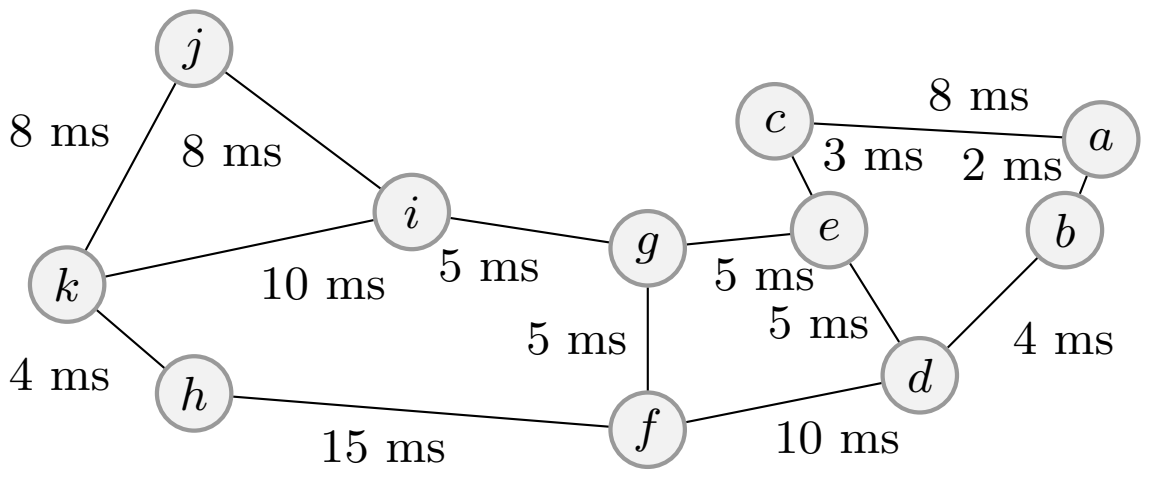

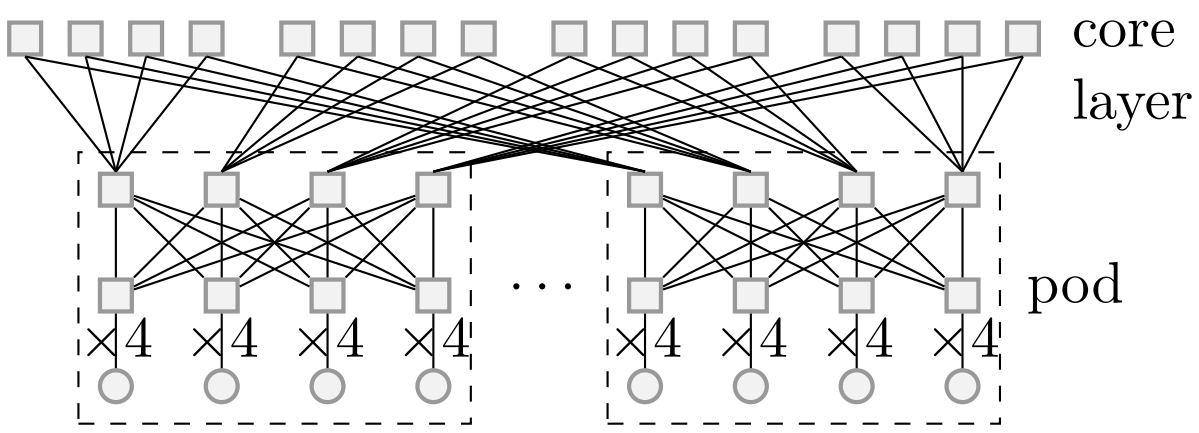
\begin{figure}[htbp]
  \centering
  \begin{tikzpicture}[router/.style={rectangle,draw=gray!80,fill=gray!10,thick,inner
      sep=1pt,minimum size=6pt}]
    \foreach \i in {0,1,2,3}
    {
      \foreach \j in {0,1,2,3}
      {
        \node[router] (r\i\j) at (\i*1.8+\j*0.4-0.6,1) {};
      }
    }

    \foreach \i in {0,1,2,3}
    {
      \node[router] (a\i) at (\i*0.7,0) {};
      \foreach \j in {0,1,2,3}
      {
        \draw (a\i.north) -- (r\i\j.south);
      }
    }
    \foreach \i in {0,1,2,3}
    {
      \node[router] (b\i) at (\i*0.7,-0.7) {};
      \foreach \j in {0,1,2,3}
      {
        \draw (b\i) -- (a\j);
      }
      \node[mid,minimum size=6pt] (s\i) at (\i*0.7,-1.3) {} edge[-] node {$\times 4$} (b\i);
    }
    \node[draw,dashed,fit=(a0) (a3) (s0) (s3)] (pod) {};

    \node[right=3pt of pod] {$\cdots$};

    \begin{scope}[xshift=3.5cm]
      \foreach \i in {0,1,2,3}
      {
        \node[router] (a\i) at (\i*0.7,0) {};
        \foreach \j in {0,1,2,3}
        {
          \draw (a\i.north) -- (r\i\j.south);
        }
      }
      \foreach \i in {0,1,2,3}
      {
        \node[router] (b\i) at (\i*0.7,-0.7) {};
        \foreach \j in {0,1,2,3}
        {
          \draw (b\i) -- (a\j);
        }
        \node[mid,minimum size=6pt] (s\i) at (\i*0.7,-1.3) {} edge[-] node {$\times 4$} (b\i);
      }
      \node[draw,dashed,fit=(a0) (a3) (s0) (s3)] (pod) {};
    \end{scope}
    \node[right=1pt of pod] (t8) {pod};
    \node[right=2pt of r33,align=left,yshift=-7pt] {core\\layer};
  \end{tikzpicture}
  \caption{Topology of a data center network. A circle represents a server and a square represents a switch. The part inside the dashed box is a pod, where each switch in the lower layer connects to $4$ servers. There are in total $8$ pods in the network, which connect to the core layer in the same way.}
  \label{fig:dcn_topology}
\end{figure}

We consider two network topologies.
The first is the Abilene network, shown in Fig.~\ref{fig:Abilene_topology}, which was a backbone network created by the Internet2 community~\cite{abilene}. The per-link one-way propagation delays are annotated in the figure.
The second is a DCN with a three-tier fat-tree topology~\cite{al2008scalable}, shown in Fig.~\ref{fig:dcn_topology}. It has $128$ single-interface servers and $80$ eight-port switches, with $16$ switches positioned in the core layer, and two layers of $4$ switches in each of the $8$ pods. Each switch in the lower layer is connected to $4$ servers. Each link has a one-way propagation delay of  $1$ \textmu s. Unless otherwise specified, each link has capacity $100$ Mbps in the Abilene network and $100$ Gbps in the DCN.

In both topologies, we evaluate multipath operation. For Abilene, three shortest paths are predetermined for each user. The flow-graph for \ourcp{} is constructed by combining these three paths. For the DCN, if a user's source and destination nodes are in the same pod, it has $4$ shortest paths; otherwise, it has $16$ shortest paths. The flow-graph for \ourcp{} is the union of these paths. We also evaluate a single-path setting in the DCN, where each user is assigned a random shortest path.

\subsubsection{Erasure Coding}
Each packet is $1$ KB in size, and a file typically consists of multiple packets, making packet-level erasure coding non-trivial. As noted in~\cite{shokrollahi2011raptor}, the decoding failure probability for RaptorQ codes decreases exponentially with the absolute overhead $o$ (i.e., the number of extra packets beyond the $M$ message packets). Specifically, when $o=2$, the decoding failure probability is below $10^{-6}$. Notably, decoding succeeds with zero overhead in more than $99\%$ of cases.

In our simulations, for large files (e.g., $\geq 1000$ message packets), we emulate the performance of fountain codes without actual encoding or decoding. We fix $o=2$ and declare a file successfully decoded if the number of received coded packets is at least $M+o$. For small files ($<1000$ message packets), we use the RaptorQ code implementation from~\cite{raptorqimplementation} for actual encoding and decoding.

\subsubsection{Congestion Control}

We use a logarithmic utility, i.e., $U_i=\log$, which yields proportionally fair allocations \cite{kelly1998rate}. This choice also ensures that the allocated rate of an active user is nonzero for each link accessible to the user, as discussed in \S\ref{Approximate_Iterative_Algorithm}. For the term $\lambda \sum_i \sum_{e\in \mc E_i}U_i(f_e^i)$ in the objective function of (NUM-NC), we use $\lambda = 0.1$. To initialize the flow variables, we set $f_e^i=c_e/|\{j:e\in{\cal E}_j\}|$, i.e., we distribute the link capacity evenly among users. When a user departs, its allocation is released and the remaining capacity on each affected link is evenly reallocated among the remaining users.
The step size for variable updates is set to $\gamma = 0.01$. Appendices~\ref{app:convergence-verification} and~\ref{app:lambda} examine convergence and the choice of $\lambda$.

\subsubsection{Metric}
We consider two evaluation metrics. First, \textit{File Completion Time (FCT)} is the elapsed time from a file’s arrival at the source node to the moment the source node receives its decode acknowledgment. Second, \textit{user throughput} (goodput) is defined as $S/T_{obs}$, where $T_{obs}$ is the observation period and $S$ is the total size of files successfully received and decoded at the destination during $T_{obs}$.

\subsection{Comparison between Basic and Refined Schemes}
\label{sec:comtwo}

\begin{figure}[htbp]
  \centering
  \includegraphics[width=.78\linewidth]{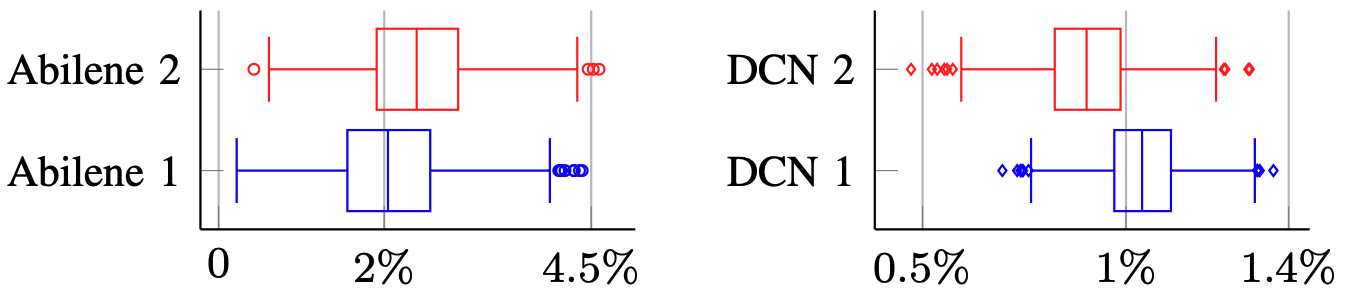}
  \caption{Comparison between the basic and refined congestion control schemes. Abilene 1 and 2 correspond to the statistics of $d_x$ under sampling pattern 1 and 2, respectively. The same applies to the DCN.}%
  \label{fig:twocc}
\end{figure}

We first evaluate the basic and refined congestion control schemes described in \S\ref{basic_scheme} and \S\ref{refined_scheme} using our simulation platform. We run both schemes on identical network settings and record their respective converged %
user throughput vectors, $(x_i)_{i=1,\ldots,K}$ and $(\hat x_i)_{i=1,\ldots,K}$. To quantify relative differences, we report $d_x=\frac{1}{K} \sum_{i} \frac{|x_i-\hat x_i|}{x_i}$.
We test a variety of network settings and summarize the statistics of $d_x$ in Fig.~\ref{fig:twocc}.

For both the Abilene network and the DCN, we consider two sampling patterns for network settings: (1) a fixed number of users with varying link capacities; and (2) fixed per-link capacities ($100$ Mbps for the Abilene network and $100$ Gbps for the DCN) with a varying number of users. In both patterns, each user's source and destination are chosen uniformly at random. File sizes are sufficiently large that sources remain backlogged during the observation period.
For each topology and sampling pattern, we generate $1000$ random configurations and record the converged user throughputs under both schemes.

As shown in Fig.~\ref{fig:twocc}, the two schemes deliver nearly identical performance across all network settings. In the Abilene network, the median relative difference is below $2.5\%$, with a maximum of approximately $4.5\%$. For the DCN, the median difference is around $1\%$, and the maximum stays within $1.4\%$. Given these minimal differences, we report results for the refined scheme only in the following sections. Appendix~\ref{app:scheme-cost} compares the computation and communication costs of the two schemes.

\subsection{Background Traffic}
\label{background_traffic}
We consider the network dynamics caused by background traffic.
In real networks, many short flows---often one or a few packets---receive high priority, creating bursty, unpredictable bandwidth demand and causing fluctuations in the capacity available to lower-priority, long-lived flows~\cite{raiciu2011improving, backpressure}. To capture this in our simulations, we model the bandwidth consumed by background traffic on each link as a stochastic process, denoted by $G$. The network employs a Quality of Service (QoS) mechanism that prioritizes short flows, ensuring their demand is met first. As a result, the bandwidth available for transmitting our scheduled files on a link is the residual capacity after accounting for $G$'s consumption. Below, we detail how $G$ is generated and justify this modeling choice.

Specifically, we model $G$ as a piecewise constant process whose change points follow a Poisson process with rate $\theta$. Equivalently, the durations between successive changes are i.i.d. exponential with mean $1/\theta$. This choice is motivated by the common assumption that short-flow arrivals on a link follow a Poisson process. That is, arrivals are independent and memoryless, which implies exponentially distributed inter-arrival times with mean $1/\theta$ ~\cite{cho2017credit, li2023towards}.

Accurately capturing the bandwidth reserved for short flows is challenging because it depends on time-varying demand, link conditions, and operator strategy. To model the cumulative effect of these factors, we draw the new value of $G$ at each change point from a Gaussian $\mathcal N(\mu,\sigma^2)$ truncated to the interval $[\mu-d,\mu+d]$. Samples falling outside this interval are rejected and resampled. The truncation parameter $d$ prevents unrealistic over-allocation. We require $d\leq \mu$ and $\mu+d$ to be strictly less than the link capacity.

In summary, $G$ is governed by the parameters $(\theta, \mu, \sigma^2, d)$, and the background-traffic processes are independent across links. The simulation settings are summarized in Table \ref{setting_summary}.
For the Abilene network (Setting 1), we consider three users with source-destination pairs $(a, g)$, $(d, k)$, and $(f, j)$.
For the DCN (Settings 2-4), we consider $32$ users whose sources and destinations are selected uniformly at random from the $128$ servers without replacement.

\begin{table}[htbp]
\centering
\begin{threeparttable}
\caption{Simulation settings for background traffic} \label{setting_summary} 		\begin{tabular}{cccccccc}
			\toprule
			  Setting & Network & $1/\theta$ & $\mu$ & $\sigma^2$ & $d$ &\# User  & Path \\
			\hline
                $1$ & Abilene & $20$ ms & $20$ & $25$ & $5$ & $3$ & multipath\\
                $2$ & DCN &$10$ \textmu s & $50$  & $25$ & $10$ & $32$ & multipath\\
                $3$ & DCN &$10$ \textmu s & $20$ & $25$ & $5$ & $32$ & single path\\
                $4$ & DCN & $20$ \textmu s & $20$ & $100$ & - \tnote{a} & $32$ & single path\\
            \bottomrule
		\end{tabular}
\begin{tablenotes}[flushleft]
\footnotesize \item[a] “-” indicates that samples are discarded only when they fall outside the available bandwidth range.
\end{tablenotes} \end{threeparttable}
\end{table}

\subsection{Impact of the Rate Update Interval}
\label{eval_interval}
\begin{figure}[htbp]
    \centering
\begin{tikzpicture}
      \pgfplotsset{
        every axis legend/.append style={
          font=\footnotesize,
          at={(0.45,1.03)},
          anchor=south,
          draw=none,
          mark options={solid},
        },
      }
      \begin{axis}[font=\footnotesize,
        xlabel= {$T_e$} (microsecond),
        ylabel=throughput (Gbps),
        ymin=66,ymax=71,
        axis lines=left,
        axis line style= -,
        xtick align=inside,
        ytick align=inside,
        ytick distance=1,
        xtick={1,2,3,4,5,6,7,8,9},
        xticklabels={0.5, 1, 2, 3, 4, 5, 6, 7, 8},
        width=10cm,height=5.4cm,
        grid=both,
        mark size=1.5pt,
        mark options={solid},
        legend columns=3]
        \addplot[mark=*,red,densely dotted,thick]  coordinates {(1, 70.57) (2, 70.51) (3, 70.20) (4, 69.25) (5, 68.92) (6, 68.74) (7, 67.87) (8, 67.31) (9, 66.84)};
      \end{axis}
    \end{tikzpicture}
\caption{Average throughput versus update interval $T_e$ in the single-path DCN.}
\label{fig:find_update_interval}
\end{figure}
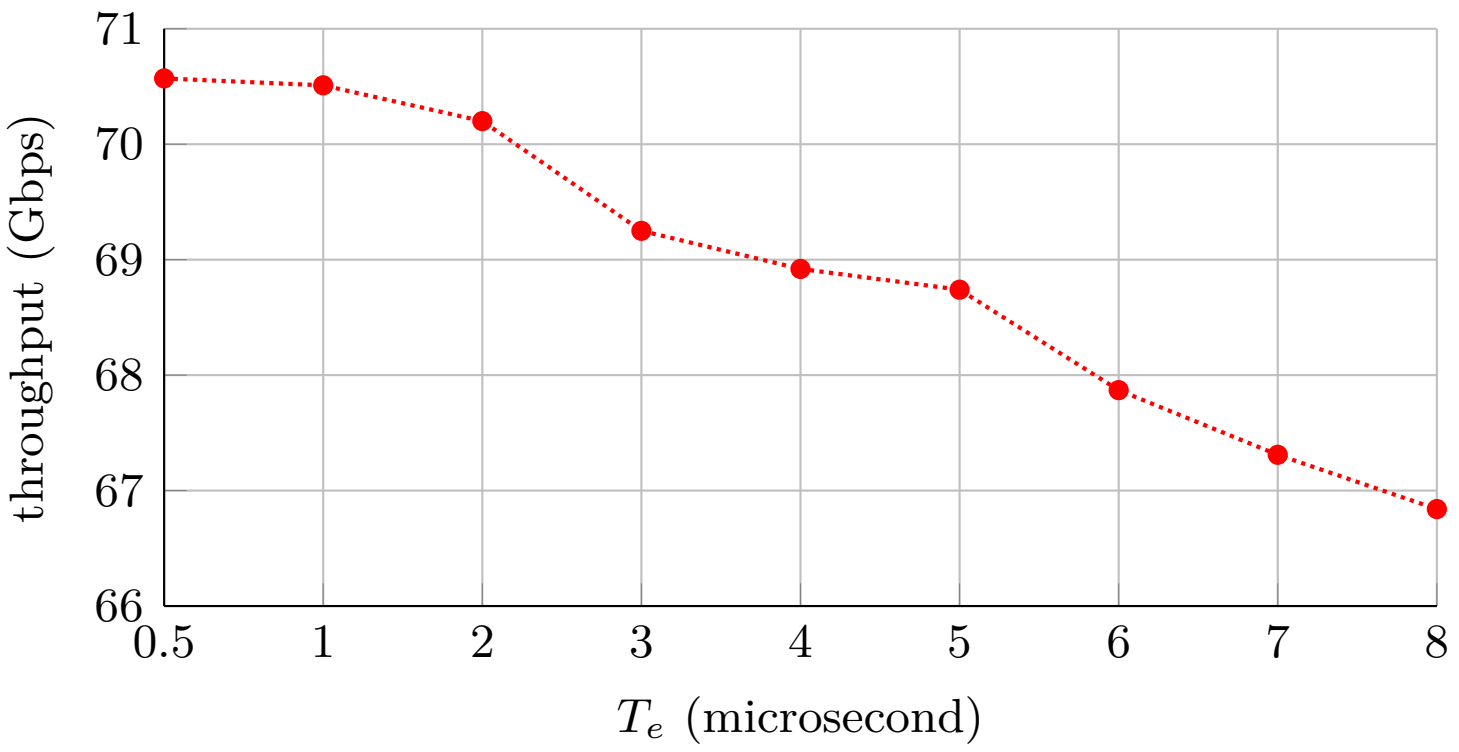

We examine how the rate update interval $T_e$ (ref. \S\ref{basic_scheme}) affects throughput, using Setting 4 in Table \ref{setting_summary}. At each source node, a new file of $512$~MB arrives immediately after the previous file completes. The results are depicted in Fig.~\ref{fig:find_update_interval}. Average throughput is the mean across all users. As expected, throughput decreases as $T_e$ increases. Setting $T_e$ to the one-hop RTT ($2$~\textmu s) achieves a good trade-off between communication overhead and performance. Accordingly, in all subsequent evaluations, we set $T_e$ to the one-hop RTT of link~$e$.

\subsection{Impact of File Size and Window-based File Scheduling}
\label{window_based_transmission}

We evaluate the effect of file size on user throughput using Setting 1 in Table \ref{setting_summary}. For each user, files arrive at a rate high enough to keep the source continuously backlogged.

\begin{figure}[htbp]
\centering
\begin{tikzpicture}
      \pgfplotsset{
        every axis legend/.append style={
          font=\footnotesize,
          at={(0.97,0.03)},
          anchor=south east,
          draw=none,
          mark options={solid},
        },
      }
      \begin{axis}[font=\footnotesize,
        xlabel= {file size} (MB),
        ylabel=average throughput (Mbps),
        ymin=0,ymax=80,
        axis lines=left,
        axis line style= -,
        xtick align=inside,
        ytick align=inside,
        ytick distance=10,
        xtick={1,2,3,4,5,6,7,8,9,10,11,12,13},
        xticklabels={0.01, 0.1, 1, 2, 4, 8, 16, 32, 64, 128},
        width=10cm,height=5.4cm,
        grid=both,
        mark size=1.5pt,
        mark options={solid},
        legend columns=1,
        legend image post style={only marks}]
        \addplot[mark=*,red,densely dotted,thick]  coordinates {(1, 3.04) (2, 19.82) (3, 58.44) (4, 65.33) (5, 69.51) (6, 71.82) (7, 72.53) (8, 74.48) (9, 76.67) (10, 77.68) };
        \addplot[mark=square*,olive,densely dotted,thick] coordinates {(2,34.31)};
        \addplot[mark=diamond*,blue,densely dotted,thick] coordinates {(2,42.26)};
        \addplot[mark=triangle*,cyan!80!black,densely dotted,thick] coordinates {(2,58.53)};
        \legend{FCFS, {Window (5, $1$)}, {Window (10, $0.5$)}, {Window (30, $0.1$)}}
      \end{axis}
    \end{tikzpicture}
\caption{Average throughput versus file sizes in the Abilene network. For the $100$ KB file, four data points are shown: one for FCFS and three for window-based scheduling with different parameter settings.}
\label{fig:find_file_size}
\end{figure}
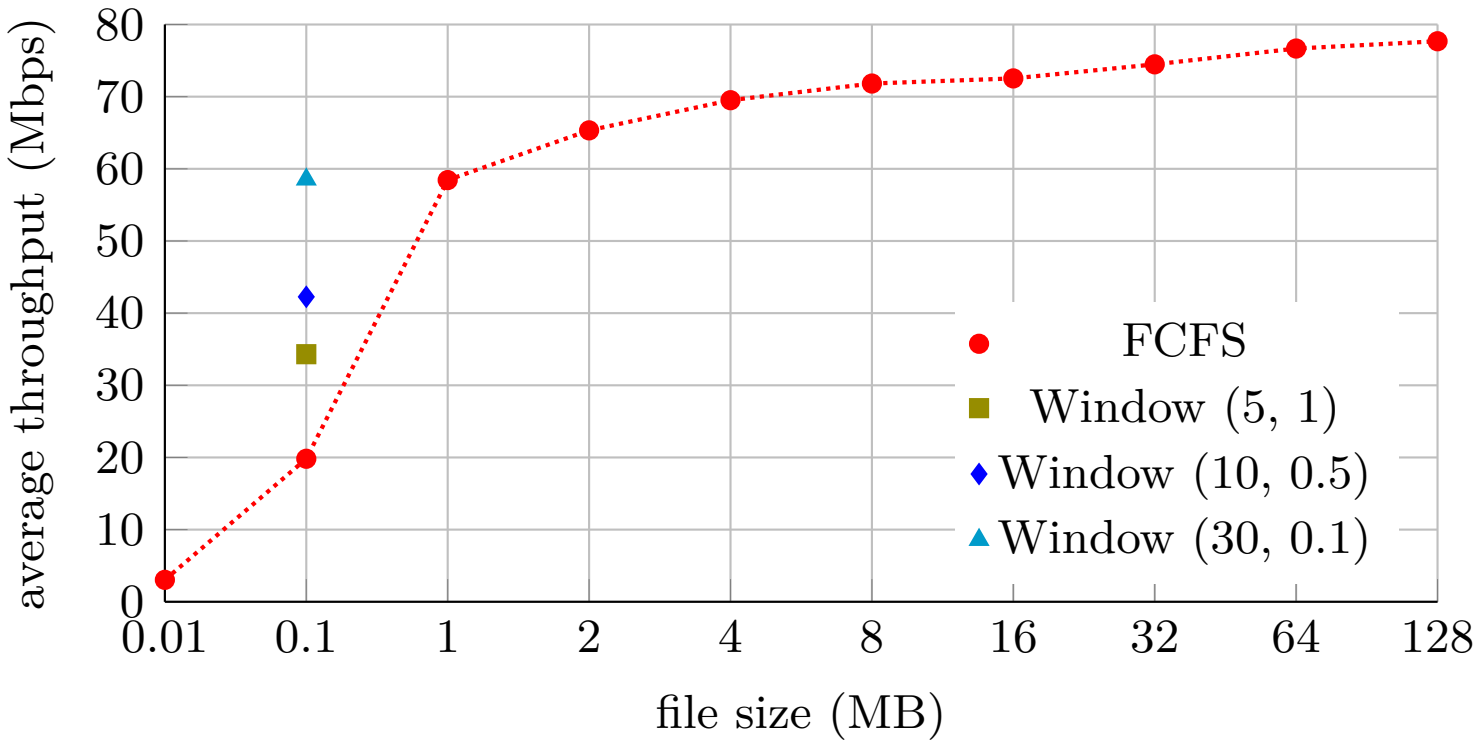

We adopt the FCFS scheduling strategy at all source nodes. Fig. \ref{fig:find_file_size} shows the average user throughout as a function of file size; the average is computed across all users.
It can be seen that throughput increases with file size, approaching the limit $80$ Mbps for files of $64$ MB or larger. For small files ($100$ KB and below, i.e., $100$ message packets), the performance degrades significantly. This is partly due to FCFS, which is inefficient for small files because feedback delays, as we have discussed in \S\ref{e2e_commu_model}.

Next, we consider window-based scheduling for small files. In principle, a more effective strategy would adapt the transmission window to the remaining coded redundancy needed for successful decoding. However, this would require additional runtime information, such as packet loss estimates and possibly destination feedback on decoding progress, leading to significantly higher design complexity. We therefore adopt a simple window-based scheduling strategy without explicit destination feedback, and show that even this lightweight design already outperforms FCFS for small files.

Let the window size be $m$ ($m \geq 1$), meaning that at most $m$ files are transmitted concurrently. Let $\eta>0$ be a tuning parameter. Files are admitted sequentially. Denote by $F_i$ the $i$th file, consisting of $M_i$ message packets. The source first sends $\eta M_1$ coded packets of $F_1$, and then adds $F_2$ to the window. Once $i\geq 2$ files are in the window, the source transmits coded packets from all windowed files in a round-robin way. A file is removed from the window when the source receives feedback that the destination has successfully decoded it. A new file $F_{i+1}$ is admitted either when a file is removed from the window or when the cumulative number of coded packets sent for the most recently admitted file $F_i$ reaches $\eta M_i$. This process continues until there are $m$ files being transmitted concurrently.

We consider files of size $100$~KB and use the RaptorQ implementation from~\cite{raptorqimplementation} for encoding and decoding. The average throughput under window-based scheduling is reported in Fig.~\ref{fig:find_file_size} for three parameter settings: $m=5, \eta=1$;  $m=10, \eta=0.5$; and $m=30, \eta=0.1$. In all cases, window-based scheduling achieves higher throughput than FCFS.

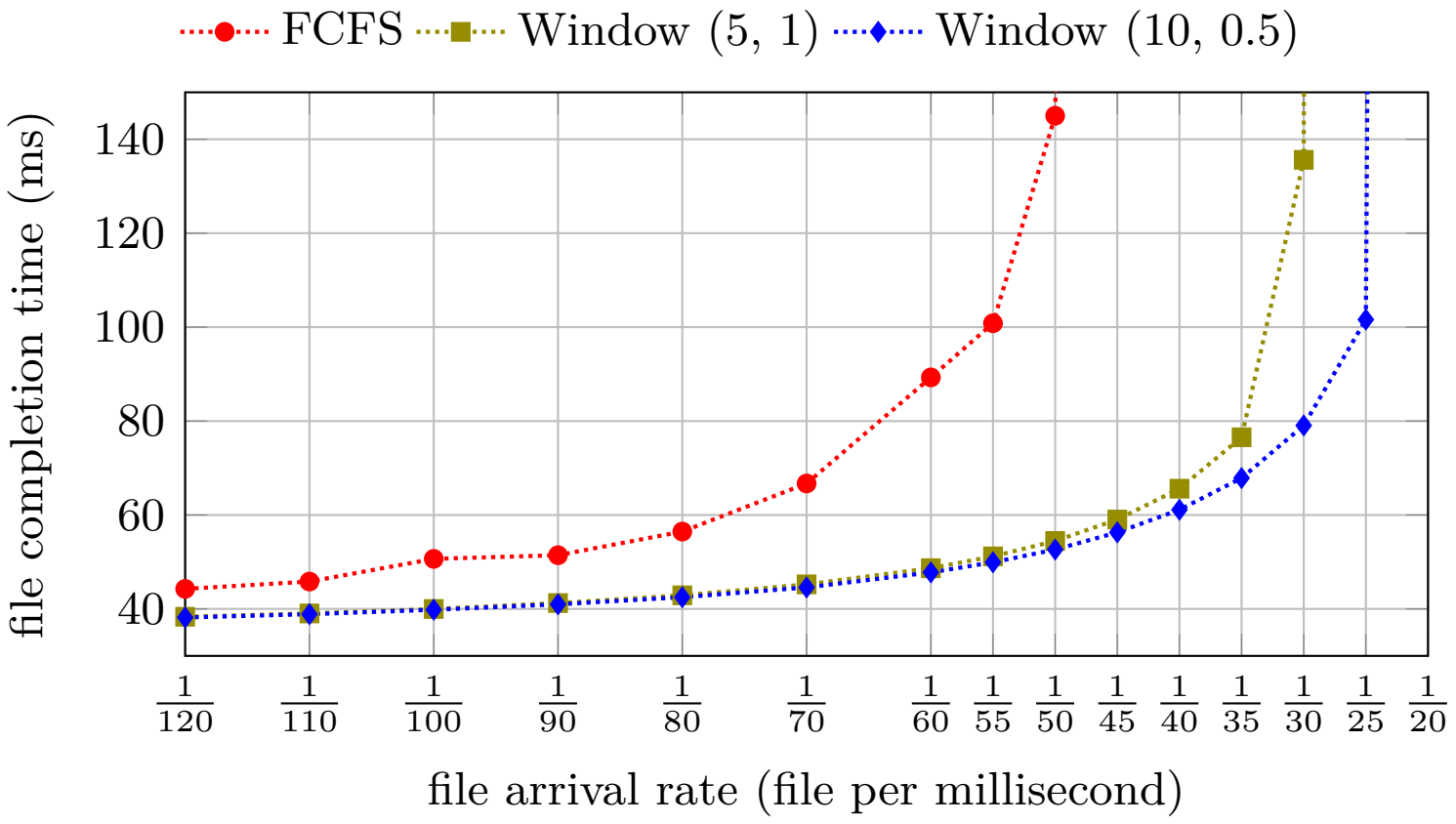
\begin{figure}[htbp]
\pgfplotstableread[col sep=comma,]{data/abilene_cncp_small_file_fifo.csv}\cncpfifo
\pgfplotstableread[col sep=comma,]{data/abilene_cncp_small_file_concurrent.csv}\cncpconc
\pgfplotstableread[col sep=comma,]{data/abilene_cncp_small_file_concurrent_two.csv}\cncpconctwo
\centering
\begin{tikzpicture}
      \pgfplotsset{
        every axis legend/.append style={
          font=\footnotesize,
          at={(0.45,1.03)},
          anchor=south,
          draw=none,
          mark options={solid},
        },
      }
      \begin{axis}[font=\footnotesize,
        xlabel=file arrival rate (file per millisecond),
        ylabel=file completion time (ms),
        ymin=30,ymax=150,xmax=120,xmin=20,
        x dir=reverse,
        ytick distance=20,
        xtick=data,
        xticklabel={{$\frac{1}{\pgfmathprintnumber{\tick}}$}},
        yticklabel={\pgfmathprintnumber[fixed, precision=0]{\tick}},
        width=10cm,height=5.4cm,
        grid=both,
        mark size=1.5pt,
        mark options={solid},
        legend columns=3]
        \addplot[mark=*,red,densely dotted,thick] table[x index=0,y index=1]{\cncpfifo};
        \addplot[mark=square*,olive,densely dotted,thick] table[x index=0,y index=1]{\cncpconc};
        \addplot[mark=diamond*,blue,densely dotted,thick] table[x index=0,y index=1]{\cncpconctwo};
        \legend{FCFS, {Window (5, $1$)}, {Window (10, $0.5$)}}
      \end{axis}
    \end{tikzpicture}
    \caption{Performance evaluation of \ourcp{} with different scheduling strategies for small files in the Abilene network. Window $(m, \eta)$ corresponds to the window-based scheduling with parameters $m$ and $\eta$.}
    \label{fig:abilene_small_file}
\end{figure}

We further evaluate FCT for $100$ KB files using Setting 1 in Table \ref{setting_summary}, with RaptorQ as the erasure code. At each source node, files arrive as a Poisson process, and we simulate over a range of arrival rates. Fig.~\ref{fig:abilene_small_file} shows the average FCT achieved by \ourcp{} under both FCFS and window-based scheduling. We report two window configurations: $m=5, \eta=1$ and $m=10, \eta=0.5$. Window-based scheduling achieves lower FCT and sustains higher arrival rates than FCFS.

Note that for large file transmission, window-based scheduling does not necessarily outperform FCFS in terms of FCT. In experiments with $64$~MB files on the Abilene network, FCFS achieves lower FCT than window-based scheduling for all three tested window configurations. Window-based scheduling slices the available rate across multiple files, which lengthen each file's FCT even if aggregate throughput is high. In summary, window-based scheduling is advantageous for small files, where it hides feedback delays and keeps the link fully utilized.

\subsection{Impact of LIFO User Queue}
\label{impact_lifo}
\begin{figure}[htbp]
\pgfplotstableread[col sep=comma,]{data/abilene_fifo_user_queue.csv}\uqfifo
\pgfplotstableread[col sep=comma,]{data/abilene_lifo_user_queue.csv}\uqlifo
\centering
\begin{tikzpicture}
      \pgfplotsset{
        every axis legend/.append style={
          font=\footnotesize,
          at={(0.45,1.03)},
          anchor=south,
          draw=none,
          mark options={solid},
        },
      }
      \begin{axis}[font=\footnotesize,
        xlabel=file arrival rate (file per millisecond),
        ylabel=FCT (ms),
        ymin=40,ymax=110,xmax=80,xmin=35,
        x dir=reverse,
        ytick distance=10,
        xtick=data,
        xticklabel={{$\frac{1}{\pgfmathprintnumber{\tick}}$}},
        yticklabel={\pgfmathprintnumber[fixed, precision=0]{\tick}},
        width=10cm,height=5.4cm,
        grid=both,
        mark size=1.5pt,
        mark options={solid},
        legend columns=3]
        \addplot[mark=*,red,densely dotted,thick] table[x index=0,y index=1]{\uqlifo};
        \addplot[mark=square*,olive,densely dotted,thick] table[x index=0,y index=1]{\uqfifo};
        \legend{LIFO, FIFO}
      \end{axis}
    \end{tikzpicture}
    \caption{Performance evaluation of \ourcp{} with LIFO and FIFO user queue in the Abilene network.}
    \label{fig:evaluation_lifo_user_queue}
\end{figure}
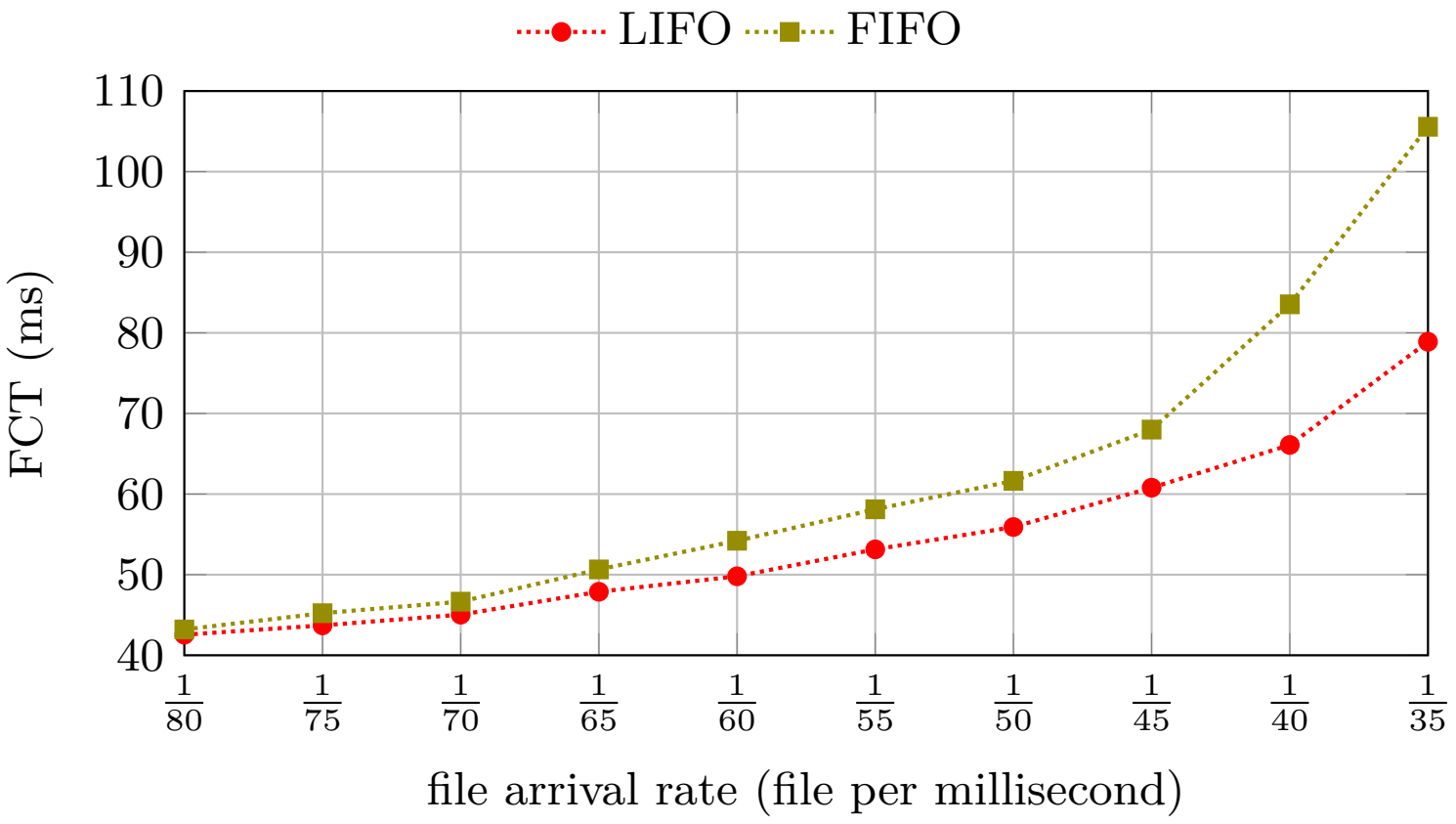

As introduced in \S\ref{section: interoper}, we adopt a LIFO discipline for the user queue to better accommodate non-conserved flows. In this section, we demonstrate the benefit of LIFO by comparing it with FIFO. Using Setting 1 in Table \ref{setting_summary} and window-based scheduling with $m=5, \eta=1$, we evaluate the FCT of $100$ KB files. Fig. \ref{fig:evaluation_lifo_user_queue} shows the average FCT achieved by \ourcp{} with LIFO and FIFO user queue across varying file arrival rates. The results indicate that LIFO consistently attains lower FCT than FIFO. This improvement stems from the fact that LIFO prioritizes recently arrived files, thereby reducing the chance of transmitting packets from older files that have already been acknowledged. By avoiding such redundant transmissions, LIFO enhances network resource utilization and consequently reduces overall FCT.

\section{Comparison with Existing Protocols}
\label{evaluation}
In this section, we present a series of numerical evaluations to demonstrate the effectiveness of \ourcp{} across diverse network scenarios. Our goals are to answer the following key questions:
\begin{itemize}
    \item What performance gains does \ourcp{} deliver compared to existing benchmark protocols for large file transmissions in a variety of network environments? (\S\ref{sec:evaldyn})
    \item How does \ourcp{} adapt to network dynamics, and under what conditions are its gains most pronounced? (\S\ref{sec:anascenarios})
\end{itemize}

Guided by the analysis in \S\ref{flow_and_rate} and the simulation in \S\ref{window_based_transmission}, we adopt FCFS at all source nodes for large files, as it is near-optimal in this regime and simplifies file management.
For large file experiments, we use files of sizes $64$ MB on the Abilene network and files of size $512$ MB on the DCN network. Moreover, \ourcp{} employs the refined congestion control scheme detailed in \S\ref{refined_scheme}. Appendix~\ref{app:file-sizes} reports results for varying file sizes.

\subsection{Performance Evaluation with Network Dynamics}
\label{sec:evaldyn}
In this section, we evaluate the performance of \ourcp{} for large file transmission in the presence of background traffic that induces link bandwidth dynamics, and compare it with several existing network communication protocols.

\subsubsection{Multipath Performance}

We compare \ourcp{} with two multipath network communication
protocols: MPTCP and FMTCP. MPTCP is a standardized multipath extension of TCP \cite{rfc8684, rfc6356}. FMTCP is
an improvement of MPTCP that integrates fountain codes to enhance end-to-end reliability.

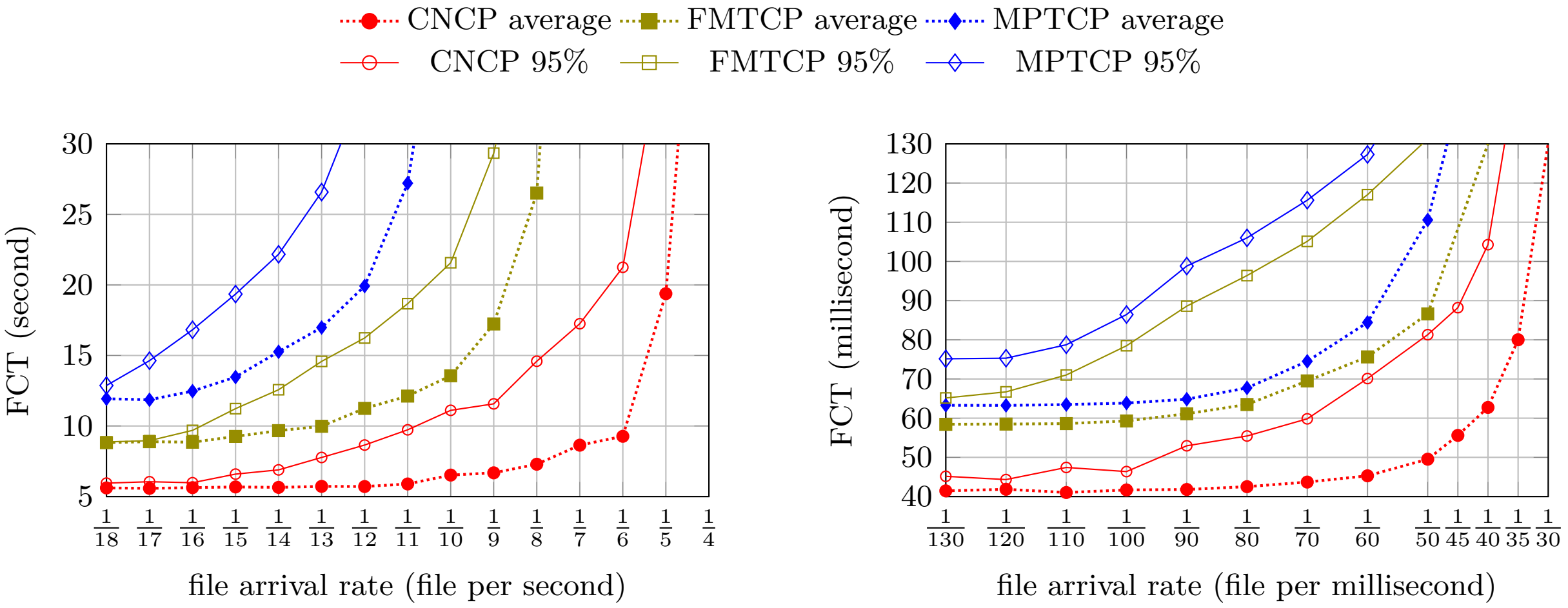
\begin{figure}[htbp]

\pgfplotstableread[col sep=comma,]{data/new_overlay_cncp_average.csv}\cncpav
\pgfplotstableread[col sep=comma,]{data/new_overlay_cncp_tail.csv}\cncptail
\pgfplotstableread[col sep=comma,]{data/new_overlay_fmtcp_average.csv}\fmav
\pgfplotstableread[col sep=comma,]{data/new_overlay_fmtcp_tail.csv}\fmtail
\pgfplotstableread[col sep=comma,]{data/new_overlay_mptcp_average.csv}\mpav
\pgfplotstableread[col sep=comma,]{data/new_overlay_mptcp_tail.csv}\mptail

\pgfplotstableread[col sep=comma,]{data/dcn_cncp_average.csv}\cncpavd
\pgfplotstableread[col sep=comma,]{data/dcn_cncp_tail.csv}\cncptaild
\pgfplotstableread[col sep=comma,]{data/dcn_fmtcp_average.csv}\fmavd
\pgfplotstableread[col sep=comma,]{data/dcn_fmtcp_tail.csv}\fmtaild
\pgfplotstableread[col sep=comma,]{data/dcn_mptcp_average.csv}\mpavd
\pgfplotstableread[col sep=comma,]{data/dcn_mptcp_tail.csv}\mptaild

    \centering

\ref{named}\par\smallskip
\subfigure[Abilene network]{
\label{fig:abi_multipath}
\begin{tikzpicture}
      \begin{axis}[font=\footnotesize,
        xlabel=file arrival rate (file per second),
        ylabel=FCT (second),
        ymin=5,ymax=30,xmax=18,xmin=4,
        x dir=reverse,
        ytick distance=5,
        xtick=data,
        xticklabel={{$\frac{1}{\pgfmathprintnumber{\tick}}$}},
        width=.47\linewidth,height=5.2cm,
        grid=both,
        mark size=1.5pt,
        mark options={solid}]
        \addplot[mark=*,red,densely dotted,thick] table[x index=0,y index=1]{\cncpav};
        \addplot[mark=square*,olive,densely dotted,thick] table[x index=0,y index=1]{\fmav};
        \addplot[mark=diamond*,blue,densely dotted,thick] table[x index=0,y index=1]{\mpav};
        \addplot[mark=o,red] table[x index=0,y index=1]{\cncptail};
        \addplot[mark=square,olive] table[x index=0,y index=1]{\fmtail};
        \addplot[mark=diamond,mark size=2.5pt,blue] table[x index=0,y index=1]{\mptail};

      \end{axis}
    \end{tikzpicture}
}\hfill
\subfigure[Data center network]{
  \label{fig:dcn}
  \pgfplotsset{
        every axis legend/.append style={
          font=\footnotesize,
          draw=none,
          mark options={solid},
        },
      }
   \begin{tikzpicture}
      \begin{axis}[font=\footnotesize,
        xlabel=file arrival rate (file per millisecond),
        ylabel=FCT (millisecond),
        ymin=40,ymax=130,xmax=130,xmin=30,
        x dir=reverse,
        ytick distance=10,
        xtick=data,
        xticklabel={{$\frac{1}{\pgfmathprintnumber{\tick}}$}},
        width=.47\linewidth,height=5.2cm,
        grid=both,
        mark size=1.5pt,
        mark options={solid},
        legend columns=3,
        legend to name=named]
        \addplot[mark=*,red,densely dotted,thick] table[x index=0,y index=1]{\cncpavd};
        \addplot[mark=square*,olive,densely dotted,thick] table[x index=0,y index=1]{\fmavd};
        \addplot[mark=diamond*,blue,densely dotted,thick] table[x index=0,y index=1]{\mpavd};
        \addplot[mark=o,red] table[x index=0,y index=1]{\cncptaild};
        \addplot[mark=square,olive] table[x index=0,y index=1]{\fmtaild};
        \addplot[mark=diamond,mark size=2.5pt,blue] table[x index=0,y index=1]{\mptaild};
        \legend{CNCP average, FMTCP average, MPTCP average, CNCP $95\%$, FMTCP $95\%$, MPTCP $95\%$}
      \end{axis}
    \end{tikzpicture}
    }
    \caption{Performance evaluation of \ourcp, MPTCP and FMTCP. }
    \label{fig:multipath}
\end{figure}

We run simulations on the Abilene network using Setting 1 in Table~\ref{setting_summary}, and on the DCN network using Setting 2 in Table~\ref{setting_summary}. File arrivals at each source node follow a Poisson process. Fig.~\ref{fig:abi_multipath} and Fig.~\ref{fig:dcn} plot FCT versus file arrival rate. For each file arrival rate, FCT is computed over runs lasting $10$ minutes on the Abilene network and $2$ minutes on the DCN.

In Fig. \ref{fig:abi_multipath}, the average and $95\%$ tail of FCT are plotted. FMTCP achieves shorter FCT than MPTCP due to erasure coding across multiple paths, and \ourcp{} delivers further improvements through non-conserved congestion control. For a given FCT target, \ourcp{} supports higher file arrival rates.
For all file arrival rates, \ourcp{} achieves more than a $32\%$ reduction in the $95\%$ tail of FCT compared to FMTCP, and more than a $53\%$ reduction compared to MPTCP.
In the DCN, as shown in Fig.~\ref{fig:dcn}, \ourcp{} similarly outperforms MPTCP and FMTCP on both average and $95\%$ tail of FCT.

\subsubsection{Single Path Performance}
We compare \ourcp{} with two protocols designed for single-path commutation in DCNs:  DCQCN and Backpressure Flow Control (BFC). In DCNs, DCQCN is well-known for facilitating RDMA over Converged Ethernet Version 2 (RoCEv2). DCQCN operates as an end-to-end congestion protocol based on Explicit Congestion Notification (ECN)~\cite{zhu2015congestion}. It is complemented by Priority-based Flow Control (PFC) operated at the link layer to maintain a lossless network. On the other hand, BFC is introduced as a hop-by-hop per-flow congestion control scheme aimed to further improve the combination of DCQCN and PFC~\cite{backpressure}.

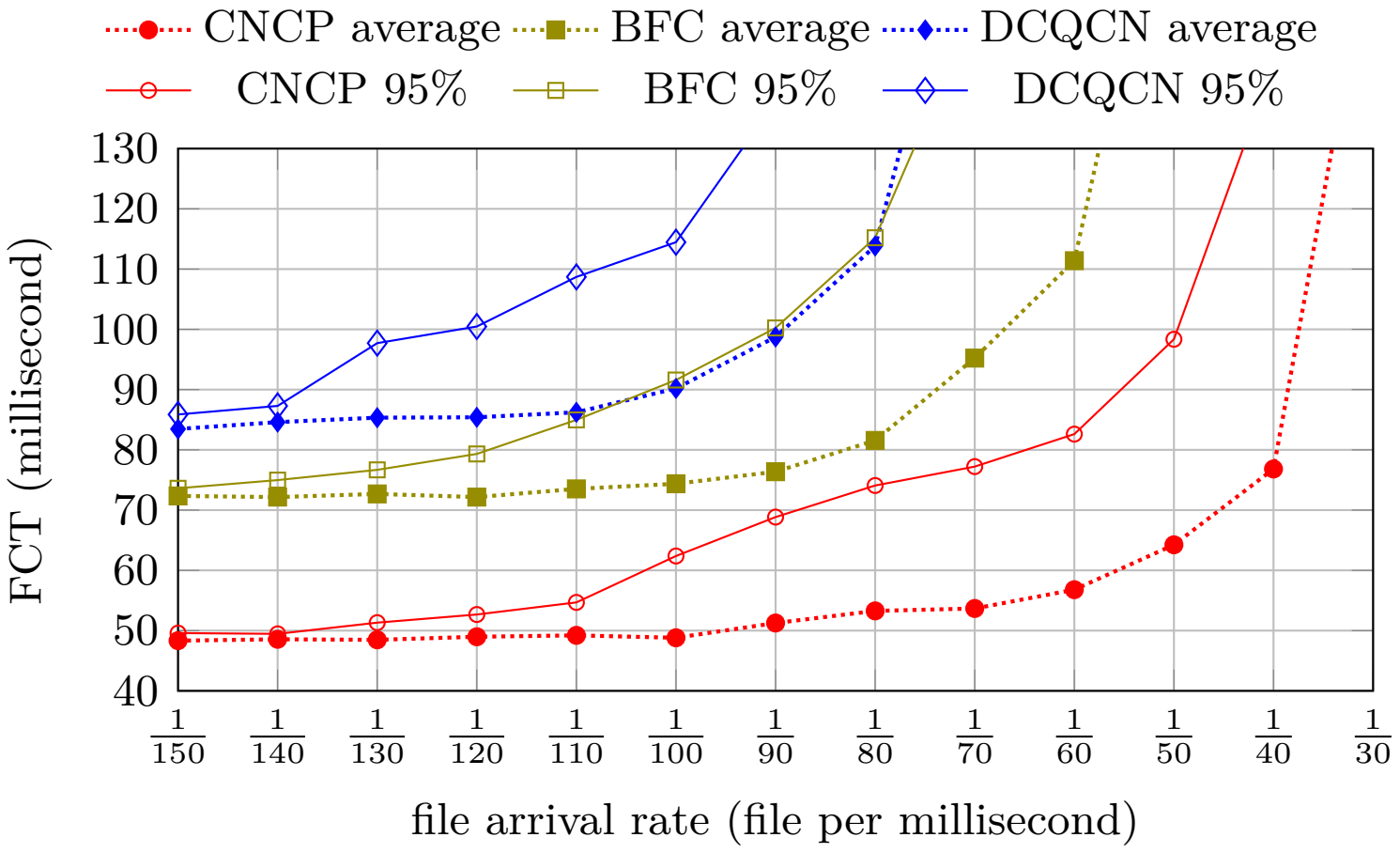
\begin{figure}[htbp]
\pgfplotstableread[col sep=comma,]{data/dcn_cncp_average_single_path.csv}\cncpav
\pgfplotstableread[col sep=comma,]{data/dcn_cncp_tail_single_path.csv}\cncptail
\pgfplotstableread[col sep=comma,]{data/dcn_bfc_average_single_path.csv}\fmav
\pgfplotstableread[col sep=comma,]{data/dcn_bfc_tail_single_path.csv}\fmtail
\pgfplotstableread[col sep=comma,]{data/dcn_dcqcn_average_single_path.csv}\mpav
\pgfplotstableread[col sep=comma,]{data/dcn_dcqcn_tail_single_path.csv}\mptail
\centering
\begin{tikzpicture}
      \pgfplotsset{
        every axis legend/.append style={
          font=\footnotesize,
          at={(0.45,1.03)},
          anchor=south,
          draw=none,
          mark options={solid},
        },
      }
      \begin{axis}[font=\footnotesize,
        xlabel=file arrival rate (file per millisecond),
        ylabel=FCT (millisecond),
        ymin=40,ymax=130,xmax=150,xmin=30,
        x dir=reverse,
        ytick distance=10,
        xtick=data,
        xticklabel={{$\frac{1}{\pgfmathprintnumber{\tick}}$}},
        width=10cm,height=5.4cm,
        grid=both,
        mark size=1.5pt,
        mark options={solid},
        legend columns=3]
        \addplot[mark=*,red,densely dotted,thick] table[x index=0,y index=1]{\cncpav};
        \addplot[mark=square*,olive,densely dotted,thick] table[x index=0,y index=1]{\fmav};
        \addplot[mark=diamond*,blue,densely dotted,thick] table[x index=0,y index=1]{\mpav};
        \addplot[mark=o,red] table[x index=0,y index=1]{\cncptail};
        \addplot[mark=square,olive] table[x index=0,y index=1]{\fmtail};
        \addplot[mark=diamond,mark size=2.5pt,blue] table[x index=0,y index=1]{\mptail};
        \legend{CNCP average, BFC average, DCQCN average,  CNCP $95\%$, BFC $95\%$, DCQCN $95\%$}
      \end{axis}
    \end{tikzpicture}
\caption{Performance evaluation of \ourcp{}, DCQCN and BFC in the single-path DCN.}
    \label{fig:singlepath}
\end{figure}

Simulations are run on the DCN network using Setting 3 in Table~\ref{setting_summary}. File arrivals at each source node follow a Poisson process.
For each user, we select a random shortest path and use it for all three protocols. Fig.~\ref{fig:singlepath} plots the average and the $95\%$ tail of FCT versus the file arrival rate. BFC outperforms DCQCN, while CNCP demonstrates the superior performance. For all tested file arrival rates, \ourcp{} reduces average FCT by more than $33\%$ relative to BFC, and by more than $40\%$ relative to DCQCN.

\subsection{Responsiveness to Network Dynamics}
\label{sec:anascenarios}
In this section, we evaluate \ourcp{} under varying network dynamics, parameterized by the background traffic process $G$. The parameter $\theta$ controls how frequently the consumed bandwidth changes, and $\sigma^2$ captures the variance of the consumed bandwidth across successive periods.
Larger $\theta$ and $\sigma^2$ imply higher network dynamics. We compare \ourcp{} against benchmark protocols across different configurations of these parameters, reporting average user throughput. At each source node, files arrive back-to-back---a new file is generated immediately after the previous one completes---unlike the Poisson arrivals used in §\ref{sec:evaldyn} for FCT evaluation.

\subsubsection{Impact of \texorpdfstring{$\theta$}{theta}}
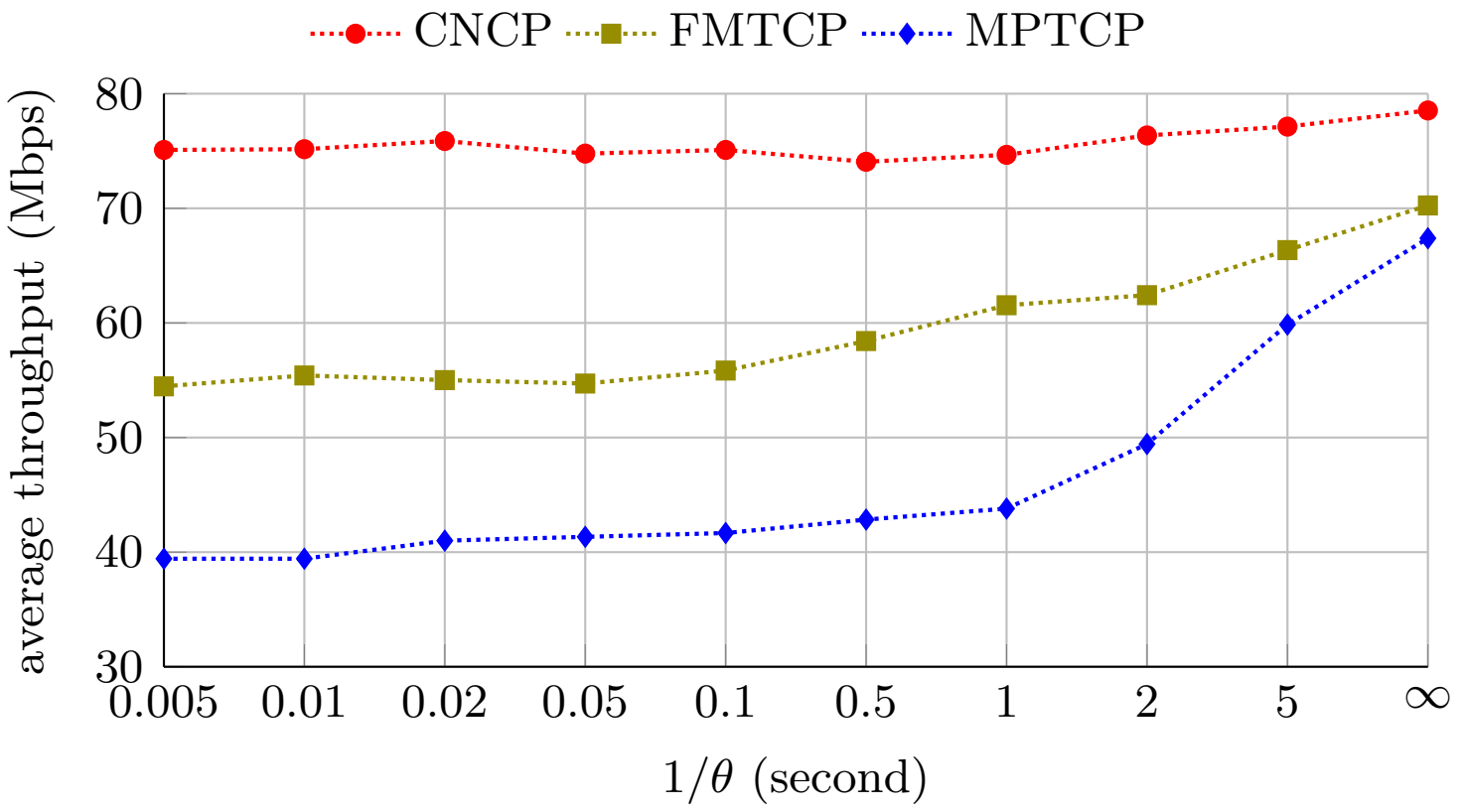
\begin{figure}[htbp]
\centering
\begin{tikzpicture}
      \pgfplotsset{
        every axis legend/.append style={
          font=\footnotesize,
          at={(0.45,1.03)},
          anchor=south,
          draw=none,
          mark options={solid},
        },
      }
      \begin{axis}[font=\footnotesize,
        xlabel= {$1/\theta$} (second),
        ylabel=average throughput (Mbps),
        ymin=30,ymax=80,
        axis lines=left,
        axis line style= -,
        xtick align=inside,
        ytick align=inside,
        ytick distance=10,
        xtick={1,2,3,4,5,6,7,8,9,10},
        xticklabels={0.005, 0.01, 0.02, 0.05, 0.1, 0.5, 1, 2, 5, $\infty$},
        width=10cm,height=5.4cm,
        grid=both,
        mark size=1.5pt,
        mark options={solid},
        legend columns=3]
        \addplot[mark=*,red,densely dotted,thick]  coordinates {(1, 75.095) (2, 75.161) (3, 75.874) (4, 74.775) (5, 75.095) (6, 74.063) (7, 74.668) (8, 76.360) (9, 77.131) (10, 78.539)};
        \addplot[mark=square*,olive,densely dotted,thick] coordinates {(1, 54.468) (2, 55.417) (3, 55.012) (4, 54.712) (5, 55.846) (6, 58.420) (7, 61.545) (8, 62.423) (9, 66.355) (10, 70.252)};
        \addplot[mark=diamond*,blue,densely dotted,thick] coordinates {(1, 39.427) (2, 39.427) (3, 41.002) (4, 41.336) (5, 41.670) (6, 42.841) (7, 43.801) (8, 49.435) (9, 59.855) (10, 67.386)};
        \legend{CNCP, FMTCP, MPTCP}
      \end{axis}
    \end{tikzpicture}
\caption{Average throughput versus $1/\theta$ in the Abilene network. $\theta$ controls how frequently the consumed bandwidth changes. Smaller $1/\theta$ imply higher network dynamics.}
    \label{fig:abilene_theta_dy}
\end{figure}

\begin{figure}[htbp]
    \centering
\begin{tikzpicture}
      \pgfplotsset{
        every axis legend/.append style={
          font=\footnotesize,
          at={(0.45,1.03)},
          anchor=south,
          draw=none,
          mark options={solid},
        },
      }
      \begin{axis}[font=\footnotesize,
        xlabel= {$1/\theta$} (millisecond),
        ylabel=average throughput (Gbps),
        ymin=40,ymax=80,
        axis lines=left,
        axis line style= -,
        xtick align=inside,
        ytick align=inside,
        ytick distance=5,
        xtick={1,2,3,4,5,6,7,8,9,10},
        xticklabels={0.005, 0.01, 0.02, 0.1, 0.5, 1, 2, 5, 10, $\infty$},
        width=10cm,height=5.4cm,
        grid=both,
        mark size=1.5pt,
        mark options={solid},
        legend columns=3]
        \addplot[mark=*,red,densely dotted,thick]  coordinates {(1, 76.96) (2, 76.88) (3, 76.49) (4, 77.64) (5, 77.28) (6, 77.71) (7, 77.16) (8, 77.83) (9, 78.48) (10, 78.92)};
        \addplot[mark=square*,olive,densely dotted,thick] coordinates {(1, 57.82) (2, 58.56) (3, 58.69) (4, 59.83) (5, 61.40) (6, 61.96) (7, 63.13) (8, 66.637) (9, 72.06) (10, 74.6968)};
        \addplot[mark=diamond*,blue,densely dotted,thick] coordinates {(1, 45.293) (2, 45.973) (3, 44.845) (4, 46.351) (5, 47.073) (6, 47.964) (7, 50.918) (8, 55.717) (9, 63.384) (10, 73.188)};
        \legend{CNCP, BFC, DCQCN}
      \end{axis}
    \end{tikzpicture}
\caption{Average throughput versus $1/\theta$ in the single-path DCN. $\theta$ controls how frequently the consumed bandwidth changes. Smaller $1/\theta$ imply higher network dynamics.}
\label{fig:singlepath_theta_dy}
\end{figure}
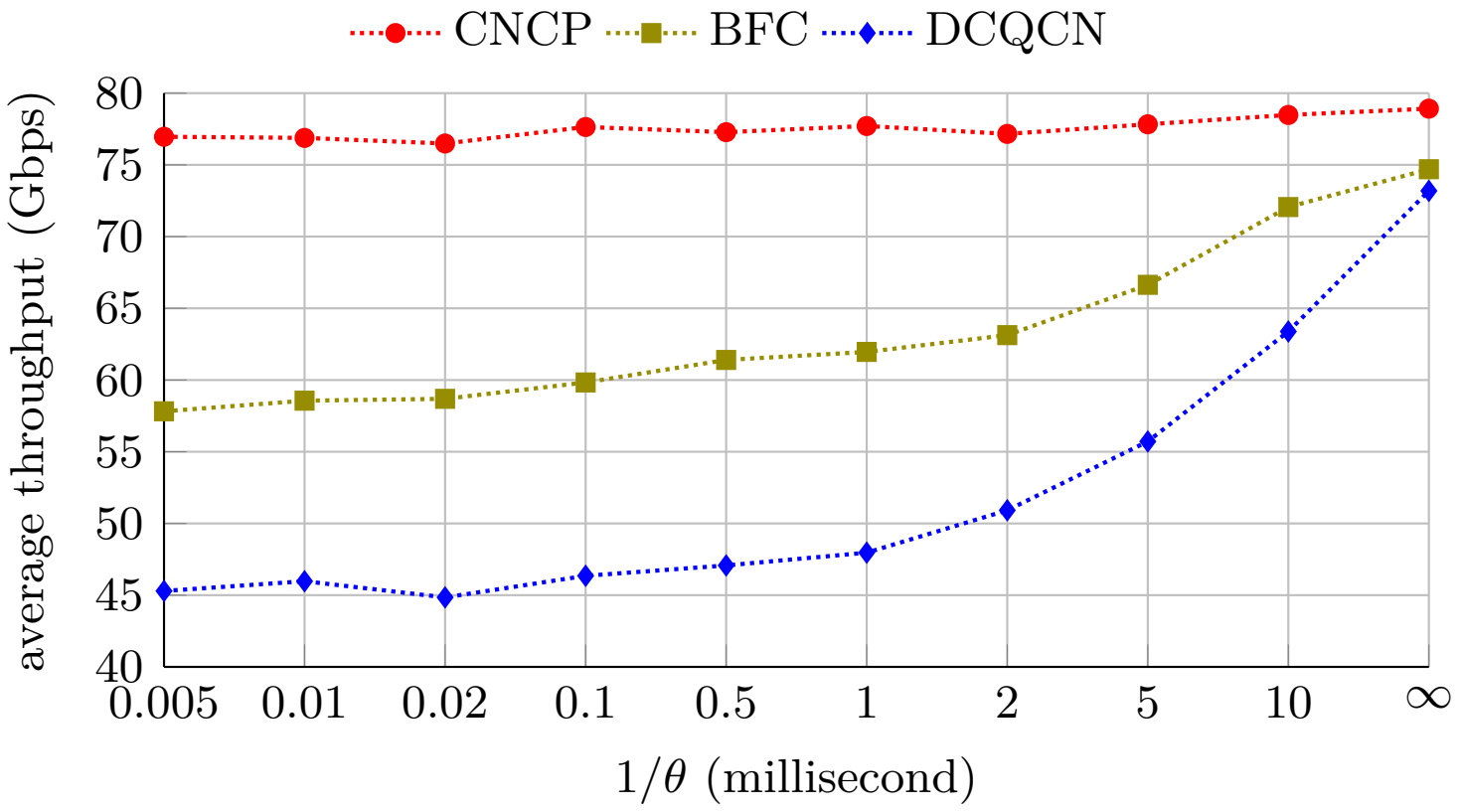

We evaluate average user throughput on the Abilene network (Setting 1 in Table~\ref{setting_summary}), and on the DCN single-path setting (Setting 3), varying the values of $\theta$.
The results are shown in Fig. \ref{fig:abilene_theta_dy} and Fig. \ref{fig:singlepath_theta_dy}, respectively.
We also include the limiting case $\theta \rightarrow 0$ (i.e., $1/\theta \rightarrow \infty$), where the bandwidth consumed by background traffic on each links is constant: $20$ Mbps in the Abilene network and $20$ Gbps in the DCN. In this static case, a user's maximum achievable throughput under any protocol is bounded by its max-flow value. In our configuration, this upper bound is 80 Mbps for the Abilene network and 80 Gbps for the DCN. %

As shown, \ourcp{} achieves relatively stable average throughput that remains close to the theoretical maximum across different settings of $\theta$ in both networks. This stems from its non-conserved congestion control, which demonstrates resilience to high network dynamics. In contrast, the benchmark protocols perform poorly when $1/\theta$ is small, indicating limited robustness to highly dynamic networks.

\subsubsection{Impact of \texorpdfstring{$\sigma^2$}{sigma squared}}
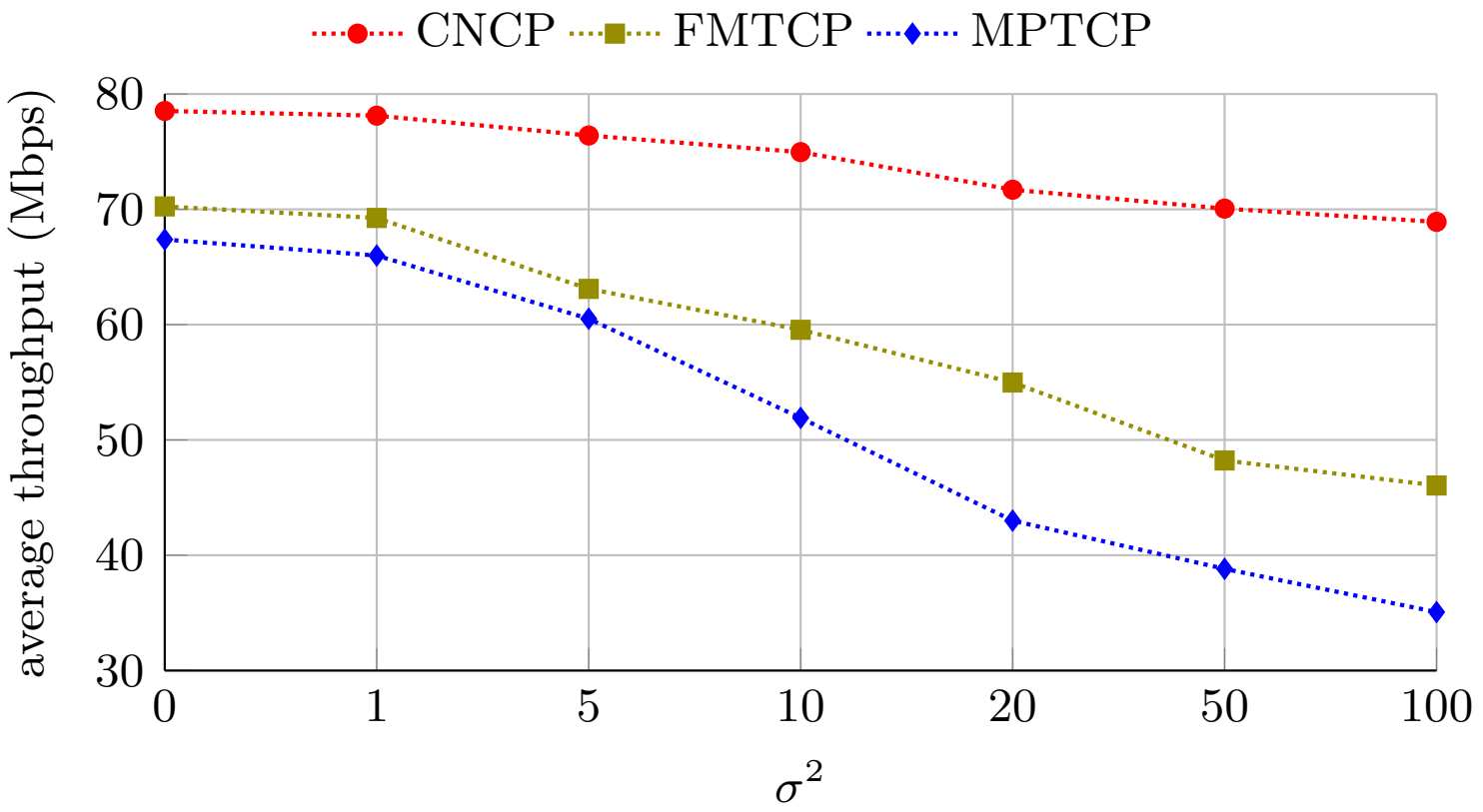
\begin{figure}[htbp]
    \centering
\begin{tikzpicture}
      \pgfplotsset{
        every axis legend/.append style={
          font=\footnotesize,
          at={(0.45,1.03)},
          anchor=south,
          draw=none,
          mark options={solid},
        },
      }
      \begin{axis}[font=\footnotesize,
        xlabel= {$\sigma^2$},
        ylabel=average throughput (Mbps),
        ymin=30,ymax=80,
        axis lines=left,
        axis line style= -,
        xtick align=inside,
        ytick align=inside,
        ytick distance=10,
        xtick={1,2,3,4,5,6,7},
        xticklabels={0, 1, 5, 10, 20, 50, 100},
        width=10cm,height=5.4cm,
        grid=both,
        mark size=1.5pt,
        mark options={solid},
        legend columns=3]
        \addplot[mark=*,red,densely dotted,thick]  coordinates {(1, 78.53) (2, 78.12) (3, 76.40) (4, 74.96) (5, 71.70) (6, 70.06) (7, 68.91)};
        \addplot[mark=square*,olive,densely dotted,thick] coordinates {(1, 70.25) (2, 69.25) (3, 63.10) (4, 59.55) (5, 54.98) (6, 48.22) (7, 46.05)};
        \addplot[mark=diamond*,blue,densely dotted,thick] coordinates {(1, 67.38) (2, 65.99) (3, 60.51) (4, 51.91) (5, 43.00) (6, 38.82) (7, 35.07)};
        \legend{CNCP, FMTCP, MPTCP}
      \end{axis}
    \end{tikzpicture}
\caption{Average throughput versus $\sigma^2$ in the Abilene network. $\sigma^2$ captures the variance of the consumed bandwidth across successive periods. Larger $\sigma^2$ imply higher network dynamics.}
\label{fig:abilene_sigma_dy}
\end{figure}

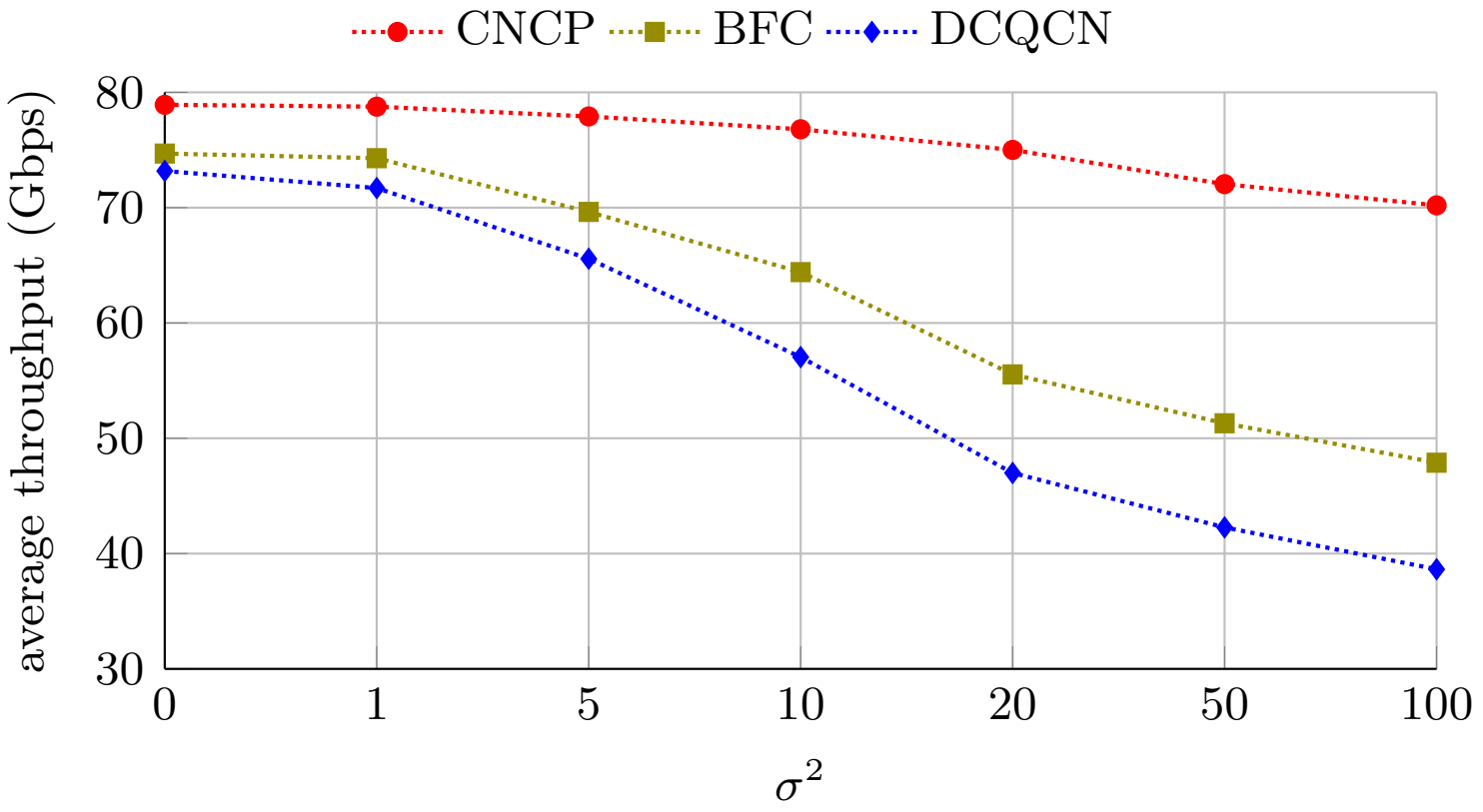
\begin{figure}[htbp]
    \centering
\begin{tikzpicture}
      \pgfplotsset{
        every axis legend/.append style={
          font=\footnotesize,
          at={(0.45,1.03)},
          anchor=south,
          draw=none,
          mark options={solid},
        },
      }
      \begin{axis}[font=\footnotesize,
        xlabel= {$\sigma^2$},
        ylabel=average throughput (Gbps),
        ymin=30,ymax=80,
        axis lines=left,
        axis line style= -,
        xtick align=inside,
        ytick align=inside,
        ytick distance=10,
        xtick={1,2,3,4,5,6,7},
        xticklabels={0, 1, 5, 10, 20, 50, 100},
        width=10cm,height=5.4cm,
        grid=both,
        mark size=1.5pt,
        mark options={solid},
        legend columns=3]
        \addplot[mark=*,red,densely dotted,thick]  coordinates {(1, 78.92) (2, 78.76) (3, 77.91) (4, 76.80) (5, 75.01) (6, 72.04) (7, 70.20)};
        \addplot[mark=square*,olive,densely dotted,thick] coordinates {(1, 74.69) (2, 74.29) (3, 69.63) (4, 64.41) (5, 55.54) (6, 51.30) (7, 47.88)};
        \addplot[mark=diamond*,blue,densely dotted,thick] coordinates {(1, 73.18) (2, 71.70) (3, 65.57) (4, 57.04) (5, 46.99) (6, 42.27) (7, 38.64)};
        \legend{CNCP, BFC, DCQCN}
      \end{axis}
    \end{tikzpicture}
\caption{Average throughput versus $\sigma^2$ in the single-path DCN. $\sigma^2$ captures the variance of the consumed bandwidth across successive periods. Larger $\sigma^2$ imply higher network dynamics.}
\label{fig:singlepath_sigma_dy}
\end{figure}

We assess the impact of $\sigma^2$ while fixing $1/\theta$ and $\mu$ to the values in Setting 1 in Table \ref{setting_summary} (Abilene) and Setting 4 (DCN single path). We remove the truncation parameter $d$ when sampling $G$, so new samples are rejected only if they fall outside the range $[0, 100]$. Both scenarios also include the static case $\sigma^2 = 0$. The results are presented in Fig.~\ref{fig:abilene_sigma_dy} and Fig.~\ref{fig:singlepath_sigma_dy}, respectively. As shown, \ourcp{} maintains relatively stable throughput across $\sigma^2$, whereas the benchmark protocols degrade as $\sigma^2$ increases.

\section{Conclusion and Future Work}
\label{sec:remarks}

In this paper, we reveal a novel benefit of applying erasure coding to enhance network communication performance under dynamic network conditions. The key idea is to relax the flow conservation principle that underlies most congestion control mechanisms. We demonstrate that employing non-conserved flow control can substantially improve network resource utilization while preserving fairness among users.

The ideas presented in this paper open several promising research directions toward deeper integration of erasure coding and congestion control:
\begin{itemize}
    \item First, to focus on the essential properties of non-conserved flows, this paper assumed a simplified network model where links are reliable and bandwidth is known. In many practical Internet scenarios, however, network links may be unreliable and bandwidth may not be explicitly observable. It would be interesting to extend current flow control mechanism so that it remains effective and applicable in such scenarios.
    \item Second, this paper proposed a two-tier queuing architecture to bound the queuing delay caused by non-conserved flows. However, new designs are required to address various practical constraints. For example, many existing switches in data center networks only implement FIFO queues for outgoing ports. Designing a queue management mechanism for the existing switch fabric that can benefit from non-conserved flows is an interesting problem.
    \item Third, improving the window-based scheduling for small files at the source node is another important problem. In our simulations, the window-based scheduling strategy does not employ feedback from the destination. Incorporating feedback---such as the number of coded packets successfully received---could enable the design of a more efficient scheduling mechanism.
\end{itemize}

\FloatBarrier
\phantomsection
\addcontentsline{toc}{section}{\refname}
\bibliographystyle{IEEEtran}
\bibliography{references}

@STRING{mar = "March"}

@STRING{apr = "April"}

@STRING{jun = "June"}

@STRING{jul = "July"}

@STRING{aug = "August"}

@STRING{oct = "October"}

@STRING{dec = "December"}

@article{11569957,
  author={Cai, Xuhong and Chen, Yi and Yang, Shenghao and Shi, Xingyan},
  journal={IEEE Transactions on Networking},
  title={Non-conserved flow control for erasure coding-based network communications},
  year={2026},
  volume={34},
  pages={5954--5969},
  doi={10.1109/TON.2026.3704596},
  url={https://doi.org/10.1109/TON.2026.3704596}
}

@article{rizzo1997effective,
  title={Effective erasure codes for reliable computer communication protocols},
  author={Rizzo, Luigi},
  journal={ACM SIGCOMM computer communication review},
  volume={27},
  number={2},
  pages={24--36},
  year={1997},
  publisher={ACM New York, NY, USA}
}

@article{byers1998digital,
  title={A digital fountain approach to reliable distribution of bulk data},
  author={Byers, John W and Luby, Michael and Mitzenmacher, Michael and Rege, Ashutosh},
  journal={ACM SIGCOMM Computer Communication Review},
  volume={28},
  number={4},
  pages={56--67},
  year={1998},
  publisher={ACM New York, NY, USA}
}

@article{cui2014fmtcp,
  title={{FMTCP}: A fountain code-based multipath transmission control protocol},
  author={Cui, Yong and Wang, Lian and Wang, Xin and Wang, Hongyi and Wang, Yining},
  journal={IEEE/ACM Transactions on Networking},
  volume=23,
  number=2,
  pages={465--478},
  year=2014,
  publisher={IEEE}
}

@article{michel2022flec,
  title={Fl{EC}: Enhancing {QUIC} with application-tailored reliability mechanisms},
  author={Michel, Fran{\c{c}}ois and Cohen, Alejandro and Malak, Derya and De Coninck, Quentin and M{\'e}dard, Muriel and Bonaventure, Olivier},
  journal={IEEE/ACM Transactions on Networking},
  volume={31},
  number={2},
  pages={606--619},
  year={2022},
  publisher={IEEE}
}

@article{gao2025ldmp,
  title={{LDMP-FEC}: A real-time low-latency scheduling algorithm for video transmission in heterogeneous networks},
  author={Gao, Tingjin and Chen, Feng and Chen, Pingping},
  journal={Electronics},
  volume={14},
  number={3},
  pages={563},
  year={2025},
  publisher={MDPI}
}

@article{chen2026coding,
  title={Coding for Reliable Packet Delivery Via Multiple Wireless Bufferless Servers With Delay Constraints},
  author={Chen, Jiajun and Sung, Chi Wan and Wong, Eric WM and Wong, MF},
  journal={IEEE Transactions on Vehicular Technology},
  year={2026},
  publisher={IEEE}
}

@inproceedings{michel2019quic,
  title={{QUIC-FEC}: Bringing the benefits of Forward Erasure Correction to {QUIC}},
  author={Michel, Fran{\c{c}}ois and De Coninck, Quentin and Bonaventure, Olivier},
  booktitle={2019 IFIP Networking Conference},
  pages={1--9},
  year={2019},
  organization={IEEE}
}

@misc{rfc9407,
    series =    {Request for Comments},
    number =    9407,
    howpublished =  {RFC 9407},
    publisher = {RFC Editor},
    doi =       {10.17487/RFC9407},
    url2 =       {https://www.rfc-editor.org/info/rfc9407},
    author =    {Jonathan Detchart and Emmanuel Lochin and Jerome Lacan and Vincent Roca},
    title =     {{Tetrys: An On-the-Fly Network Coding Protocol}},
    pagetotal = 23,
    year =      2023,
    month =     jun,
}

@inproceedings{gangidi2024rdma,
  title={{RDMA} over {E}thernet for distributed {AI} training at meta scale},
  author={Gangidi, Adithya and Miao, Rui and Zheng, Shengbao and Bondu, Sai Jayesh and Goes, Guilherme and Morsy, Hany and Puri, Rohit and Riftadi, Mohammad and Shetty, Ashmitha Jeevaraj and Yang, Jingyi and others},
  booktitle={Proceedings of the ACM SIGCOMM 2024 Conference},
  pages={57--70},
  year={2024}
}

@inproceedings{khalilov2025sdr,
  title={{SDR-RDMA}: Software-Defined Reliability Architecture for Planetary Scale {RDMA} Communication},
  author={Khalilov, Mikhail and Shen, Siyuan and Chrapek, Marcin and Chen, Tiancheng and Nakano, Kenji and Mazzoletti, Nicola and Gootzen, Peter-Jan and Di Girolamo, Salvatore and Nudelman, Rami and Bloch, Gil and others},
  booktitle={Proceedings of the International Conference for High Performance Computing, Networking, Storage and Analysis},
  pages={1223--1239},
  year={2025}
}

@inproceedings{bonato2025uno,
  title={Uno: A One-Stop Solution for Inter-and Intra-Data Center Congestion Control and Reliable Connectivity},
  author={Bonato, Tommaso and Abdous, Sepehr and Kabbani, Abdul and Ghalayini, Ahmad and Gebara, Nadeen and Lam, Terry and Agarwal, Anup and Chen, Tiancheng and Yu, Zhuolong and Taranov, Konstantin and others},
  booktitle={Proceedings of the International Conference for High Performance Computing, Networking, Storage and Analysis},
  pages={1195--1210},
  year={2025}
}

@inproceedings{li2007smarttunnel,
  title={Smarttunnel: Achieving reliability in the {Internet}},
  author={Li, Yi and Zhang, Yin and Qiu, Lili and Lam, Simon},
  booktitle={IEEE INFOCOM 2007},
  pages={830--838},
  year={2007},
  organization={IEEE}
}

@inproceedings{sundararajan2009network,
  title={Network coding meets {TCP}},
  author={Sundararajan, Jay Kumar and Shah, Devavrat and M{\'e}dard, Muriel and Mitzenmacher, Michael and Barros, Joao},
  booktitle={IEEE INFOCOM 2009},
  pages={280--288},
  year={2009},
  organization={IEEE}
}

@article{sundararajan2011network,
  title={Network coding meets {TCP}: Theory and implementation},
  author={Sundararajan, Jay Kumar and Shah, Devavrat and M{\'e}dard, Muriel and Jakubczak, Szymon and Mitzenmacher, Michael and Barros, Joao},
  journal={Proceedings of the IEEE},
  volume={99},
  number={3},
  pages={490--512},
  year={2011},
  publisher={IEEE}
}

@article{ferlin2018mptcp,
  title={{MPTCP} meets {FEC}: Supporting latency-sensitive applications over heterogeneous networks},
  author={Ferlin, Simone and Kucera, Stepan and Claussen, Holger and Alay, {\"O}zg{\"u}},
  journal={IEEE/ACM Transactions on Networking},
  volume={26},
  number={5},
  pages={2005--2018},
  year={2018},
  publisher={IEEE}
}

@misc{rfc9265,
    series =    {Request for Comments},
    number =    9265,
    howpublished =  {RFC 9265},
    publisher = {RFC Editor},
    doi =       {10.17487/RFC9265},
    url2 =       {https://www.rfc-editor.org/info/rfc9265},
        author =    {Nicolas Kuhn and Emmanuel Lochin and François Michel and Michael Welzl},
    title =     {{Forward Erasure Correction (FEC) Coding and Congestion Control in Transport}},
    pagetotal = 21,
    year =      2022,
    month =     jul,
}

@incollection{kar2001optimization,
  title={Optimization based rate control for multipath sessions},
  author={Kar, Koushik and Sarkar, Saswati and Tassiulas, Leandros},
  booktitle={Teletraffic Science and Engineering},
  volume={4},
  pages={805--816},
  year={2001},
  publisher={Elsevier}
}

@article{liu2015joint,
  title={Joint congestion control and routing optimization: An efficient second-order distributed approach},
  author={Liu, Jia and Shroff, Ness B and Xia, Cathy H and Sherali, Hanif D},
  journal={IEEE/ACM Transactions on Networking},
  volume={24},
  number={3},
  pages={1404--1420},
  year={2015},
  publisher={IEEE}
}

@article{yu2026rcc,
  title={{RCC}: Rate-Based Congestion Control for the Lossless Network},
  author={Yu, Xiaoshan and Gu, Huaxi and Zhang, Qian},
  journal={IEEE Transactions on Network and Service Management},
  volume={23},
  pages={2440--2451},
  year={2026},
  publisher={IEEE}
}

@inproceedings{zhang2024revisiting,
  title={Revisiting congestion control for lossless {E}thernet},
  author={Zhang, Yiran and Meng, Qingkai and Hu, Chaolei and Ren, Fengyuan},
  booktitle={21st USENIX Symposium on Networked Systems Design and Implementation (NSDI 24)},
  pages={131--148},
  year={2024}
}

@inproceedings{liu2025pyrrha,
  title={Pyrrha: Congestion-Root-Based Flow Control to Eliminate Head-of-Line Blocking in Datacenter},
  author={Liu, Kexin and Zhang, Zhaochen and Liu, Chang and Wang, Yizhi and Addanki, Vamsi and Schmid, Stefan and Wang, Qingyue and Chen, Wei and Wang, Xiaoliang and Zheng, Jiaqi and others},
  booktitle={22nd USENIX Symposium on Networked Systems Design and Implementation (NSDI 25)},
  pages={379--405},
  year={2025}
}

@inproceedings {backpressure,
author = {Prateesh Goyal and Preey Shah and Kevin Zhao and Georgios Nikolaidis and Mohammad Alizadeh and Thomas E. Anderson},
title = {Backpressure Flow Control},
booktitle = {19th USENIX Symposium on Networked Systems Design and Implementation (NSDI 22)},
year = {2022},
pages = {779--805},
}

@inproceedings{warrier2009diffq,
  title={{DiffQ}: Practical differential backlog congestion control for wireless networks},
  author={Warrier, Ajit and Janakiraman, Sankararaman and Ha, Sangtae and Rhee, Injong},
  booktitle={IEEE INFOCOM 2009},
  pages={262--270},
  year={2009},
  organization={IEEE}
}

@article{reed1960polynomial,
  title={Polynomial codes over certain finite fields},
  author={Reed, Irving S and Solomon, Gustave},
  journal={Journal of the society for industrial and applied mathematics},
  volume={8},
  number={2},
  pages={300--304},
  year={1960},
  publisher={SIAM}
}

@inproceedings{luby2002lt,
  title={{LT} codes},
  author={Luby, Michael},
  booktitle={43rd Annual IEEE Symposium on Foundations of Computer Science (FOCS 02)},
  pages={271--271},
  year={2002},
  organization={IEEE Computer Society}
}

@article{shokrollahi2006raptor,
  title={Raptor codes},
  author={Shokrollahi, Amin},
  journal={IEEE Transactions on Information Theory},
  volume={52},
  number={6},
  pages={2551--2567},
  year={2006},
  publisher={IEEE}
}

@article{martinian2004burst,
  title={Burst erasure correction codes with low decoding delay},
  author={Martinian, Emin and Sundberg, C-EW},
  journal={IEEE Transactions on Information theory},
  volume={50},
  number={10},
  pages={2494--2502},
  year={2004},
  publisher={IEEE}
}

@ARTICLE{badr2017,
  author={Badr, Ahmed and Patil, Pratik and Khisti, Ashish and Tan, Wai-Tian and Apostolopoulos, John},
  journal={IEEE Transactions on Information Theory}, 
  title={Layered Constructions for Low-Delay Streaming Codes}, 
  year={2017},
  volume={63},
  number={1},
  pages={111-141},
  doi={10.1109/TIT.2016.2618924}
}

@misc{rfc5053,
    series =    {Request for Comments},
    number =    5053,
    howpublished =  {RFC 5053},
    publisher = {RFC Editor},
    doi =       {10.17487/RFC5053},
    url2 =       {https://www.rfc-editor.org/info/rfc5053},
    author =    {Amin Shokrollahi and Thomas Stockhammer and Michael Luby and Mark Watson},
    title =     {{Raptor Forward Error Correction Scheme for Object Delivery}},
    pagetotal = 46,
    year =      2007,
    month =     oct,
}

@misc{rfc6330,
    series =    {Request for Comments},
    number =    6330,
    howpublished =  {RFC 6330},
    publisher = {RFC Editor},
    doi =       {10.17487/RFC6330},
    url2 =       {https://www.rfc-editor.org/info/rfc6330},
    author =    {Lorenz Minder and Amin Shokrollahi and Mark Watson and Michael Luby and Thomas Stockhammer},
    title =     {{RaptorQ Forward Error Correction Scheme for Object Delivery}},
    pagetotal = 69,
    year =      2011,
    month =     aug,
}

@article{shokrollahi2011raptor,
  title={Raptor codes},
  author={Shokrollahi, Amin and Luby, Michael},
  journal={Foundations and trends in communications and information theory},
  volume={6},
  number={3--4},
  pages={213--322},
  year={2011},
  publisher={Now Publishers, Inc.}
}

@article{peng2014multipath,
  title={Multipath {TCP}: Analysis, design, and implementation},
  author={Peng, Qiuyu and Walid, Anwar and Hwang, Jaehyun and Low, Steven H},
  journal={IEEE/ACM Transactions on Networking},
  volume={24},
  number={1},
  pages={596--609},
  year={2014},
  publisher={IEEE}
}

@misc{rfc6356,
    series =    {Request for Comments},
    number =    6356,
    howpublished =  {RFC 6356},
    publisher = {RFC Editor},
    doi =       {10.17487/RFC6356},
    url2 =       {https://www.rfc-editor.org/info/rfc6356},
        author =    {Costin Raiciu and Mark J. Handley and Damon Wischik},
    title =     {{Coupled Congestion Control for Multipath Transport Protocols}},
    pagetotal = 12,
    year =      2011,
    month =     oct,
}

@misc{rfc8684,
    series =    {Request for Comments},
    number =    8684,
    howpublished =  {RFC 8684},
    publisher = {RFC Editor},
    doi =       {10.17487/RFC8684},
    url2 =       {https://www.rfc-editor.org/info/rfc8684},
        author =    {Alan Ford and Costin Raiciu and Mark J. Handley and Olivier Bonaventure and Christoph Paasch},
    title =     {{TCP} Extensions for Multipath Operation with Multiple Addresses},
    pagetotal = 68,
    year =      2020,
    month =     mar,
}

@misc{rfc2328,
    series =    {Request for Comments},
    number =    2328,
    howpublished =  {RFC 2328},
    publisher = {RFC Editor},
    doi =       {10.17487/RFC2328},
    url2 =       {https://www.rfc-editor.org/info/rfc2328},
    author =    {John Moy},
    title =     {{OSPF Version 2}},
    pagetotal = 244,
    year =      1998,
    month =     apr,
    day =       1,
}

@misc{rfc1195,
    series =    {Request for Comments},
    number =    1195,
    howpublished =  {RFC 1195},
    publisher = {RFC Editor},
    doi =       {10.17487/RFC1195},
    url2 =       {https://www.rfc-editor.org/info/rfc1195},
    author =    {R. Callon},
    title =     {{Use of OSI IS-IS for Routing in TCP/IP and Dual Environments}},
    pagetotal = 85,
    year =      1990,
    month =     dec,
}

@article{kelly1998rate,
  title={Rate control for communication networks: Shadow prices, proportional fairness and stability},
  author={Kelly, Frank P and Maulloo, Aman K and Tan, David Kim Hong},
  journal={Journal of the Operational Research Society},
  volume={49},
  number={3},
  pages={237--252},
  year={1998},
  publisher={Taylor \& Francis}
}

@article{shakkottai2008network,
  title={Network optimization and control},
  author={Shakkottai, Srinivas and Srikant, Rayadurgam and others},
  journal={Foundations and Trends in Networking},
  volume={2},
  number={3},
  pages={271--379},
  year={2008},
  publisher={Now Publishers, Inc.}
}

@book{srikant2004mathematics,
  title={The mathematics of {Internet} congestion control},
  author={Srikant, Rayadurgam and Ba{\c{s}}ar, Tamer},
  year={2004},
  publisher={Springer}
}

@book{low2022analytical,
  title={Analytical methods for network congestion control},
  author={Low, Steven H},
  year={2022},
  publisher={Springer Nature}
}

@article{feijer2010stability,
  title={Stability of primal--dual gradient dynamics and applications to network optimization},
  author={Feijer, Diego and Paganini, Fernando},
  journal={Automatica},
  volume={46},
  number={12},
  pages={1974--1981},
  year={2010},
  publisher={Elsevier}
}

@article{cherukuri2016asymptotic,
  title={Asymptotic convergence of constrained primal--dual dynamics},
  author={Cherukuri, Ashish and Mallada, Enrique and Cort{\'e}s, Jorge},
  journal={Systems \& Control Letters},
  volume={87},
  pages={10--15},
  year={2016},
  publisher={Elsevier}
}

@Misc{networksimulator,
note = {Network simulator. \url{ https://github.com/TL-System/ns.py.}}
}

@Misc{abilene,
note = {Abilene Backbone. \url{ http://abilene.internet2.edu/}}
}

@article{al2008scalable,
  title={A scalable, commodity data center network architecture},
  author={Al-Fares, Mohammad and Loukissas, Alexander and Vahdat, Amin},
  journal={ACM SIGCOMM computer communication review},
  volume={38},
  number={4},
  pages={63--74},
  year={2008},
  publisher={ACM New York, NY, USA}
}

@Misc{raptorqimplementation,
note = {RaptorQ implementation. \url{ https://github.com/cberner/raptorq.}}
}

@article{raiciu2011improving,
  title={Improving datacenter performance and robustness with multipath {TCP}},
  author={Raiciu, Costin and Barre, Sebastien and Pluntke, Christopher and Greenhalgh, Adam and Wischik, Damon and Handley, Mark},
  journal={ACM SIGCOMM Computer Communication Review},
  volume={41},
  number={4},
  pages={266--277},
  year={2011},
  publisher={ACM New York, NY, USA}
}

@inproceedings{cho2017credit,
  title={Credit-scheduled delay-bounded congestion control for datacenters},
  author={Cho, Inho and Jang, Keon and Han, Dongsu},
  booktitle={Proceedings of the Conference of the ACM Special Interest Group on Data Communication},
  pages={239--252},
  year={2017}
}

@inproceedings{li2023towards,
  title={Towards fine-grained and practical flow control for datacenter networks},
  author={Li, Wenxue and Zeng, Chaoliang and Hu, Jinbin and Chen, Kai},
  booktitle={2023 IEEE 31st International Conference on Network Protocols (ICNP)},
  pages={1--11},
  year={2023},
  organization={IEEE}
}

@article{zhu2015congestion,
  title={Congestion control for large-scale {RDMA} deployments},
  author={Zhu, Yibo and Eran, Haggai and Firestone, Daniel and Guo, Chuanxiong and Lipshteyn, Marina and Liron, Yehonatan and Padhye, Jitendra and Raindel, Shachar and Yahia, Mohamad Haj and Zhang, Ming},
  journal={ACM SIGCOMM Computer Communication Review},
  volume={45},
  number={4},
  pages={523--536},
  year={2015},
  publisher={ACM New York, NY, USA}
}

\clearpage
\appendix

\section{Notation}
\label{app:notation}

Table~\ref{notation_summary} provides a summary of the key notations used throughout this paper.

 \begin{table}[!htbp]
   \centering
   \caption{Summary of key notations}
   \label{notation_summary}
   \small
   \setlength{\tabcolsep}{4pt}
   \renewcommand{\arraystretch}{1.1}
   \begin{tabularx}{\linewidth}{@{}l>{\raggedright\arraybackslash}Xc@{}}
     \toprule
     \textbf{Symbol} & \textbf{Meaning} & \textbf{Section}\\
     \midrule
     ${\cal E}, {\cal V}$& link set and node set of considered communication network & \ref{theoretical_framework}\\
     $K$& number of users & \ref{theoretical_framework}\\
     $s_i, d_i$& source node and destination node of user $i$ & \ref{theoretical_framework}\\
     $f_e^i$& allocated transmission rate for user $i$ on link $e$ & \ref{theoretical_framework}\\
     $x_i$& end-to-end communication rate for user $i$ & \ref{theoretical_framework}\\
     $c_e, y_e$ & capacity of link $e$, total allocated rate on link $e$ & \ref{theoretical_framework}\\
     \rule{0pt}{8pt} ${\cal E}_i, {\cal V}_i, \bar{\cal V}_i$ & link set, node set and intermediate node set used by user $i$, $\bar{\cal V}_i = {\cal V}_i\backslash \{s_i,d_i\}$ & \ref{theoretical_framework}\\
     ${\cal I}_i(u), {\cal O}_i(u)$& incoming and outgoing link set that can be used by user $i$ at node $u$ & \ref{theoretical_framework}\\
     $f_{u^{\rightarrow}}^i, f_{u^{\leftarrow}}^i$ & total outgoing rate and incoming rate allocated to user $i$ at node $u$, respectively & \ref{theoretical_framework}\\
     $q_u^i, \Delta q_{e}^i$& node price at node $u \in {\cal V}_i$ for user $i$, $\Delta q_{e}^i = q_v^i - q_u^i$ & \ref{theoretical_framework}\\
     $p_e$& link price on link $e$ & \ref{theoretical_framework}\\
    $\mathbf{f}, \mathbf{f}^i$& allocated transmission rate vector for all users, and user $i$ & \ref{theoretical_framework}\\
     $\mathbf{p}$& link price vector for all links & \ref{theoretical_framework}\\
     $\mathbf{q}, \mathbf{q}^i$& node price vector for all users, and user $i$ & \ref{theoretical_framework}\\
     $\mathbf{H}_i, \mathbf{G}_i$& link embedding matrix and node-link incidence matrix for user $i$  & \ref{theoretical_framework}\\
     $\kappa_e^i(\mathbf{f}^i), \gamma_{u}^i, \varepsilon_e$& positive gains for the update of rates, node prices, and link prices, respectively & \ref{theoretical_framework}\\
     $\phi_e^i(\mathbf{f}^i)$& parameter determining the equilibrium property of (\ref{fluid_model_one})-(\ref{fluid_model_three})  & \ref{theoretical_framework}\\
     $({\bm \kappa}^i(\mathbf{f}^i), {\bm \phi}^i(\mathbf{f}^i))$& a specific congestion control algorithm for user $i$ & \ref{theoretical_framework}\\
     $({\bm \kappa}, {\bm \phi})$& a congestion control algorithm & \ref{theoretical_framework}\\
     $T_e$& interval between two updates of $f_e^i$ for all users $i$ traversing link $e$ & \ref{design_basics}, \ref{imp_opt}\\
     $\hat{f}_e^i$& actual transmission rate for user $i$ on link $e$ & \ref{design_basics}\\
      $P_e, Q_u^i$& occupied size of the link queue for link $e$, and idle size of the user queue at node $u$ for user $i$ & \ref{design_basics}\\
     \bottomrule
 \end{tabularx}
 \end{table}

\section{Proof of Theorem~\ref{existence_equilibrium}}
\label{app:existence_equilibrium}
By Condition \ref{assumption_one}, given any $(\mathbf p,\mathbf q)\in\mathcal D$, there exists $\mathbf f(\mathbf p,\mathbf q)$ satisfying \eqref{equivalent_one} for all $i$ and $e\in\mathcal E_i$. Now we prove that there exists $(\mathbf p,\mathbf q)\in\mathcal D$ satisfying \eqref{equivalent_three} and \eqref{equivalent_two}.

Note that $\mathcal D$ is open. We use $cl(\mathcal D)$ to denote its closure by adding the limit points $\{(\mathbf p,\mathbf q):\mathbf p\geq\mathbf 0,\mathbf q\geq \mathbf 0, p_e-\Delta q_e^i=p_e+q_u^i-q_v^i=0 \text{ for some } e=(u,v) \text{ and } i\}$. At the limit points, we have $f_e^i(\mathbf p,\mathbf q)=\infty$ for some $e$ and $i$. Consider $(\mathbf p,\mathbf q)\in cl(\mathcal D)$.

For each link $e\in\mathcal E$, define
\begin{align*}
g_e(\mathbf{p}, \mathbf{q}) &= c_e - y_e = c_e - \sum_{i: e \in {\cal E}_i}f_e^i(\mathbf{p}, \mathbf{q}),\\
h_e(\mathbf{p}, \mathbf{q}) &= -(g_e(\mathbf{p}, \mathbf{q}))^2.
\end{align*}
 For each user $i$ and node $u\in \bar{\cal V}_i$, define
 \begin{align*}
 g_u^i(\mathbf{p}, \mathbf{q}) &= \sum_{e \in {\cal I}_i(u)} f^i_e(\mathbf{p}, \mathbf{q}) - \sum_{e \in {\cal O}_i(u)} f^i_e(\mathbf{p}, \mathbf{q}), \\
 h_u^i(\mathbf{p}, \mathbf{q}) &= -\big(g_u^i(\mathbf{p}, \mathbf{q})\big)^2.
 \end{align*}
Condition \ref{assumption_one} implies the following facts:
\begin{itemize}
\item $g_e(\mathbf{p}, \mathbf{q})$ is non-decreasing in $p_e$, since for every user $i$ and $e\in\mathcal E_i$, $f_e^i(\mathbf{p}, \mathbf{q})$ is non-increasing in $p_e$.
\item $g_u^i(\mathbf{p}, \mathbf{q})$ is non-decreasing in $q_u^i$, since for $e \in {\cal I}_i(u)$, $f^i_e(\mathbf{p}, \mathbf{q})$ increases with $q_u^i$, while for $e \in {\cal O}_i(u)$, $f^i_e(\mathbf{p}, \mathbf{q})$ decreases with $q_u^i$.
\item $\lim_{p_e \to \infty}g_e(\mathbf{p}, \mathbf{q}) = c_e$ since $\lim_{p_e \to \infty}f_e^i(\mathbf{p}, \mathbf{q}) = 0$.
\end{itemize}

For each $e \in \mathcal E$, let $\mathbf p_{-e} := (p_j)_{j \in \mathcal E \setminus \{e\}} \in \mathbb R^{|\mathcal E|-1}$ denote the subvector of $\mathbf p$ excluding $p_e$. Fix $\mathbf p_{-e}$ and $\mathbf q$. We first show that
$h_e(\mathbf p, \mathbf q) = h_e(p_e, \mathbf p_{-e}, \mathbf q)$
is quasi-concave in $p_e$ on the feasible set $\{p_e \ge \underline{p_e}\}$, where
\begin{equation*}
    \underline{p_e} = \max\Big\{\, 0,\; \max_{j:\, e=(u,v)\in \mathcal E_j} \big(q_v^j - q_u^j\big) \Big\}.
\end{equation*}
We likewise write $g_e(\mathbf p, \mathbf q) = g_e(p_e, \mathbf p_{-e}, \mathbf q)$.

Consider two cases:
\begin{enumerate}
\item $\underline{p_e}=\max_{j:e=(u,v)\in\mathcal E_j}\{q_v^j-q_u^j\}>0$.
When $p_e=\underline{p_e}$, since $f_e^i(\mathbf p,\mathbf q)=\infty$ for some $i$, we have $g_e(\underline{p_e},\mathbf p_{-e},\mathbf q)=-\infty$. Moreover, $g_e$ is non-decreasing and continuous in $p_e$, and
\[
  \lim_{p_e \to \infty}g_e(p_e, \mathbf{p}_{-e}, \mathbf{q}) = c_e>0.
\]
By the intermediate value theorem, there exists $\tilde p_e>\underline{p_e}$ such that $g_e(\tilde p_e, \mathbf{p}_{-e}, \mathbf{q}) = 0 $. Hence $g_e(p_e, \mathbf{p}_{-e}, \mathbf{q})\leq 0 $ for $p_e \in [\underline{p_e}, \tilde p_e]$ and $g_e(p_e, \mathbf{p}_{-e}, \mathbf{q}) \geq 0 $ for $p_e \in [\tilde p_e, \infty)$. Therefore, $h_e(p_e, \mathbf{p}_{-e}, \mathbf{q})$ is non-decreasing on $[\underline{p_e}, \tilde p_e]$ and non-increasing on $[\tilde p_e, \infty)$, so $h_e$ is quasi-concave in $p_e$ and
        \begin{align}
            \max_{p_e\geq \underline{p_e}}h_e(p_e, \mathbf{p}_{-e}, \mathbf{q}) = 0.
            \label{condition_case_two}
        \end{align}
\item $\underline{p_e}=0$.
If $g_e(0, \mathbf{p}_{-e}, \mathbf{q}) \geq 0$, then since $g_e$ is non-decreasing in $p_e$, we have $g_e(p_e, \mathbf{p}_{-e}, \mathbf{q}) \geq 0$ for all $p_e \geq 0 $. Hence $h_e(p_e, \mathbf{p}_{-e}, \mathbf{q})$ is non-increasing in $p_e$, so it is quasi-concave, and
        \begin{align}
            \arg\max_{p_e\geq 0}h_e(p_e, \mathbf{p}_{-e}, \mathbf{q}) = 0.
            \label{condition_case_one}
        \end{align}
If $g_e(0, \mathbf{p}_{-e}, \mathbf{q}) < 0$, then by the same argument as in Case 1 (using continuity and monotonicity of $g_e$ in $p_e$ and the fact that $\lim_{p_e\to\infty} g_e(p_e,\mathbf p_{-e},\mathbf q) = c_e > 0$), there exists $\tilde p_e'>0$ such that $g_e(\tilde p_e', \mathbf{p}_{-e}, \mathbf{q}) = 0 $. So $h_e(p_e, \mathbf{p}_{-e}, \mathbf{q})$ is non-decreasing on $[0, \tilde p_e']$ and non-increasing on $[\tilde p_e', \infty)$. Hence $h_e(p_e, \mathbf{p}_{-e}, \mathbf{q})$ quasi-concave in $p_e$ and \eqref{condition_case_two} holds.
\end{enumerate}
Overall $h_e(p_e, \mathbf{p}_{-e}, \mathbf{q})$ is quasi-concave in $p_e$.

 For each user $i$ and node $u\in\bar{\cal V}_i$, let $\mathbf{q}_{-i,u}$ denote the subvector of $\mathbf{q}$ obtained by removing $q_u^i$. Fix $\mathbf{p}$ and $\mathbf{q}_{-i,u}$. We next
 show that $h_u^i(\mathbf{p}, \mathbf{q})=h_u^i(\mathbf{p}, q_u^i, \mathbf{q}_{-i,u})$ is quasi-concave in $q_u^i$ on the feasible interval $[\underline{q_u^i}, \overline{q_u^i}]$, where
\begin{align*}
\underline{q_u^i} &= \max\{0,\max_{e:e=(u,v)\in \mathcal O_i(u)} (q_v^i-p_e)\},\\
\overline{q_u^i} &= \min_{e:e=(v,u)\in \mathcal I_i(u)} (q_v^i+p_e).
\end{align*}
 We write $g_u^i(\mathbf p,\mathbf q)=g_u^i(\mathbf{p}, q_u^i, \mathbf{q}_{-i,u})$. Consider two cases:
\begin{enumerate}
    \item $\underline{q_u^i}=\max_{e:e=(u,v)\in \mathcal O_i(u)} (q_v^i-p_e) > 0$. When $q_u^i=\underline{q_u^i}$, since $f_e^i(\mathbf p,\mathbf q)=\infty$ for some $e\in\mathcal O_i(u)$, $g_u^i(\mathbf p,\underline{q_u^i},\mathbf{q}_{-i,u})=-\infty$. When $q_u^i=\overline{q_u^i}$, since $f_e^i(\mathbf p,\mathbf q)=\infty$ for some $e\in\mathcal I_i(u)$, $g_u^i(\mathbf p,\overline{q_u^i},\mathbf{q}_{-i,u})=\infty$. Moreover, $g_u^i$ is non-decreasing and continuous in $q_u^i$. By the intermediate value theorem, there exists $\underline{q_u^i}<\tilde q_u^{i}<\overline{q_u^i}$ such that $g_u^i(\mathbf{p}, \tilde q_u^{i},  \mathbf{q}_{-i,u}) = 0 $. It follows that $h_u^i(\mathbf{p}, q_u^i, \mathbf{q}_{-i,u})$ is non-decreasing for $q_u^i \in [\underline{q_u^i}, \tilde q_u^{i}]$ and non-increasing for $q_u^i \in [\tilde q_u^{i}, \overline{q_u^i}]$. Therefore $h_u^i(\mathbf{p}, q_u^i, \mathbf{q}_{-i,u})$ is quasi-concave in $q_u^i$ and
        \begin{align}
            \max_{\underline{q_u^i}\leq q_u^i\leq\overline{q_u^i}}h_u^i(\mathbf{p}, q_u^i, \mathbf{q}_{-i,u}) = 0.
            \label{condition_case_two_}
        \end{align}
\item $\underline{q_u^i}=0$.
If $g_u^i(\mathbf{p}, 0, \mathbf{q}_{-i,u}) \geq 0$, then $g_u^i(\mathbf{p}, q_u^i,  \mathbf{q}_{-i,u})\geq 0$ for all $q_u^i\geq0$, because $g_u^i$ is non-decreasing in $q_u^i$. Hence $h_u^i(\mathbf{p}, q_u^i, \mathbf{q}_{-i,u})$ is non-increasing in $q_u^i$, thus quasi-concave and
        \begin{align}
            \arg\max_{0\leq q_u^i\leq\overline{q_u^i}}h_u^i(\mathbf{p}, q_u^i, \mathbf{q}_{-i,u}) = 0.
            \label{condition_case_one_}
        \end{align}
If $g_u^i(\mathbf{p}, 0, \mathbf{q}_{-i,u}) < 0$, by the same argument as for Case 1, there exists $\tilde q_u^{i'}>0$ such that $g_u^i(\mathbf{p}, \tilde q_u^{i'},  \mathbf{q}_{-i,u}) = 0 $. Since $ g_u^i(\mathbf{p}, q_u^i, \mathbf{q}_{-i,u})$ is non-decreasing in $q_u^i$, it follows that $h_u^i(\mathbf{p}, q_u^i, \mathbf{q}_{-i,u})$ is non-decreasing for $q_u^i \in [0, \tilde q_u^{i'}]$ and non-increasing for $q_u^i \in [\tilde q_u^{i'}, \overline{q_u^i}]$. Therefore $h_u^i(\mathbf{p}, q_u^i, \mathbf{q}_{-i,u})$ is quasi-concave in $q_u^i$ and \eqref{condition_case_two_} holds.
    \end{enumerate}
In summary, $h_u^i(\mathbf{p}, q_u^i, \mathbf{q}_{-i,u})$ is quasi-concave in $q_u^i$.

Define the compact set $\mathcal D_b(\xi)=\{(\mathbf p,\mathbf q): 0\leq p_e \leq \xi, 0\leq q_u^i \leq \xi, \forall e, \forall i, \forall u\in\mathcal{\bar V}_i\}$ for some $\xi\in\mathbb R_{+}$. Let $\mathcal{\bar D}(\xi)=\mathcal D_b(\xi)\cap cl(\mathcal D)$, which is compact and convex. For $(\mathbf p,\mathbf q)\in\mathcal{\bar D}(\xi)$ and each $e\in\mathcal E$, the function $h_e(p_e, \mathbf{p}_{-e}, \mathbf{q})$ is continuous and quasi-concave in $p_e$; for each $i$ and $u\in\mathcal{\bar V}_i$, the function $h_u^i(\mathbf{p}, q_u^i, \mathbf{q}_{-i,u})$ is continuous and quasi-concave in $q_u^i$. By the Debreu–Glicksberg–Fan theorem, there exists a pure-strategy Nash equilibrium $(\mathbf{p}^{\star}, \mathbf{q}^{\star})\in\mathcal{\bar D}(\xi)$ such that
    \begin{align*}
        p_e^{\star} &\in \arg\max_{p_e \in \mathbb{R}_+}h_e(p_e, \mathbf{p}_{-e}^{\star}, \mathbf{q}^{\star}), \\
        q_u^{i\star} &\in \arg\max_{q_u^i \in \mathbb{R}_+}h_u^i(\mathbf{p}^{\star}, q_u^i, \mathbf{q}_{-i,u}^{\star}).
    \end{align*}
For sufficiently large $\xi$, $(\mathbf{p}^{\star}, \mathbf{q}^{\star})$ satisfies  \eqref{condition_case_two} or \eqref{condition_case_one}. If $ p_{e}^{\star} > 0$, $h_e(p_{e}^{\star}, \mathbf{p}_{-e}^{\star}, \mathbf{q}^{\star}) = 0$, and if $ p_{e}^{\star} = 0$, $ g_e(p_{e}^{\star}, \mathbf{p}_{-e}^{\star}, \mathbf{q}^{\star}) \geq 0 $. Hence, $(\mathbf{p}^{\star}, \mathbf{q}^{\star})$ satisfies (\ref{equivalent_three}). Likewise $(\mathbf{p}^{\star}, \mathbf{q}^{\star})$ satisfies \eqref{condition_case_two_} or \eqref{condition_case_one_}; thus $ g_u^i(\mathbf{p}^{\star}, q_u^{i\star}, \mathbf{q}_{-i,u}^{\star}) \geq 0 $ if $q_u^{i\star} = 0$ and $ h_u^i(\mathbf{p}^{\star}, q_u^{i\star}, \mathbf{q}_{-i,u}^{\star}) = 0 $ if $q_u^{i\star} > 0$. Hence, $(\mathbf{p}^{\star}, \mathbf{q}^{\star})$ satisfies \eqref{equivalent_two}.

\section{Proof of Theorem~\ref{uniqueness_equilibrium}}
\label{app:uniqueness_equilibrium}

The proof uses the following lemma from \cite{peng2014multipath}.
\begin{lemma}
    Let $F: \mathbb{R}^n \rightarrow \mathbb{R}^n$ be continuously differentiable. If the symmetric part of its Jacobian matrix, i.e., $\frac{1}{2}(\frac{\partial F}{\partial \mathbf{x}}(\mathbf{x})+\frac{\partial F}{\partial \mathbf{x}}(\mathbf{x})^{\top})$, is negative definite for all $\mathbf{x}$, then for any $\mathbf{x}_1 \neq \mathbf{x}_2 \in \mathbb{R}^n$, $(\mathbf{x}_1 - \mathbf{x}_2)^{\top}(F(\mathbf{x}_1)-F(\mathbf{x}_2)) < 0$.
    \label{negative_definite_result}
\end{lemma}

We prove uniqueness of the equilibrium by contradiction. Suppose there are two distinct finite equilibria, $ (\hat{\mathbf f}, \hat{\mathbf p},\hat{\mathbf q}) $ and $ (\tilde{\mathbf f}, \tilde{\mathbf p},\tilde{\mathbf q})$.
Let $\underline{\hat{\mathbf p}}=(\hat p_e)_{e \in {\cal E}_i, i=1, 2, \dots, K}$ and $\underline{\tilde{\mathbf p}}=(\tilde p_e)_{e \in {\cal E}_i, i=1, 2, \dots, K}$, which are obtained by repeating the components of $\hat{\mathbf p}$ and $\tilde{\mathbf p}$ across users so that they are dimensionally conformable with $\hat{\mathbf f}$ and $\tilde{\mathbf f}$.

Recall that, for each user $i$ and link $e=(u,v)\in\mathcal E_i$, $\Delta \hat q_e^i = \hat q_v^i - \hat q_u^i$ and $ \Delta \tilde q_e^i = \tilde q_v^i - \tilde q_u^i$.
Collect these into the vectors $\Delta \hat{\mathbf q}=(\Delta \hat q^i_e)_{e\in\mathcal E_i,i=1,\ldots,K}$ and $\Delta \tilde{\mathbf q}=(\Delta \tilde q^i_e)_{e\in\mathcal E_i,i=1,\ldots,K}$.

Recall that ${\bm \phi}(\mathbf f)=(\bm\phi^i(\mathbf f^i))_{i=1,\ldots,K}$. By Condition \ref{assumption_two}, finite equilibria satisfy $\hat{\mathbf f} > 0$ and $\tilde{\mathbf f} > 0$. From (\ref{equivalent_one}), we have
\begin{equation*}
\bm \phi(\hat{\mathbf f}) = \underline{\hat{\mathbf p}} - \Delta \hat{\mathbf q}=\mathbf M\begin{bmatrix}
    \hat{\mathbf{p}}\\
    \hat{\mathbf{q}}
\end{bmatrix}, \quad {\bm \phi}(\tilde{\mathbf f}) = \underline{\tilde{\mathbf p}} - \Delta \tilde{\mathbf q}=\mathbf M\begin{bmatrix}
    \tilde{\mathbf{p}}\\
    \tilde{\mathbf{q}}
\end{bmatrix}.
\end{equation*}
Since $(\hat{\mathbf f}, \hat{\mathbf p}, \hat{\mathbf q}) \ne (\tilde{\mathbf f}, \tilde{\mathbf p}, \tilde{\mathbf q})$, at least one component differs. If $(\hat{\mathbf p}, \hat{\mathbf q}) \ne (\tilde{\mathbf p}, \tilde{\mathbf q})$, then by Condition~\ref{assumption_four} the matrix $\mathbf M$ has full column rank, so the map $(\mathbf p,\mathbf q)\mapsto \underline{\mathbf p}-\Delta \mathbf q$ is injective and $
\bm\phi(\hat{\mathbf f}) = \underline{\hat{\mathbf p}} - \Delta \hat{\mathbf q}
\ne \underline{\tilde{\mathbf p}} - \Delta \tilde{\mathbf q}
= \bm\phi(\tilde{\mathbf f})$.
Hence $\hat{\mathbf f} \ne \tilde{\mathbf f}$. If instead $(\hat{\mathbf p}, \hat{\mathbf q}) = (\tilde{\mathbf p}, \tilde{\mathbf q})$, then the distinctness of the triples forces $\hat{\mathbf f} \ne \tilde{\mathbf f}$. In either case, $\hat{\mathbf f} \ne \tilde{\mathbf f}$.

By Condition \ref{assumption_three}, ${\bm \phi}$ is continuously differentiable and $\frac{1}{2}(\frac{\partial \bm \phi}{\partial \mathbf{f}}(\mathbf{f})+\frac{\partial \bm \phi}{\partial \mathbf{f}}(\mathbf{f})^{\top})$ is negative definite for all $\mathbf f\geq\mathbf 0$.
Since $\hat{\mathbf f} \ne \tilde{\mathbf f}$, applying Lemma \ref{negative_definite_result} yields
\begin{align}
    0 &> (\hat{\mathbf f} - \tilde{\mathbf f})^{\top}({\bm \phi}(\hat{\mathbf f})-{\bm \phi}(\tilde{\mathbf f})) \label{initial_equation} \\
    &=(\hat{\mathbf f} - \tilde{\mathbf f})^{\top}(\underline{\hat{\mathbf p}} - \Delta \hat{\mathbf q} - \underline{\tilde{\mathbf p}} + \Delta \tilde{\mathbf q}).
    \label{intermediate_equation}
\end{align}
From \eqref{initial_equation}, we must have ${\bm \phi}(\hat{\mathbf f}) \ne {\bm \phi}(\tilde{\mathbf f})$ (otherwise the left-hand side would be zero). So it follows that $(\hat{\mathbf p}, \hat{\mathbf q}) \ne (\tilde{\mathbf p}, \tilde{\mathbf q})$.

Since equilibria  $ (\hat{\mathbf f}, \hat{\mathbf p},\hat{\mathbf q}) $ and $ (\tilde{\mathbf f}, \tilde{\mathbf p},\tilde{\mathbf q})$ satisfy (\ref{equivalent_three}) and (\ref{equivalent_two}), we have for each $e\in\mathcal E$, $i=1,\ldots,K$ and $ u\in \bar{\cal V}_i$
\begin{align}
   \hat p_e(c_e-\hat y_e)=0, &\quad \tilde p_e(c_e-\tilde y_e)=0, \label{equ:jfiow}\\\hat{q}_u^i (\hat{f}^i_{u^{\leftarrow}} - \hat{f}^i_{u^{\rightarrow}}) = 0,
      &\quad \tilde{q}_u^i ( \tilde{f}^i_{u^{\leftarrow}} - \tilde{f}^i_{u^{\rightarrow}}) = 0.
\end{align}
Then
\begin{align*}
    \hat{\mathbf f}^{\top}\Delta \hat{\mathbf q} &= \sum_{i}\sum_{e=(u,v)\in {\cal E}_i}\hat{f}_e^i(\hat{q}_v^i - \hat{q}_u^i) \\ &= \sum_{i}\sum_{u \in {\bar{\cal V}}_i} \hat{q}_u^i(\hat{f}^i_{u^{\leftarrow}} - \hat{f}^i_{u^{\rightarrow}}) = 0.
\end{align*}
In the above first equation, recall the convention that $\hat q^i_{s_i} =\hat q^i_{d_i} = 0$. Similarly, $\tilde{\mathbf f}^{\top}\Delta \tilde{\mathbf q}= 0.$

Let $\mathbf c=(c_e)_{e\in\mathcal E}$,  $\hat{\mathbf y} =(\hat y_e)_{e\in\mathcal E}$ and $\tilde{\mathbf y} =(\tilde y_e)_{e\in\mathcal E}$. We represent \eqref{equ:jfiow} in a compact way as follows
\begin{equation*}
    \hat{\mathbf p}^{\top}(\mathbf{c} - \hat{\mathbf y}) = 0, \quad \tilde{\mathbf p}^{\top}(\mathbf{c} - \tilde{\mathbf y}) = 0.
\end{equation*}
Then $\hat{\mathbf f}^{\top}\underline{\hat{\mathbf p}} = \hat{\mathbf p}^{\top}\hat{\mathbf y}=\hat{\mathbf p}^{\top}\mathbf{c}$ and $ \tilde{\mathbf f}^{\top}\underline{\tilde{\mathbf p}} = \tilde{\mathbf p}^{\top}\tilde{\mathbf y}=\tilde{\mathbf p}^{\top}\mathbf c$. The right-hand side of (\ref{intermediate_equation}) is equivalent to
\begin{align}
   &\hat{\mathbf p}^{\top}\mathbf{c} - \hat{\mathbf f}^{\top}\underline{\tilde{\mathbf p}} + \hat{\mathbf f}^{\top}\Delta \tilde{\mathbf q} - \tilde{\mathbf f}^{\top}\underline{\hat{\mathbf p}} + \tilde{\mathbf f}^{\top}\Delta \hat{\mathbf q} + \tilde{\mathbf p}^{\top}\mathbf{c} \notag \\
    = &\hat{\mathbf p}^{\top}\mathbf{c} - \tilde{\mathbf p}^{\top}\hat{\mathbf y} + \hat{\mathbf f}^{\top}\Delta \tilde{\mathbf q} - \hat{\mathbf p}^{\top}\tilde{\mathbf y} + \tilde{\mathbf f}^{\top}\Delta \hat{\mathbf q} + \tilde{\mathbf p}^{\top}\mathbf{c}\notag\\
    = & \hat{\mathbf p}^{\top}(\mathbf{c} - \tilde{\mathbf y}) + \tilde{\mathbf p}^{\top}(\mathbf{c} - \hat{\mathbf y}) + \hat{\mathbf f}^{\top}\Delta \tilde{\mathbf q} + \tilde{\mathbf f}^{\top}\Delta \hat{\mathbf q}. \label{last_equation}
\end{align}
By \eqref{equivalent_three}, we have $\tilde{\mathbf y} \leq \mathbf{c}$ and $\hat{\mathbf y} \leq \mathbf{c}$. By \eqref{equivalent_two}, we have $\tilde{q}_u^i \geq 0 $, $\hat{q}_u^i \geq 0 $, $\tilde{f}^i_{u^{\leftarrow}} \geq \tilde{f}^i_{u^{\rightarrow}}$ and $\hat{f}^i_{u^{\leftarrow}} \geq \hat{f}^i_{u^{\rightarrow}}$ for all $i$ and $u\in {\bar{\cal V}}_i$.
Therefore $\hat{\mathbf f}^{\top}\Delta \tilde{\mathbf q} = \sum_{i}\sum_{u \in {\bar{\cal V}}_i} \tilde{q}_u^i(\hat{f}^i_{u^{\leftarrow}} - \hat{f}^i_{u^{\rightarrow}}) \geq 0$ and  $\tilde{\mathbf f}^{\top}\Delta \hat{\mathbf q} = \sum_{i}\sum_{u \in {\bar{\cal V}}_i} \hat{q}_u^i(\tilde{f}^i_{u^{\leftarrow}} - \tilde{f}^i_{u^{\rightarrow}})\geq 0.$ Together, these imply that the right-hand side of \eqref{last_equation} is nonnegative, contradicting \eqref{initial_equation}.

\section{Proof of Theorem~\ref{stability_equilibrium}}
\label{app:stability_equilibrium}

Let $(\mathbf{f}^{\star}, \mathbf{p}^{\star}, \mathbf{q}^{\star})$ denote the unique finite equilibrium. We establish its global asymptotic stability using Lyapunov’s stability theorems.
Define a scalar function $V$ as follows:
\begin{align*}
    V(\mathbf{f}, \mathbf{p}, \mathbf{q}) &= \sum_i\sum_{e\in {\cal E}_i}\int_{f_e^{i\star}}^{f_e^i}\frac{x-f_e^{i\star}}{\kappa_e^i(x)}dx + \frac{1}{2}\sum_{e}\frac{(p_e - p_e^{\star})^2}{\varepsilon_e} \\
    &\quad + \frac{1}{2}\sum_i\sum_{u \in {\bar{\cal V}_i}}\frac{(q_u^i-q_u^{i\star})^2}{\gamma_u^i}.
\end{align*}
We verify that $V$ is a Lyapunov function.
First, since $\kappa_e^i(\mathbf f^i)=\kappa_e^i(f_e^i)>0$ for all $i$, $e \in \mathcal E_i$, and $f_e^i \geq 0$, the integral $
\int_{f_e^{i\star}}^{f_e^i} \frac{x - f_e^{i\star}}{\kappa_e^i(x)}\,dx$
is strictly positive whenever $f_e^i \ne f_e^{i\star}$. Moreover, since $\varepsilon_e>0$ and $\gamma_u^i>0$, the second and third terms are strictly positive when $\mathbf p\ne\mathbf p^{\star}$ and $\mathbf q\ne\mathbf q^{\star}$, respectively. Therefore $V(\mathbf f, \mathbf p, \mathbf q) > 0$ for all $(\mathbf f, \mathbf p, \mathbf q) \ne (\mathbf f^{\star}, \mathbf p^{\star}, \mathbf q^{\star})$, and $V(\mathbf f^{\star}, \mathbf p^{\star}, \mathbf q^{\star}) = 0$. Hence, $V$ is positive definite.
Second, $V$ is radially unbounded: as $\|(\mathbf f, \mathbf p, \mathbf q)\|_2 \to \infty$, at least one of $\mathbf f$, $\mathbf p$, or $\mathbf q$ diverges, causing the corresponding term in $V$ to tend to infinity. Thus, $V(\mathbf f, \mathbf p, \mathbf q) \to \infty$, as required.

Next, we compute the time derivative of $V(\mathbf{f}(t), \mathbf{p}(t), \mathbf{q}(t))$ along trajectories of the system \eqref{fluid_model_one}--\eqref{fluid_model_three}, denoted $\dot{V}(\mathbf{f}, \mathbf{p}, \mathbf{q})$, and show that $\dot{V}(\mathbf{f}, \mathbf{p}, \mathbf{q}) < 0$ for all $(\mathbf{f}, \mathbf{p}, \mathbf{q})\ne (\mathbf{f}^{\star}, \mathbf{p}^{\star}, \mathbf{q}^{\star})$.
\begin{align}
    \dot{V}(\mathbf{f}, \mathbf{p}, \mathbf{q})
  &  = \sum_i\sum_{e\in {\cal E}_i}\frac{f_e^i-f_e^{i\star}}{\kappa_e^i(f_e^i)} \dot{f}_e^i+ \sum_{e}\frac{p_e - p_e^{\star}}{\varepsilon_e}\dot{p}_e \nonumber\\
  & \quad + \sum_i\sum_{u \in {\bar{\cal V}_i}}\frac{q_u^i-q_u^{i\star}}{\gamma_u^i}\dot{q}_u^i \nonumber\\
    &= \sum_i\sum_{e\in {\cal E}_i}(f_e^i-f_e^{i\star})\left[\phi_e^i(\mathbf{f}^i)+\Delta q_{e}^i-p_e \right]_{f_e^i}^+\nonumber \\
    & \quad +\sum_{e}(p_e - p_e^{\star})\left[y_e - c_e\right]_{p_e}^+ \nonumber\\
    & \quad + \sum_i\sum_{u \in {\bar{\cal V}_i}}(q_u^i-q_u^{i\star})\left[ f^i_{u^{\rightarrow}} - f^i_{u^{\leftarrow}} \right]_{q_u^i}^+\nonumber \\
    &\leq \sum_i\sum_{e\in {\cal E}_i}(f_e^i-f_e^{i\star})\big(\phi_e^i(\mathbf{f}^i)+\Delta q_{e}^i-p_e \big) \nonumber \\
    &\quad + \sum_{e}(p_e - p_e^{\star})(y_e - c_e) \nonumber \\
    &\quad + \sum_i\sum_{u \in {\bar{\cal V}_i}}(q_u^i-q_u^{i\star})( f^i_{u^{\rightarrow}} - f^i_{u^{\leftarrow}} ).\nonumber
\end{align}
The last inequality holds term-wise due to the projection in the dynamics. Specifically, for the first term, if $ f_e^i > 0 $, then
\[
  \left[\phi_e^i(\mathbf{f}^i)+\Delta q_{e}^i-p_e \right]_{f_e^i}^+
  = \phi_e^i(\mathbf{f}^i)+\Delta q_{e}^i-p_e.
\]
If $f_e^i=0$, then
\[
  \left[\phi_e^i(\mathbf{f}^i)+\Delta q_{e}^i-p_e\right]_{f_e^i}^+
  = \max\{0, \phi_e^i(\mathbf{f}^i)+\Delta q_{e}^i-p_e\} \ge 0,
\]
while $ f_e^i - f_e^{i\star} = -f_e^{i\star} < 0 $, so
\[
  (f_e^i-f_e^{i\star})\left[\phi_e^i(\mathbf{f}^i)+\Delta q_{e}^i-p_e \right]_{f_e^i}^+
  \leq (f_e^i-f_e^{i\star})(\phi_e^i(\mathbf{f}^i)+\Delta q_{e}^i-p_e).
\]
Similarly, for the second term, if $ p_e = 0 $, then $ [y_e - c_e]_{p_e}^+ \ge 0 $ and $ p_e - p_e^{\star} \le 0 $, so the product is bounded above by the unprojected version.
For third terms, if $ q_u^i = 0 $, then $ [f^i_{u^{\rightarrow}} - f^i_{u^{\leftarrow}}]_{q_u^i}^+ \ge 0 $ and $ q_u^i - q_u^{i\star} \le 0 $, so the product is also bounded above by the unprojected version.

When $\mathbf f\ne \mathbf f^{\star}$, for the first term, we have
\begin{align}
    &\sum_i\sum_{e\in {\cal E}_i}(f_e^i-f_e^{i\star})\big(\phi_e^i(\mathbf{f}^i) + \Delta q_{e}^i-p_e \big)\nonumber\\
    &=(\mathbf{f} - \mathbf{f}^{\star})^{\top}\big({\bm \phi}(\mathbf{f})+\Delta \mathbf q -\mathbf{\underline{p}}\big) \nonumber\\
    &= (\mathbf{f} - \mathbf{f}^{\star})^{\top}\big({\bm \phi}(\mathbf{f})-{\bm \phi}(\mathbf{f}^{\star})\big) \nonumber\\
    &\quad  - (\mathbf{f} - \mathbf{f}^{\star})^{\top}(\mathbf{\underline{p}} - \Delta \mathbf q - \mathbf{\underline{p}}^{\star} + \Delta \mathbf q^{\star}) \nonumber \\
    &<  - (\mathbf{f} - \mathbf{f}^{\star})^{\top}(\mathbf{\underline{p}} - \Delta \mathbf q - \mathbf{\underline{p}}^{\star} + \Delta \mathbf q^{\star}). \label{Lyapunov_equation_three}
\end{align}
The second equality holds as ${\bm \phi}(\mathbf{f}^{\star})=\mathbf{\underline{p}}^{\star} - \Delta \mathbf q^{\star}$. The last inequality holds by Condition \ref{assumption_three} and Lemma \ref{negative_definite_result}.

For the second term,
\begin{align}
\sum_{e}(p_e - p_e^{\star})(y_e - c_e) &= (\mathbf{p} - \mathbf{p}^{\star})^{\top}(\mathbf{y} - \mathbf{c}) \nonumber\\
&= (\mathbf{p} - \mathbf{p}^{\star})^{\top}(\mathbf{y}^{\star} - \mathbf{c} + \mathbf{y} - \mathbf{y}^{\star}) \nonumber\\
    &\leq (\mathbf{p} - \mathbf{p}^{\star})^{\top}(\mathbf{y} - \mathbf{y}^{\star}) \nonumber\\
   &= (\mathbf{f} - \mathbf{f}^{\star})^{\top}(\mathbf{\underline{p}} - \mathbf{\underline{p}}^{\star}) \label{Lyapunov_equation_four}
\end{align}
where the inequality holds because $\mathbf{y}^{\star}\leq \mathbf c$, and the last equality follows from the definition of $\mathbf{\underline{p}}$ and $\mathbf{\underline{p}}^{\star}$.

For the third term, we have
\begin{align}
    &\sum_i\sum_{u \in {\bar{\cal V}_i}}(q_u^i-q_u^{i\star})( f^i_{u^{\rightarrow}} - f^i_{u^{\leftarrow}}) \notag \\
    &= -\sum_{i}\sum_{e=(u,v)\in {\cal E}_i}f_e^i(q_v^i - q_u^i) + \sum_{i}\sum_{e=(u,v)\in {\cal E}_i}f_e^i(q_v^{i\star} - q_u^{i\star}) \notag \\
    &= -\mathbf{f}^{\top} \Delta\mathbf{q} + \mathbf{f}^{\top} \Delta\mathbf{q^{\star}}  \label{Lyapunov_equation_five}
\end{align}
Combine (\ref{Lyapunov_equation_three})-(\ref{Lyapunov_equation_five}) and the fact that $ \mathbf{f}^{\star \top}\Delta \mathbf{q}^{\star} = 0$ (see the proof of Theorem \ref{uniqueness_equilibrium}), we obtain for all $(\mathbf{f}, \mathbf{p}, \mathbf{q})\ne (\mathbf{f}^{\star}, \mathbf{p}^{\star}, \mathbf{q}^{\star})$,
\begin{align*}
    \dot{V}(\mathbf{f}, \mathbf{p}, \mathbf{q}) &< -\mathbf{f}^{\star\top}\Delta \mathbf{q} = -\sum_i\sum_{u \in {\bar{\cal V}_i}}q_u^i(f^{i\star}_{u^{\leftarrow}} - f^{i\star}_{u^{\rightarrow}}) \leq 0,
\end{align*}
where the last inequality holds because $q_u^i \geq 0$ and $f^{i\star}_{u^{\leftarrow}} - f^{i\star}_{u^{\rightarrow}} \geq 0$. This completes the proof.

\section{Proof of Theorem~\ref{theorem:converge}}
\label{sec:connecting}
Consider $\kappa_e^i$, $\phi_e^i$, $\gamma_u^i$, and $\epsilon_e$ as defined in \eqref{definition_one}–\eqref{definition_three}. Since $\gamma>0$, we have $\kappa_e^i(\mathbf f^i)>0$ for all $i$ and $e\in\mathcal E_i$, $\gamma_u^i>0$ for all $i$ and $u\in\bar{\mathcal V}_i$, and $\epsilon_e>0$ for all $e\in\mathcal E$. Moreover, since each $U_i$ is increasing and strictly concave, we have $\phi_e^i(\mathbf f^i)\ge 0$ for all $\mathbf f^i\ge \mathbf 0$. In particular, as $f_e^i\rightarrow 0$, $\phi_e^i(\mathbf f^i)\rightarrow\infty$ (typical in NUM, e.g., $U_i=\log$). Hence the basic conditions and Condition \ref{assumption_two} are satisfied.
In the remainder of the proof, we show that $\phi_e^i(\mathbf f^i)$ satisfies Condition~\ref{assumption_one} and \ref{assumption_three}.

Fix any finite $(\mathbf p,\mathbf q)\in\mathcal D$ and a user $i$. We first show that there exists an $\mathbf{f}^i > \mathbf{0}$ satisfying (\ref{equivalent_one}), i.e., $\phi_e^i(\mathbf{f}^i) = p_e - \Delta q_{e}^i$. To be specific,
\begin{align}
    \begin{cases}
U_i'(f^i_{d_i^{\leftarrow}}) + \lambda U_i'(f_e^i) = p_e - \Delta q_{e}^i, & \text{if $ e \in {\cal I}_i(d_i) $};\\
        \lambda U_i'(f_e^i) = p_e - \Delta q_{e}^i, & \text{otherwise};
    \end{cases}
   \label{existence_f}
\end{align}

Since $U_i$ is differentiable, strictly concave, and increasing on $(0,\infty)$, its derivative $U_i'$ is positive and strictly decreasing on $(0,\infty)$. Hence $U_i'$ is injective, so its inverse $(U_i')^{-1}$ exists on its image and is strictly decreasing. Therefore, for $e \notin {\cal I}_i(d_i)$, there is a unique solution
\begin{equation}\label{equ:ofwij}
    f_e^i = (U_i')^{-1}(\frac{p_e - \Delta q_{e}^{i}}{\lambda}).
\end{equation}

For $ e \in {\cal I}_i(d_i) $, we introduce a scalar $\alpha\geq0$ to represent the common term and let
\begin{equation}\label{equ:incoming}
 \lambda U_i'(f_e^i) = p_e - \Delta q_{e}^i -\alpha.
\end{equation}
For any $\alpha\in [0,\min_{e\in\mathcal I_i(d_i)} \{p_e - \Delta q_{e}^{i}\})$, the right-hand side of \eqref{equ:incoming} is positive, and thus there is a unique positive solution
\begin{equation}\label{equ:alpha}
f_e^i(\alpha) = (U_i')^{-1}(\frac{p_e - \Delta q_{e}^{i}-\alpha}{\lambda}).
\end{equation}
Let $f^i_{d_i^{\leftarrow}}(\alpha)=\sum_{e\in\mathcal I_i(d_i)}f_e^i(\alpha)$. Define the scalar map
\begin{equation}\label{equ:psi}
\psi(\alpha)=U_i'(f^i_{d_i^{\leftarrow}}(\alpha)).
\end{equation}
Since $(U_i')^{-1}$ is strictly decreasing, $f_e^i(\alpha)$ is strictly increasing in $\alpha$, and so is $f^i_{d_i^{\leftarrow}}(\alpha)$. Moreover, $U_i'$ is strictly decreasing, so $\psi(\alpha)$ is strictly decreasing in $\alpha$. Continuity of $\psi$ follows from continuity of $U_i'$ and $(U_i')^{-1}$.

When $\alpha=0$, $\psi(0)>0$. As $\alpha\rightarrow \min_{e\in\mathcal I_i(d_i)} \{p_e - \Delta q_{e}^{i}\}$, at least one $p_e - \Delta q_{e}^{i}-\alpha\rightarrow 0$, hence $f_e^i(\alpha)\rightarrow \infty$, so $f^i_{d_i^{\leftarrow}}(\alpha)\rightarrow\infty$, and therefore $\psi(\alpha)\rightarrow 0$. Consider $\varphi(\alpha)=\alpha-\psi(\alpha)$ on $[0,\min_{e\in\mathcal I_i(d_i)} \{p_e - \Delta q_{e}^{i}\})$. Then $\varphi(\alpha)$ is continuous, strictly increasing, with $\varphi(0)=0-\psi(0)<0$ and $\lim_{\alpha\rightarrow\min_{e\in\mathcal I_i(d_i)} \{p_e - \Delta q_{e}^{i}\}} \varphi(\alpha)=\min_{e\in\mathcal I_i(d_i)} \{p_e - \Delta q_{e}^{i}\}-0>0$. By the intermediate value theorem, there exists a unique $\alpha^{\star}$ such that $\varphi(\alpha^{\star})=0$, i.e., $\alpha^{\star}=\psi(\alpha^{\star})$.
With this $\alpha^{\star}$, define $f_e^i$ as in \eqref{equ:alpha} for $ e \in {\cal I}_i(d_i) $. Then $\mathbf f^i$ satisfies \eqref{existence_f}.

To summarize, give $(\mathbf p,\mathbf q)\in\mathcal D$, there exists a unique $\mathbf{f}^i>\mathbf 0$ satisfying (\ref{existence_f}). Denote this solution by $\mathbf{f}^i(\mathbf p,\mathbf q)=(f_e^i(\mathbf p,\mathbf q))_{e\in\mathcal E_i}$. For $e=(u,v)\notin\mathcal I_i(d_i)$, by \eqref{equ:ofwij} and the fact that $\lim_{x\rightarrow \infty} U_i'(x)=0$ and $(U_i')^{-1}$ is strictly decreasing, $f_e^i(\mathbf p,\mathbf q)$ is continuous and decreasing in $p_e$, with $\lim_{p_e\rightarrow \infty}f_e^i(\mathbf p,\mathbf q)=0$. Moreover, as $\Delta q_e^i=q_v^i-q_u^i$, $f_e^i(\mathbf p,\mathbf q)$ is continuous and decreasing in $q_u^i$ and increasing in $q_v^i$.

For $e=(u,v)\in\mathcal I_i(d_i)$, let $a_e=p_e-\Delta q_e^i=p_e-q_v^i+q_u^i$ and $\mathbf a=(a_e)_{e\in\mathcal I_i(d_i)}$. Write $f_e^i(\alpha)=f_e^i(\alpha;a_e)$ and $\psi(\alpha)=\psi(\alpha;\mathbf a)$ as defined in \eqref{equ:alpha} and \eqref{equ:psi}. We first show the monotonicity of $\psi(\alpha;\mathbf a)$ in $a_e$. Fix $\alpha$ and for any $\delta>0$ we have $f_e^i(\alpha;a_e+\delta)<f_e^i(\alpha;a_e)$.
Hence $f^i_{d_i^{\leftarrow}}(\alpha;\mathbf a+\delta \mathbf e_e) <f^i_{d_i^{\leftarrow}}(\alpha;\mathbf a)$, where $\mathbf e_e$ is the unit vector in coordinate $e$. Then
\begin{equation}\label{equ:star}
    \psi(\alpha;\mathbf a+\delta \mathbf e_e) > \psi(\alpha;\mathbf a).
\end{equation}
Next, we discuss the fixed point of $\alpha=\psi(\alpha;\mathbf a)$. Let $\alpha^{\star}$ solve $\alpha^{\star}=\psi(\alpha^{\star};\mathbf a)$ and let $\hat{\alpha}^{\star}$ solve $\hat{\alpha}^{\star}=\psi(\hat{\alpha}^{\star};\mathbf a+\delta \mathbf e_e)$.
\begin{align*}
    \hat{\alpha}^{\star}-\alpha^{\star} &= \psi(\hat{\alpha}^{\star};\mathbf a+\delta \mathbf e_e)-\psi(\alpha^{\star};\mathbf a)\\
    & > \psi(\hat{\alpha}^{\star};\mathbf a)-\psi(\alpha^{\star};\mathbf a),
\end{align*}
where the inequality holds by \eqref{equ:star}. If $\hat{\alpha}^{\star}\leq\alpha^{\star}$, since $\psi(\alpha)$ is strictly decreasing, then $\psi(\hat{\alpha}^{\star};\mathbf a)-\psi(\alpha^{\star};\mathbf a)\geq 0$. On the other hand, it follows that $0\geq \hat{\alpha}^{\star}-\alpha^{\star}> \psi(\hat{\alpha}^{\star};\mathbf a)-\psi(\alpha^{\star};\mathbf a)$. This leads to a contradiction, thus we conclude that $\hat{\alpha}^{\star}>\alpha^{\star}$ and $\psi(\hat{\alpha}^{\star};\mathbf a+\delta \mathbf e_e)>\psi(\alpha^{\star};\mathbf a)$. This implies that
\begin{align*}
&f_e^i(\hat{\alpha}^{\star};a_e+\delta)+\sum_{e'\in\mathcal I_i(d_i)\setminus\{e\}}f_{e'}^i(\hat{\alpha}^{\star};a_{e'})\\
&=f^i_{d_i^{\leftarrow}}(\hat{\alpha}^{\star};\mathbf a+\delta \mathbf e_e) \\
& <f^i_{d_i^{\leftarrow}}(\alpha^{\star};\mathbf a)\\
&= f_e^i(\alpha^{\star};a_e)+\sum_{e'\in\mathcal I_i(d_i)\setminus\{e\}}f_{e'}^i(\alpha^{\star};a_{e'}).
\end{align*}
Furthermore, since $f_{e'}^i(\hat{\alpha}^{\star};a_{e'})>f_{e'}^i(\alpha^{\star};a_{e'})$ for $e'\in\mathcal I_i(d_i)\setminus\{e\}$, we have $f_e^i(\hat{\alpha}^{\star};a_e+\delta)<  f_e^i(\alpha^{\star};a_e)$. Because $a_e=p_e-q_v^i+q_u^i$, this indicates that $f_e^i(\mathbf p,\mathbf q)$ is decreasing in $p_e, q_u^i$ and increasing in $q_v^i$.
It also indicates that $a_e+\delta-\hat{\alpha}^{\star}>a_e-\alpha^{\star}$. Since each increment $\delta$ in $a_e$ increases $a_e-\alpha^{\star}$ by more than $\delta-(\hat{\alpha}^{\star}-\alpha^{\star})>0$, then $a_e-\alpha^{\star}(\mathbf a)$ grows without bound. Therefore, $\lim_{p_e \to \infty}f_e^i(\mathbf{p}, \mathbf{q}) = 0$.

Finally, we show that the symmetric part $\frac{1}{2}[\frac{\partial{\bm \phi}^i(\mathbf{f}^i)}{\partial \mathbf{f}^i} + (\frac{\partial{\bm \phi}^i(\mathbf{f}^i)}{\partial \mathbf{f}^i})^{\top}]$ is negative definite. By the definition of ${\bm \phi}^i(\mathbf{f}^i)$, its Jacobian $J:=\frac{\partial{\bm \phi}^i(\mathbf{f}^i)}{\partial \mathbf{f}^i} \in\mathbb R^{|{\cal E}_i|\times |{\cal E}_i|}$ has entries
\begin{align}
    J_{jk} =
    \begin{cases}
        T + \lambda U''_i(f_{e_j}^i), & \text{if $ e_j \in {\cal I}_i(d_i) $ and $j = k$},\\
        T, & \text{if $ e_j, e_k \in {\cal I}_i(d_i) $ and $j \ne k$},\\
        \lambda U''_i(f_{e_j}^i), & \text{if $ e_j \notin {\cal I}_i(d_i) $ and $j = k$},\\
        0, & \text{otherwise},\\
    \end{cases}
    \notag
\end{align}
where $T = U''_i(x_i)$ and $x_i=f_{d_i^{\leftarrow}}^i$. We get that $J$ is symmetric. Define $\bm \Lambda = \diag\{U''_i(f_e^i)\}_{e\in\mathcal E_i}$. Let $\mathbf Z$ be the matrix with $z_{jk}=1$ if $e_j, e_k \in {\cal I}_i(d_i) $ and $z_{jk}=0$ otherwise. Then $$J = T\mathbf{Z} + \lambda{\bm \Lambda}.$$
It can be verified that $U''_i(f_e^i) < 0$ for all $e\in\mathcal E_i$, $T < 0$, and $\mathbf{Z}$ is positive semidefinite. Hence $J$ is negative definite, and so is its symmetric part.

\section{Proof of Theorem~\ref{existence_utility_function}}
\label{app:existence_utility_function}
We first prove the necessity. Suppose there exists  utility functions $U_i, i=1,\ldots,K$ such that the equilibrium of the ODE model is the optimal primal-dual solution of the NUM-NC problem. For the KKT conditions and the equilibrium conditions to match, we must have for each $i$ and $e\in\mathcal E_i$
\begin{equation}
\label{existence_utility}
    \frac{\partial U_i(x_i)}{\partial f_e^i} + \lambda U'_i(f_e^i) = \phi_e^i(\mathbf{f}^i), \quad \forall f_e^i \geq 0.
\end{equation}
If $U_i$ is twice continuously differentiable, then its Hessian is symmetric. This implies
\begin{equation*}
   \frac{\partial \phi_{e}^i(\mathbf f^i)}{\partial f_{e'}^i}= \frac{\partial^2 U_i(x_i)}{\partial f_e^i\partial f_{e'}^i}=  \frac{\partial^2 U_i(x_i)}{\partial f_{e'}^i\partial f_e^i}=\frac{\partial \phi_{e'}^i(\mathbf f^i)}{\partial f_e^i}.
\end{equation*}
Therefore, the Jacobian matrix $\frac{\partial \bm\phi^i(\mathbf f^i)}{\partial \mathbf f^i}$ is symmetric.

Next we prove the sufficiency. Suppose for each $i$, the vector field $\bm\phi^i(\mathbf f^i)$ is continuously differentiable and its Jacobian is symmetric for $\mathbf f^i\geq \mathbf 0$. Then by the Poincar\'{e} Lemma, there exists a scalar function $\bar U_i(\mathbf f_i)$ such that $\bm\phi^i(\mathbf f^i)=\nabla_{\mathbf f_i} \bar U_i(\mathbf f_i)$. Consider the NUM-NC problem
\begin{equation*}
    \max_{\mathbf f\geq\mathbf 0} \sum_i\bar U_i(\mathbf f_i), \text{  s.t. } \sum_i f_e^i\leq c_e, \quad f_{u^{\rightarrow}}^i\leq f_{u^{\leftarrow}}^i.
\end{equation*}
The ODE model solves the NUM-NC.

\section{Simulation Results for Convergence Verification}
\label{app:convergence-verification}
\begin{figure}[htbp]
    \centering
    \resizebox{0.58\linewidth}{!}{
      \begin{tikzpicture}[
        font=\footnotesize,
        mid/.style={draw, circle, fill=gray!20, inner sep=1pt, minimum size=3mm},
        flow1/.style={very thick, red, ->, rounded corners},
        flow2/.style={very thick, blue, ->, rounded corners},
        ]

        \node[mid] (4) at (0,0) {4};
        \node[mid] (5) at (2.5,0) {5};
        \node[mid] (0) at (-1.6, 0.8) {0};
        \node[mid] (1) at (-1.6, -0.8) {1};
        \node[mid] (2) at (4.1, 0.8) {2};
        \node[mid] (3) at (4.1, -0.8) {3};

        \draw[-] (0) -- (4) node[pos=0.6, xshift=-20pt, yshift=-1pt] {$100$ Mbps};
        \draw[-] (1) -- (4) node[pos=0.6, xshift=-20pt, yshift=1pt] {$100$ Mbps};
        \draw[-] (4) -- (5) node[pos=0.5, yshift=6pt] {$100$ Mbps};
        \draw[-] (5) -- (2) node[pos=0.5, xshift=14pt, yshift=-5pt] {$70$ Mbps};
        \draw[-] (5) -- (3) node[pos=0.5, xshift=14pt, yshift=3pt] {$30$ Mbps};

        \draw[flow1] (0) to[out=0, in=160] ($(4)+(0,0.28)$) to[out=20, in=160] ($(5)+(0,0.28)$) to[out=20, in=180] (2);
        \draw[flow2] (1) to[out=0, in=200] ($(4)+(0,-0.28)$) to[out=-20, in=200] ($(5)+(0,-0.28)$) to[out=-20, in=180] (3);

        \node[anchor=north, fill=white, draw=black, rounded corners=2pt, inner sep=2pt] at (1.25, -1.0) {
          \begin{tikzpicture}[baseline=(current bounding box.center)]
            \draw[flow1] (0,0) -- +(0.6,0);
            \node[right=2pt] at (0.6,0) {\footnotesize Flow 1: 0 $\to$ 2};
            \draw[flow2] (0,-0.4) -- +(0.6,0);
            \node[right=2pt] at (0.6,-0.4) {\footnotesize Flow 2: 1 $\to$ 3};
          \end{tikzpicture}
        };
      \end{tikzpicture}
    }
    \caption{Network topology with 2 flows. The link labels denote the bandwidth. The propagation delay of each link is $1$ ms.}
    \label{fig:convergence_exp}
\end{figure}
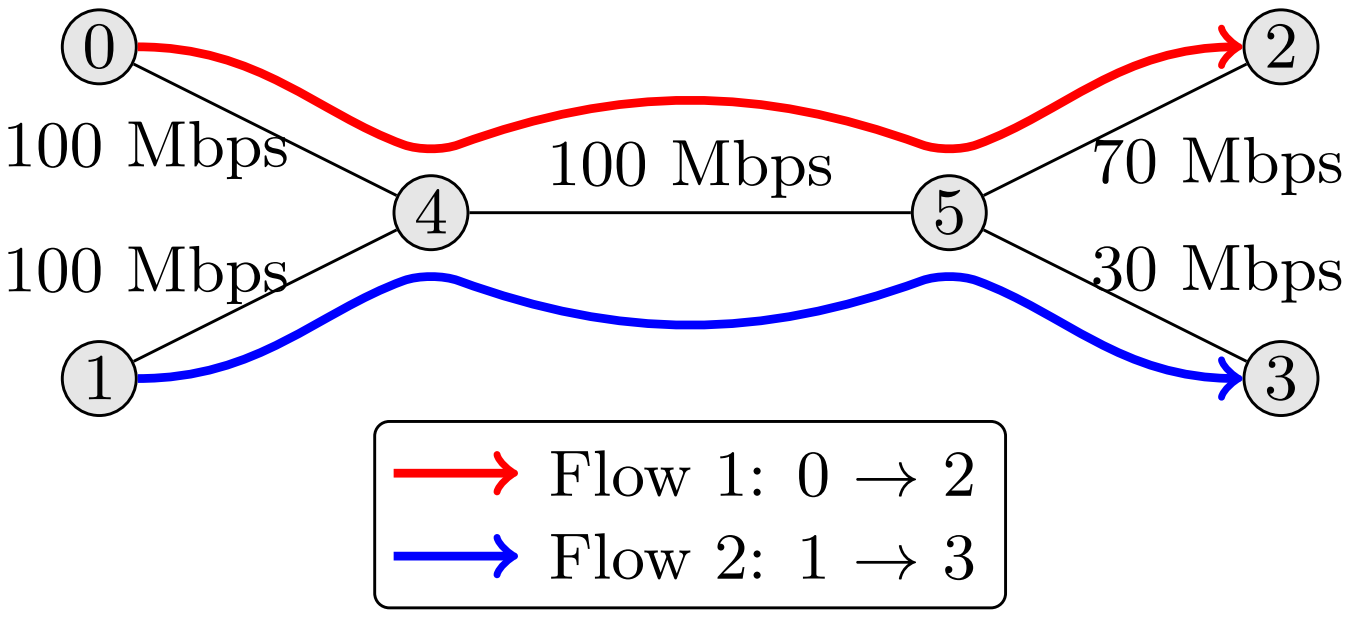

In this section, we conduct additional simulations on the dumbbell topology in Fig.~\ref{fig:convergence_exp} to examine the rate trajectories produced by the CNCP flow control scheme and to verify their convergence to the theoretically predicted equilibrium.

The network contains two flows: one from node 0 to node 2 and the other from node 1 to node 3. Both flows share the bottleneck link from node 4 to node 5. Hence, the key task of the flow control algorithm is to determine how the capacity of link $4 \rightarrow 5$ is allocated between the two flows. According to the theoretical analysis, the equilibrium allocation is $70$ Mbps for flow 1 and $30$ Mbps for flow 2.

\begin{figure}[htbp]
    \centering
    \includegraphics[width=0.56\linewidth]{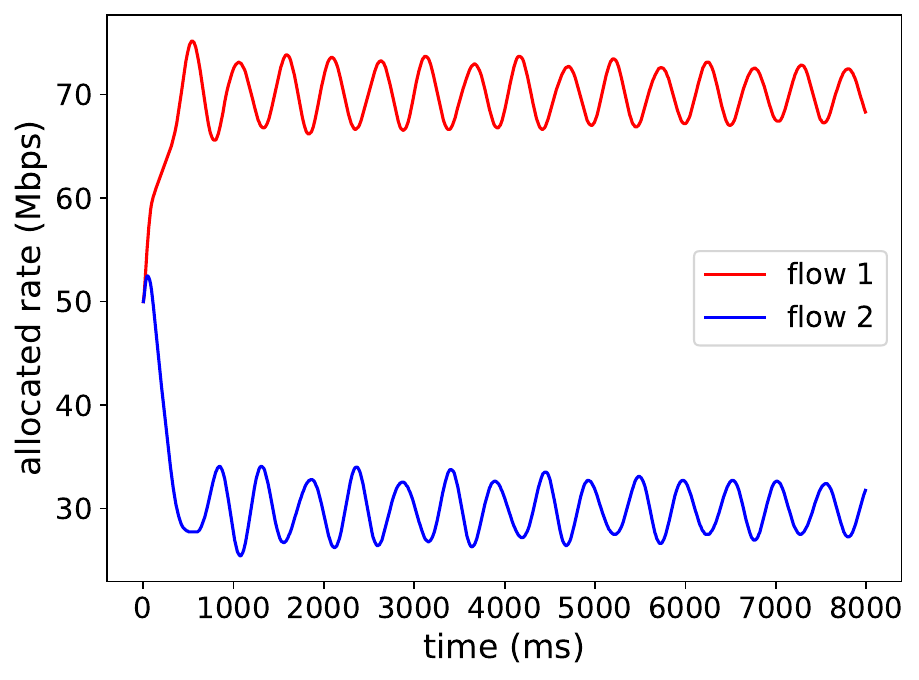}
    \caption{Allocated rate for flow 1 and 2 at node 4.}
    \label{fig:allocated_rate}
\end{figure}

In the simulation, the two flows start transmission simultaneously. We record the rates assigned by \ourcp{} for  flows 1 and 2 at node 4. The resulting rate trajectories are shown in Fig.~\ref{fig:allocated_rate}.
The rates allocated to flows 1 and 2 on the shared link $4 \rightarrow 5$ converge to approximately $70$ Mbps and $30$ Mbps, respectively. Accordingly, the end-to-end throughputs of the two flows also converge to these values. These simulation results match the theoretically derived equilibrium and thus provide empirical support for the convergence of the proposed flow control scheme.

\section{Discussion of the Choice of \texorpdfstring{$\lambda$}{lambda}}
\label{app:lambda}

$\lambda$ is the hyperparameter in the following general NUM problem
\begin{align*}
  \max_{\mathbf{f}} \quad & \sum_{i} \Big(U_i(x_i) + \lambda \sum_{e \in {\cal E}_i}U_i(f_e^i)\Big)
                            \tag{NUM-NC}\\
\textrm{s.t.} \quad & \eqref{capcity_constraint},\ \eqref{positive_constraint},\ \text{and }\eqref{flow_constraint}.
\end{align*}
It controls the trade-off between maximizing the effective utility (through $\sum_{i}U_i(x_i)$) and promoting link-rate allocation/resource utilization (through $\sum_{i}\sum_{e \in {\cal E}_i}U_i(f_e^i)$). Intuitively, the first term prioritizes end-to-end delivered service, while the $\lambda$-weighted term incentivizes exploiting transmission opportunities on the links used by each flow, aligning with the notion of non-conserved flows.

First, for any $\lambda>0$, the objective becomes strictly concave under the assumption that each $U_i$ is strictly concave. Hence, (NUM-NC) admits a unique global optimum, which is important for stability and for consistent outcomes of distributed optimization.

Second, a larger $\lambda$ places more weight on the link-level utilities, which drives the optimizer toward higher link rates. This improves resource utilization, but at the expense of potentially deviating from the solution that would be optimal if only the effective utilities were considered.

A simple heuristic for choosing $\lambda$ is to keep the two objective components on the same order. Since $\sum_{e \in {\cal E}_i}U_i(f_e^i)$ typically scales with the number of usable link of user $i$, a reasonable default is
\begin{equation*}
    \lambda \approx \frac{1}{L_{avg}},
\end{equation*}
where $L_{avg}$ is the average $|{\cal E}_i|$ (e.g., average number of usable links per user). If hop counts vary widely, a more conservative choice is
\begin{equation*}
    \lambda \approx \frac{1}{L_{max}},
\end{equation*}
to avoid the link-level term dominating for long paths.

Operationally, if links are often underutilized, a larger $\lambda$ is preferred to more aggressively exploit non-conserved transmission. If fairness and effective utility optimality are priorities, a smaller $\lambda$ is preferable.

\begin{figure}[htbp]
    \centering
    \subfigure[$\lambda$=0.03]{
        \includegraphics[width=0.46\linewidth]{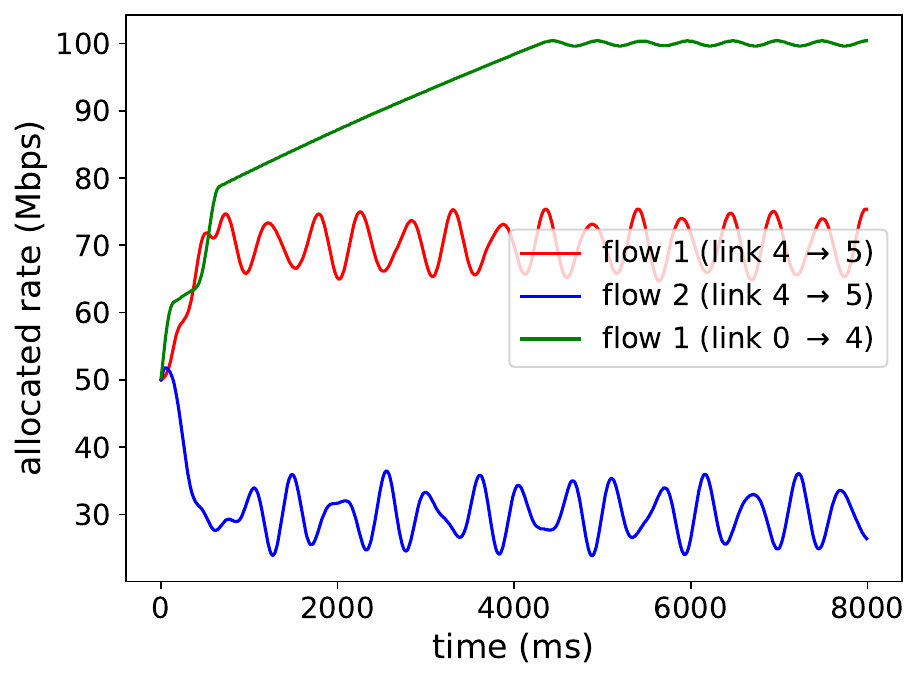}
        \label{fig:sub1}
    }\hfill
    \subfigure[$\lambda$=0.3]{
        \includegraphics[width=0.46\linewidth]{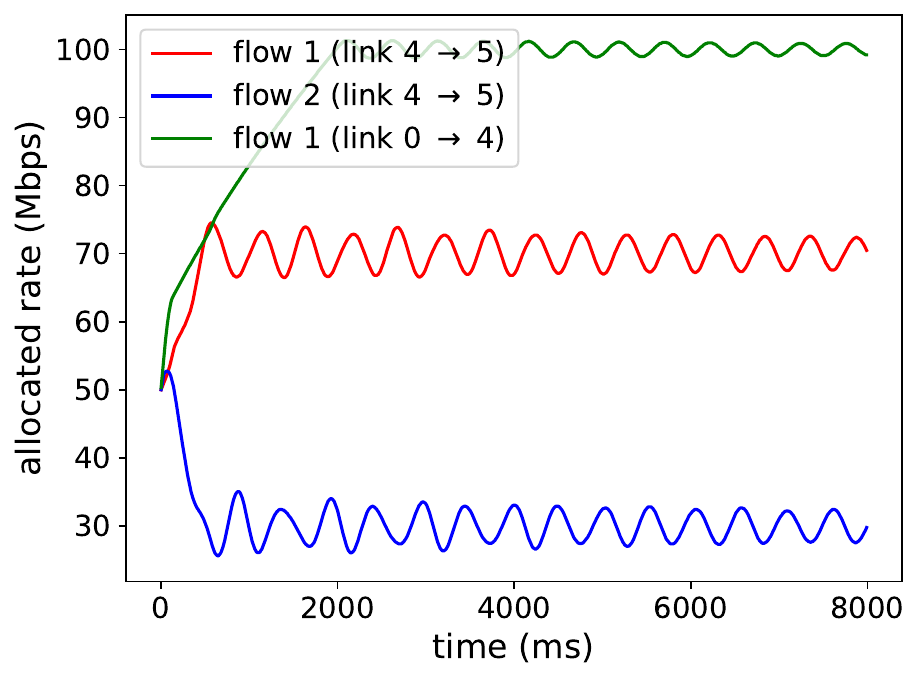}
        \label{fig:sub2}
    }\par\smallskip
    \subfigure[$\lambda$=3]{
        \includegraphics[width=0.46\linewidth]{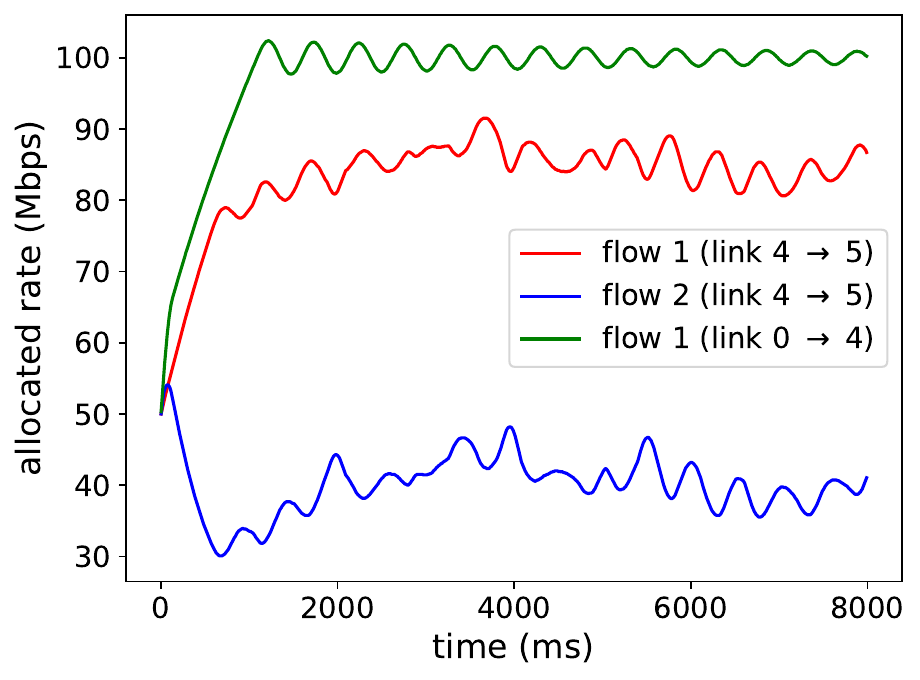}
        \label{fig:sub3}
    }
    \caption{Rate-control trajectories under different values of $\lambda$.}
    \label{fig:convergence_comparison}
\end{figure}

To illustrate the impact of $\lambda$, we run simulations on the topology shown in Fig. \ref{fig:convergence_exp}. There are two users: one with source-destination pair $0\rightarrow 2$, and other with $1 \rightarrow 3$. Fig. \ref{fig:convergence_comparison} presents the rate-control trajectories under the refined scheme for different values of $\lambda$. In this setting, $\lambda = 0.3$ provides a good trade-off, enabling fast convergence to the optimal solution. When $\lambda$ is too large (e.g., $\lambda = 3$), the rate-control iterations fail to converge to the optimum. Conversely, when $\lambda$ is too small (e.g., $\lambda = 0.03$), convergence is slow, as illustrated by the sluggish convergence of flow 1 on link $0 \rightarrow 4$.

\section{Performance Evaluation for Varying File Sizes}
\label{app:file-sizes}

We have run additional simulations to compare CNCP against the benchmark algorithms under varying file sizes and in the presence of link failures.

\begin{figure}[htbp]
\centering
\begin{tikzpicture}
      \pgfplotsset{
        every axis legend/.append style={
          font=\footnotesize,
          at={(0.45,1.03)},
          anchor=south,
          draw=none,
          mark options={solid},
        },
      }
      \begin{axis}[font=\footnotesize,
        xlabel= file size (KB),
        ylabel= average FCT slowdown,
        ymin=1,ymax=5,
        axis lines=left,
        axis line style= -,
        xtick align=inside,
        ytick align=inside,
        ytick distance=0.5,
        xtick={1,2,3,4,5,6,7,8,9,10,11,12,13,14,15,16},
        xticklabels={5, 10, 20, 50, 80, 100, 200, 500, 1000, 2000, 5000, 8000, 10000, 20000, 40000, 100000},
        xticklabel style={
        inner sep=1pt,
        rotate=55,
        anchor=north east,
        },
        width=0.82\linewidth,height=5.6cm,
        grid=both,
        mark size=1.5pt,
        mark options={solid},
        legend columns=3]
        \addplot[mark=*,red,densely dotted,thick]  coordinates {(1, 1.004) (2, 1.268) (3, 1.301) (4, 1.525) (5, 1.605) (6, 1.531) (7, 1.759) (8, 1.617) (9, 1.685) (10, 1.389) (11, 1.138) (12, 1.434) (13, 1.466) (14, 1.420) (15, 1.089) (16, 1.129)};
        \addplot[mark=square*,olive,densely dotted,thick] coordinates {(1, 2.433) (2, 1.445) (3, 1.382) (4, 1.549) (5, 2.572) (6, 2.234) (7, 3.028) (8, 3.534) (9, 3.818) (10, 3.483) (11, 2.405) (12, 3.834) (13, 3.777) (14, 3.393) (15, 2.681) (16, 2.250)};
        \addplot[mark=diamond*,blue,densely dotted,thick] coordinates {(1, 2.527) (2, 1.627) (3, 1.802) (4, 1.636) (5, 2.705) (6, 2.545) (7, 3.201) (8, 3.935) (9, 3.837) (10, 3.638) (11, 3.005) (12, 4.134) (13, 3.901) (14, 3.521) (15, 2.981) (16, 2.490)};
        \legend{CNCP, FMTCP, MPTCP}
      \end{axis}
    \end{tikzpicture}
\caption{Average FCT slowdown versus varying file sizes in the multi-path DCN.}
    \label{fig:mp_dcn_varying_file_size}
\end{figure}
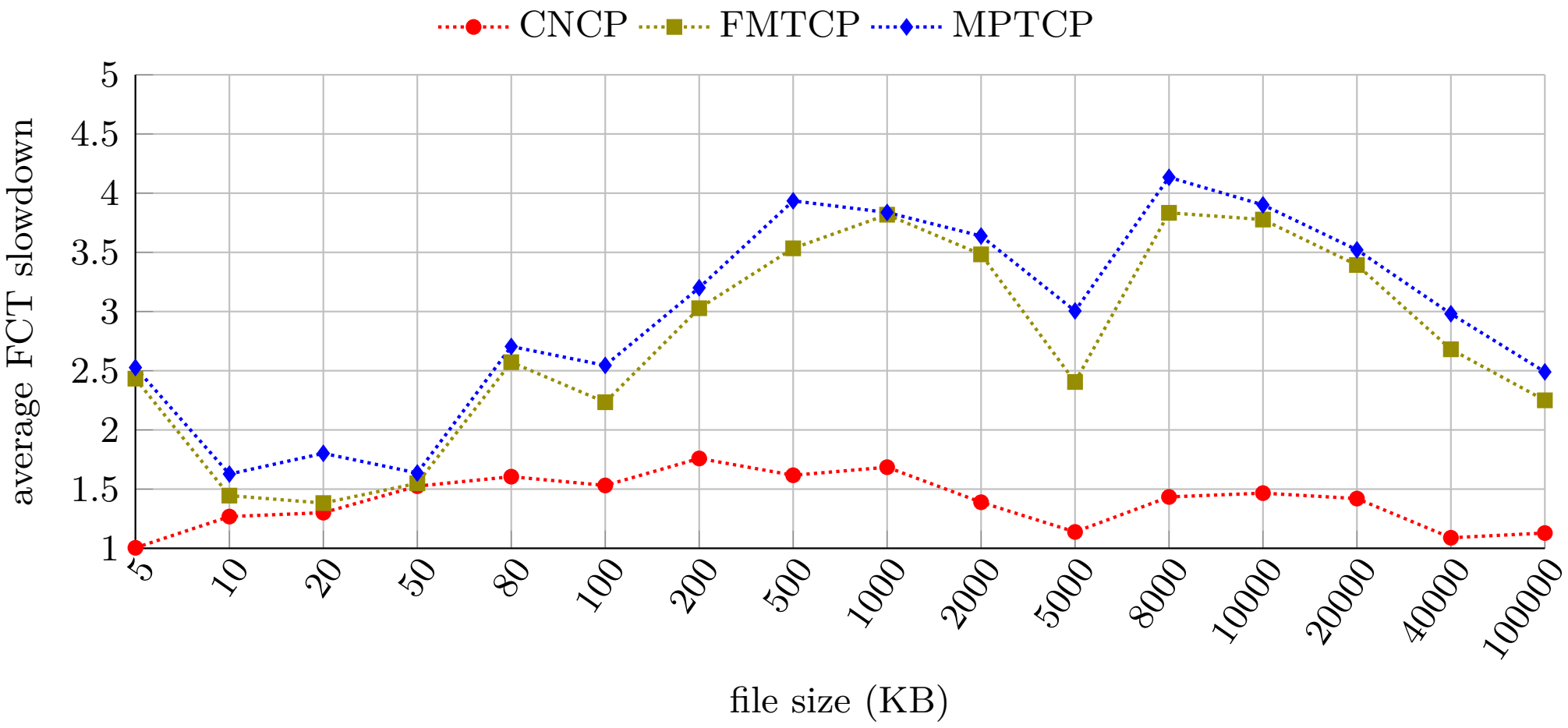

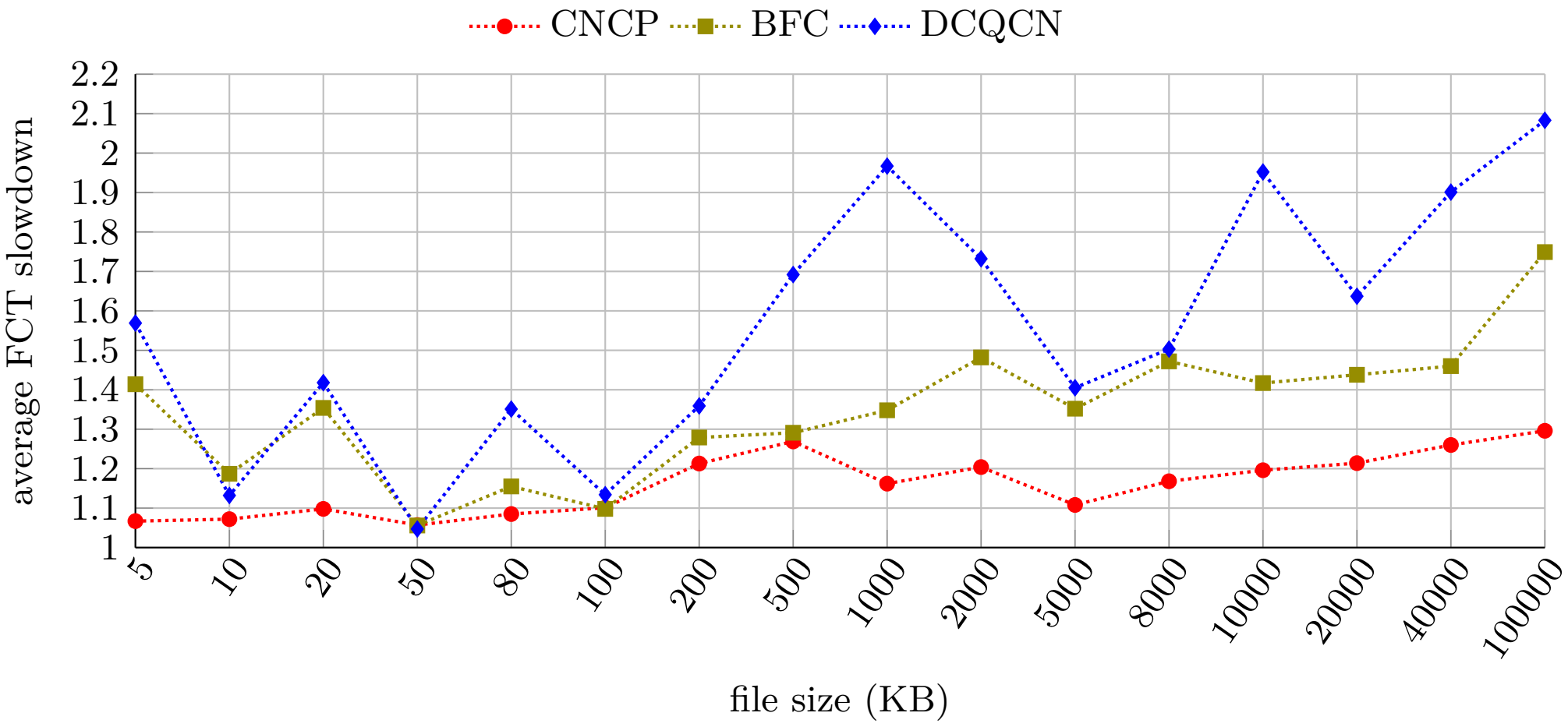
\begin{figure}[htbp]
    \centering
\begin{tikzpicture}
      \pgfplotsset{
        every axis legend/.append style={
          font=\footnotesize,
          at={(0.45,1.03)},
          anchor=south,
          draw=none,
          mark options={solid},
        },
      }
      \begin{axis}[font=\footnotesize,
        xlabel= file size (KB),
        ylabel= average FCT slowdown,
        ymin=1,ymax=2.2,
        axis lines=left,
        axis line style= -,
        xtick align=inside,
        ytick align=inside,
        ytick distance=0.1,
        xtick={1,2,3,4,5,6,7,8,9,10,11,12,13,14,15,16},
        xticklabels={5, 10, 20, 50, 80, 100, 200, 500, 1000, 2000, 5000, 8000, 10000, 20000, 40000, 100000},
        xticklabel style={
        inner sep=1pt,
        rotate=55,
        anchor=north east,
        },
        width=0.82\linewidth,height=5.6cm,
        grid=both,
        mark size=1.5pt,
        mark options={solid},
        legend columns=3]
        \addplot[mark=*,red,densely dotted,thick]  coordinates {(1, 1.067) (2, 1.072) (3, 1.098) (4, 1.057) (5, 1.085) (6, 1.101) (7, 1.213) (8, 1.269) (9, 1.162) (10, 1.204) (11, 1.108) (12, 1.168) (13, 1.196) (14, 1.214) (15, 1.26) (16, 1.296)};
        \addplot[mark=square*,olive,densely dotted,thick] coordinates {(1, 1.414) (2, 1.187) (3, 1.354) (4, 1.056) (5, 1.155) (6, 1.098) (7, 1.279) (8, 1.291) (9, 1.348) (10, 1.482) (11, 1.352) (12, 1.472) (13, 1.417) (14, 1.438) (15, 1.460) (16, 1.749)};
        \addplot[mark=diamond*,blue,densely dotted,thick] coordinates {(1, 1.569) (2, 1.132) (3, 1.418) (4, 1.047) (5, 1.351) (6, 1.134) (7, 1.359) (8, 1.692) (9, 1.967) (10, 1.732) (11, 1.405) (12, 1.503) (13, 1.952) (14, 1.637) (15, 1.901) (16, 2.083)};
        \legend{CNCP, BFC, DCQCN}
      \end{axis}
    \end{tikzpicture}
\caption{Average FCT slowdown versus varying file sizes in the single-path DCN.}
\label{fig:sp_dcn_varying_file_size}
\end{figure}

We consider a three-tier fat-tree DCN topology (as shown in Fig.~\ref{fig:dcn_topology}), with simulations conducted under Settings~2 and~3 in Table~\ref{setting_summary}. There are 32 users, whose source and destination nodes are chosen uniformly at random without replacement. Users have files of varying sizes from $5$ KB to $100$ MB to transmit, and the files arrive according to a Poisson process with configurable arrival rates. Performance is evaluated using FCT slowdown, defined as the ratio between the measured FCT and the corresponding ideal FCT under uncongested conditions, where smaller values indicate better performance.

We model network dynamics caused by background traffic. Recall that $G$ is the stochastic process we use to represent the bandwidth consumed by background traffic on each link. We model $G$ as a piecewise-constant process whose change points follow a Poisson process, with a new value of $G$ drawn at each change point. To emulate link failure events, whenever we draw a new value of $G$, we set it equal to the link capacity with probability $0.01\%$; otherwise, it is drawn from the truncated Gaussian distribution described in Section~\ref{background_traffic}. When $G$ equals the link capacity, the residual bandwidth available for file transmission under \ourcp{} becomes zero, which models a temporary link failure.

We evaluate performance in both multi-path and single-path DCN scenarios. For \ourcp{}, we apply the window-based scheduling strategy described in Section~\ref{window_based_transmission}, with parameters $m = 5$ and $\eta = 1$ for small files ($< 10$ MB), and FCFS (First Come First Serve) for large files ($\geq 10$ MB).
The results are summarized in Fig. \ref{fig:mp_dcn_varying_file_size} and \ref{fig:sp_dcn_varying_file_size}. As shown, \ourcp{} consistently achieves lower FCT slowdown across all evaluated file sizes, demonstrating its robustness and effectiveness under diverse traffic conditions.

\section{Computation and Communication Cost Comparison between the Basic and Refined Schemes}
\label{app:scheme-cost}
In this section, we make an explicit comparison of the communication and computation overhead of the basic and refined schemes.

Specifically, we analyze the overhead at an arbitrary intermediate network node $u$. Suppose traffic from \(K\) users traverses node \(u\), which has \(N\) outgoing ports, and each user’s traffic is forwarded along a single path. We measure computation cost in terms of floating-point arithmetic operations, and communication cost in terms of the transmission of a single control message.
For a worst-case comparison, we assume that all relevant variables ($p_e, q_u^i$ and $f_e^i$) are active (positive).

    In the basic scheme, the nodes update three types of variables: $p_e, q_u^i$ and $f_e^i$. The total computation cost is:
    \begin{itemize}
        \item for $p_e$: $p_e$ is updated according to the following equation: $$p_e(t+1) = \bigg[p_e(t) + \gamma\Big(\sum_{i:e \in {\cal E}_i} f^i_e(t) - c_e\Big) \bigg]^+.$$
        Excluding the cost of computing the summation \(\sum_{i: e \in \mathcal{E}_i} f^i_e(t)\), the update of \( p_e \) for each outgoing port involves 4 floating-point operations. This results in a computational cost of \(4N\) for \(N\) outgoing ports. The cost to compute \(\sum_{i: e \in \mathcal{E}_i} f^i_e(t)\) depends on how the \(K\) flows are distributed among the \(N\) outgoing ports. Since each user’s traffic is forwarded through a single outgoing port, the worst-case scenario occurs when all \(K\) users’ traffic is routed through a single port. In this case, the cost of computing the summation is \(K-1\) floating-point operations. Therefore, the total worst-case computational cost for updating \( p_e \) is $K-1 + 4N$.
        \item for $q_u^i$: $q_u^i$ is updated according to the following equation: $$q_{u}^i(t+1) = \bigg[q_{u}^i(t) + \gamma\Big( f_{u^{\rightarrow}}^i(t) - f_{u^{\leftarrow}}^i(t)\Big)\bigg]^+.$$ Since each user’s traffic is forwarded along a single path, evaluating $f_{u^{\rightarrow}}^i(t)$ and $f_{u^{\leftarrow}}^i(t)$ incurs no additional computation cost. Each user maintains its own $q_u^i$ and updating $q_u^i$ requires $4$ floating-point operations. Therefore, the total computation cost of updating $q_u^i$ for $K$ users is $4K$.
        \item for $f_e^i$: $f_e^i$ is updated according to the following equation:
        \begin{align}
          f^i_e(t+1)=\Big[f^i_e(t) + \gamma \Big( & \mathbf{1} (v=d_i)U_i'(x_i(t))   + \lambda U_i'\big(f_e^i(t)\big) \nonumber  \\ & -p_e(t)+ q_{v}^i(t) - q_{u}^i(t)\Big)\Big]^+. \nonumber
        \end{align}
        At an intermediate node $u$, the term $\mathbf{1} (v=d_i)U_i'(x_i(t))$ is equal to $0$ and therefore incurs no computation cost. Similar to $q_u^i$, each user maintains its own $f_e^i$, and updating $f_e^i$ requires $8$ floating-point arithmetic operations. Hence, for $K$ users, the total computation cost of updating $f_e^i$ is $8K$.
    \end{itemize}
    The communication cost for each user includes feedback of $q_v^i$ from node $u$'s downstream node $v$ and feed-forward of $f_{e'}^i$ from its upstream link $e'$, as illustrated in Fig.~\ref{fig:hh1}. Therefore, the total communication cost required to update these variables is $2K$.

    In the refined scheme, $p_e$ and $q_u^i$ are estimated directly from the locally observed link-queue and user-queue states as follows:
    \begin{equation*}
      p_e(t) = \frac{\gamma}{T} P_e(t), \quad q_u^i(t) = \frac{\gamma}{T} Q_u^i(t),
    \end{equation*}
    where $P_e(t)$ is the occupied size of the link queue at the $t$-th update step, and  $Q_u^i(t)$ is the unoccupied (available) queue size at update step $t$ for the user $i$'s queue at node $u$. $\gamma$ is a hyperparameter and $T$ is the time interval between two update steps. As a result, updating both $p_e$ and $q_u^i$ requires only $1$ floating-point operation each. However, the update of $f_e^i$ remains the same as in the basic scheme. The total computation cost becomes:
     \begin{itemize}
        \item for $p_e$: $ N $
        \item for $q_u^i$: $K$
        \item for $f_e^i$: $8K$
    \end{itemize}
  Moreover, the refined scheme only requires the feedback of $q_v^i$, the total communication cost is reduced to $K$. The computation and communication cost for both schemes are summarized in Table~\ref{tab:cost_comp}.

  In summary, compared with the basic scheme, the refined scheme reduces the computation cost by at least $30\%$ and the communication cost by $50\%$.

  \begin{table}[htbp]
        \centering
        \caption{Cost Comparison of the basic and refined schemes. Here $N$ is the number of outgoing ports at the node, and $K$ is the number of users whose traffic traverses the node. The computation cost is measured by the number of floating-point arithmetic operations, and the communication cost is measured by the number of control-message transmissions.}
        
            \begin{tabular}{ccccc}
                    \toprule
                    \multirow{2}{*}{Scheme} & \multicolumn{3}{c}{Computation Cost} & \multirow{2}{*}{Communication Cost} \\
                    \cmidrule(lr){2-4}
                    & $p_e$ & $q_u^i$ & $f_e^i$ & \\
                    \midrule
                    basic   & $K-1+4N$ & $4K$ & $8K$ & $2K$ \\
                    refined & $N$ & $K$  & $8K$ & $K$ \\
                    \bottomrule
                \end{tabular}
        
        \label{tab:cost_comp}
    \end{table}

\section[Comparison between Erasure Coding and Retransmission-Based Schemes]
  {Comparison between Erasure Coding and\\Retransmission-Based Schemes}
\label{app:retransmission}
This section provides the comparison between erasure coding and retransmission-based schemes in terms of end-to-end communication delay. To clarify, the potential advantage of erasure coding lies in sending a small number of additional coded packets proactively, which can often reduce the overall delay compared to waiting for a full round-trip time (RTT) to detect and recover from packet loss via retransmission. We use an example to explain this.

\begin{figure}[htbp]
  \centering
  \subfigure[Retransmission-based scheme. Note that we ignore the feedback transmission time at the destination node since the feedback packet is much smaller than the original data packets.]{
    \begin{tikzpicture}[font=\footnotesize,y=6mm,
      dot/.style={circle,fill,minimum size=2pt,inner sep=0}]
        \node[coordinate] (o) at (0,0) {};
        \node[coordinate] (p) at (2,0) {};

        \node[dot,label=left:$0$] (p0) at (0,0) {};
        \node[dot,label=left:$2\cdot10^{-6}$] (p7) at (0,-0.5) {};
        \node[dot,label=left:$0.01$] (p1) at (0,-1.5) {};
        \node[label=right:$0.05$] (p2) at (2,-2) {};
          \node[label=right:$0.05+2\cdot10^{-6}$] (p6) at (2,-2.5) {};
        \node[label=right:$0.06$] (p3) at (2,-3.5) {};
        \node[label=left:$0.1+2\cdot10^{-6}$] (p4) at (0,-4) {};
        \node[label=right:$0.15+4\cdot10^{-6}$] (p5) at (2,-6) {};

        \node[src,above=1mm of o] (s) {$s$};
        \node[dst,above=1mm of p] (d) {$d$} edge[<-,dotted] (s);

        \draw[->] (o) -- +(0,-7) node[left] {time (s)};
        \draw[->] (p) -- +(0,-7) node[right] {time (s)};

        \draw[->] (p0) -- ($(o)+(2,-2)$) node[midway] {$\times$};
        \draw[->] (p1) -- ($(o)+(2,-3.5)$);
         \draw[->] (p7) -- ($(o)+(2,-2.5)$);

        \draw[->,dotted] ($(o)+(2,-2.5)$) -- ($(o)+(0,-4)$);
        \draw[->] ($(o)+(0,-4)$) -- ($(o)+(2,-6)$);
    \end{tikzpicture}
  }\hfill
  \subfigure[Erasure coding-based scheme. We assume $1$ extra coded packets are transmitted along with the original message packets. Therefore, the extra time for the redundancy is $2\cdot 10^{-6}$~s.]{
    \begin{tikzpicture}[font=\footnotesize,y=6mm,
      dot/.style={circle,fill,minimum size=2pt,inner sep=0}]
        \node[coordinate] (o) at (0,0) {};
        \node[coordinate] (p) at (2,0) {};

        \node[dot,label=left:$0$] (p0) at (0,0) {};
        \node[dot,label=left:$0.01$] (p1) at (0,-1) {};
        \node[label=right:$0.05$] (p2) at (2,-2) {};
        \node[label=right:$0.06$] (p3) at (2,-3) {};
        \node[dot,label=left:$2\cdot 10^{-6}+0.01$] (p4) at (0,-1.5) {};
        \node[label=right:$0.06+2\cdot 10^{-6}$] (p5) at (2,-3.5) {};

        \node[src,above=1mm of o] (s) {$s$};
        \node[dst,above=1mm of p] (d) {$d$} edge[<-,dotted] (s);

        \draw[->] (p0) -- ($(o)+(2,-2)$) node[midway] {$\times$};
        \draw[->] (p1) -- ($(o)+(2,-3)$);
        \draw[->] (p4) -- ($(o)+(2,-3.5)$);

        \draw[->] (o) -- +(0,-7) node[left] {time (s)};
        \draw[->] (p) -- +(0,-7) node[right] {time (s)};
    \end{tikzpicture}
  }
  \caption{End-to-end transmission from the source node $s$ to the destination node $d$.}
  \label{fig:file_transmission}
\end{figure}

 Consider the transmission of a $10$ Mbit file consisting of $5000$ packets, each of size $2$ Kbit, over a $1$ Gbps communication path with a one-way propagation delay of $0.05$~s and no congestion. In a retransmission-based scheme, the source node first transmits all $5000$ original packets, then waits for feedback from the destination node and retransmits any packets that are reported lost. In contrast, under an erasure coding-based scheme, the source node transmits a small number of redundant coded packets together with the original packets.

  If no packet loss occurs, both schemes achieve the minimal file completion time $0.06$~s ($10$ Mbit $\div 1$ Gbps $+ 0.05$ s), ignoring the encoding and decoding time. Now consider the case where only the first packet is lost. This is the most favorable case for retransmission, since the loss can be detected as early as possible. The transmission processes of the two schemes are illustrated in Fig.~\ref{fig:file_transmission}.

  For the retransmission-based scheme, the source node completes transmission of the original file in $0.01$~s and then waits for feedback. The destination node detects the loss of the first packet upon receiving the second packet and immediately sends feedback to the source node. The source node retransmits the first packet once it receives this feedback. The retransmitted packet arrives at the destination node at $0.15+4\cdot10^{-6}$~s. Therefore, the file completion time under retransmission is $0.15+4\cdot10^{-6}$~s.

  For the erasure coding-based scheme, suppose the source node transmits $1$ extra coded packets along with the $5000$ original packets. The extra time for transmitting this redundant packet is $2\cdot 10^{-6}$~s. The destination node can recover the lost first packet from the remaining $4999$ original packets and $1$ coded packets. Therefore, in the same case, the file completion time becomes $0.06+2\cdot 10^{-6}$~s, which is much smaller than $0.15+4\cdot10^{-6}$~s.

  This example demonstrates that the primary limitation of retransmission lies in the delay caused by the source node waiting for feedback about lost packets. If some feedback arrives after the source node has completed transmitting all the original packets, retransmission will inevitably introduce additional delay due to the feedback and recovery process.

  In contrast, erasure coding proactively transmits some redundant coded packets to tolerate packet losses, thereby reducing reliance on feedback-driven recovery.
  The file can be decoded as soon as the destination node collects a sufficient number of packets with linearly independent coefficient vectors equal to the number of original packets.

We acknowledge that the performance advantage of erasure coding over retransmission depends on the timing of feedback, the file transmission time (\( \text{file\_size} / \text{bandwidth} \)), and the RTT. In particular, when the bandwidth-delay product (BDP) is large—which indicates either a high RTT, a short file transmission time, or both—the likelihood and extent of erasure coding’s advantage increase.

\end{document}